\documentclass[a4paper,11pt]{article}
\usepackage{jheppub}

\usepackage{amsmath,epsfig}
\usepackage{amssymb,amsfonts}
\usepackage{latexsym}
\usepackage[latin1]{inputenc}
\usepackage[T1]{fontenc}
\usepackage[english]{babel}
\usepackage{slashed}
\usepackage{empheq}
\numberwithin{equation}{section}
\usepackage{dsfont}
\usepackage{cancel}
\usepackage{overpic}
\usepackage{subcaption}
\usepackage{accents}
\usepackage{subeqnarray}
\usepackage{xcolor}

\usepackage{graphicx}
\usepackage{physics}
\usepackage{caption}
\usepackage{comment}
\usepackage{mdframed}
\usepackage{lipsum}
\usepackage{lmodern}
\usepackage{orcidlink}
\usepackage{longtable}
\usepackage{color}
\usepackage{tensor}
\usepackage[mathscr]{euscript}
\usepackage{multicol}

\newcommand{\authorsize}{\fontsize{10.2}{12}\selectfont}

\def\be{\begin{equation}}
\def\ee{\end{equation}}
\def\ba{\begin{aligned}}
\def\ea{\end{aligned}}

\title{\textbf{Cosmological constant expansion of (A)dS gravity}}

\author[a]{{\authorsize Arpit Maurya\orcidlink{0009-0004-5202-1775},}}
\author[b,c]{{\authorsize Diego M. Pe\~{n}afiel\orcidlink{0000-0003-2390-7855},}}
\author[b,c]{{\authorsize Patricio Salgado\orcidlink{0000-0003-3598-4903}}}
\author[a,d]{{\authorsize and Patricio Salgado-Rebolledo\orcidlink{0000-0001-6832-6785}}}

\affiliation[a]{Asia Pacific Center for Theoretical Physics (APCTP), Pohang, Gyeongbuk~37673, Korea}

\affiliation[b]{Facultad de Ciencias, Universidad Arturo Prat, Avenida Arturo Prat Chac\'on 2120, Iquique, Chile}

\affiliation[c]{Instituto de Ciencias Exactas y Naturales (ICEN), Universidad Arturo Prat, Playa Brava 3256, Iquique, Chile}

\affiliation[d]{Department of Physics, POSTECH, Pohang, Gyeongbuk~37673, Korea}

\emailAdd{arpit.maurya@apctp.org,
dimolina@unap.cl,
patsalgado@unap.cl,
salgado.rebolledo@apctp.org}

\abstract{
We construct the cosmological constant expansion of
gravitational theories starting from the gauging of the
(anti-)de Sitter algebra. We show that the algebraic
structure underlying the expansion of the gravitational
gauge fields is given by an infinite-dimensional extension
of the Poincar\'e algebra, whose finite truncations give
rise to the Maxwell algebra and extensions thereof. In the case of BF theories in
two dimensions and Chern--Simons gravity in three
dimensions, different expansion prescriptions allow us
to recover gravitational theories based on the Maxwell
algebra or its extension by an additional Lorentz-vector
generator. By extending the two-dimensional construction
to Poisson--Sigma models, we generalize the Maxwell
symmetry to the case of Lie algebroids. We also consider
the expansion of generalized minimal massive gravity,
obtaining Maxwellian versions of topologically massive
gravity, minimal massive gravity, new massive gravity
and general massive gravity as particular cases.
In the case of minimal massive gravity, we show that
third-way consistency is inherited by the expanded
equations of motion. In four dimensions, the expansion
of the MacDowell--Mansouri action leads to an extension
of Einstein--Cartan gravity invariant under the
homogeneous Maxwell subalgebra. We further extend
our construction to Lovelock and topological gravity
theories in higher dimensions. Finally, by considering
different black hole and gravitational wave solutions,
we show how solutions of the expanded theories can
be systematically constructed and how the effects of
the cosmological constant are encoded in the
subleading gravitational fields.
}

\begin{document}

\makeatletter

%%%%%%%% keep authors in one line %%%%%%%%%%%%%%%%%%%%%
\newtoks\savedauthors
\savedauthors=\auth@toks
\auth@toks={%
  \makebox[\textwidth][l]{\the\savedauthors}%
}
\makeatother

\maketitle
\flushbottom

\section{Introduction}

The AdS/CFT correspondence provides a framework for the study
of quantum gravity in spacetimes with negative cosmological
constant \cite{Maldacena:1997re,Gubser:1998bc,Witten:1998qj}.
Extending the holographic description of gravity to the case
of vanishing or positive cosmological constant remains an
open problem. Different approaches to flat space holography
have been explored in the literature
\cite{deBoer:2003vf,Barnich:2010eb,Pasterski:2016qvg,Donnay:2022aba},
including constructions based on the flat limit of AdS
holography
\cite{Susskind:1998vk,Polchinski:1999ry,Barnich:2012aw,Ciambelli:2018wre,Campoleoni:2022wmf}.
In the case of a positive cosmological constant, different
proposals for a holographic description of de Sitter gravity
have also been explored
\cite{Witten:2001kn,Strominger:2001pn,Balasubramanian:2001nb,Anninos:2011ui}.

On the other hand, the observed accelerated expansion of the
universe motivates the study of gravitational theories with
a positive cosmological constant
\cite{Riess:1998cb,Perlmutter:1998np}.
The smallness of the cosmological constant in the standard
cosmological model suggests that, at scales much smaller
than the cosmological radius, its effects can be studied
perturbatively around the case of vanishing cosmological
constant.

It is therefore of interest, both from the point of view
of holography and cosmology, to develop a systematic
expansion of gravitational theories around the flat limit.
In this work, we consider such an expansion directly at
the level of the bulk gravitational fields and their
corresponding actions. A natural framework for this
construction is provided by the gauge formulation of
gravity
\cite{Utiyama:1956sy,Kibble:1961ba,Sciama:1964wt,Hehl:1976kj},
where the gravitational fields are associated with the
generators of the underlying spacetime symmetry algebra.
In particular, the contraction of the (anti-)de Sitter
algebra to the Poincar\'e algebra
\cite{bacry1968possible} is associated with the limit in
which the cosmological constant vanishes. However, when
taking this limit, we lose the information about the
corrections due to the presence of a non-vanishing
cosmological constant. The idea we explore here is that
such information can be retained by considering an
expansion of the gravitational gauge fields in powers
of the cosmological constant. As we will see, the
subleading orders in this expansion are naturally
associated with extensions of the Poincar\'e algebra
that can be constructed by means of Lie algebra expansion
techniques
\cite{Hatsuda:2001pp,Boulanger:2002bt,deAzcarraga:2002xi,Izaurieta:2006zz}.
The simplest non-trivial example of such extensions is
the Maxwell algebra.

The Maxwell algebra emerges as an extension of Poincar\'e
symmetry that naturally appears when describing particle
dynamics in the presence of constant electromagnetic fields
\cite{Bacry:1970ye,Schrader:1972zd}. In addition to the
standard generators for translations and Lorentz
transformations, it includes a set of generators that
transform as an antisymmetric rank-two Lorentz tensor
and account for the non-commutativity of translations.

The Maxwell algebra has also found applications in
gravitational theories. By gauging it, one can formulate
an extension of Einstein--Cartan gravity that incorporates
a generalized cosmological term
\cite{deAzcarraga:2010sw,deAzcarraga:2012qj}.
In this context, the additional generators are no longer
associated with electromagnetism but rather with the
presence of new gravitational gauge fields, offering a
geometric framework to study vector inflatons in cosmology
\cite{deAzcarraga:2012qj}. Different generalizations,
supersymmetric extensions and deformations of the Maxwell
algebra have also been explored in the literature
\cite{Soroka:2004fj,Soroka:2006aj,Bonanos:2009wy,Gomis:2009dm,Gibbons:2009me,Durka:2011va,Durka:2011nf,Kamimura:2011mq,Fedoruk:2013sna}.
In particular, extensions of the Poincar\'e algebra
obtained by means of Lie algebra expansions have led
to new (super)gravity theories in different spacetime
dimensions
\cite{Edelstein:2006se,deAzcarraga:2012zv,Concha:2013uhq,Salgado:2014qqa,Gonzalez:2014tta,Concha:2014xfa,Concha:2014zsa,Durka:2016eun,Gonzalez:2016xwo}.

The Maxwell algebra is particularly interesting in
lower-dimensional gravity theories, where it is possible
to construct actions that are invariant under the full
Maxwell gauge symmetry. In two spacetime dimensions,
the gauging of the Maxwell algebra leads to the
Cangemi--Jackiw formulation of CGHS dilaton gravity
\cite{Cangemi:1992bj,Cangemi:1992up,Cangemi:1993sd}.
Similarly, in three spacetime dimensions, a Maxwell
invariant Chern--Simons action provides an extension
of Einstein--Cartan gravity without cosmological constant
\cite{Cangemi:1992ri,Duval:2008tr,Salgado:2014jka,Hoseinzadeh:2014bla}.
The asymptotic symmetries of this theory are described
by an infinite-dimensional enhancement of the Maxwell
algebra \cite{Concha:2018zeb}, which generalizes the
$BMS_3$ symmetry that arises in asymptotically flat
three-dimensional spacetimes \cite{Barnich:2006av}
and can also be obtained via a Sugawara construction
from a Maxwell--Kac--Moody algebra
\cite{Caroca:2017onr}.

A similar approach to the one developed here has been
explored in the context of non-relativistic gravity,
where the expansion of relativistic gravitational
fields in inverse powers of the speed of light can be
understood from the point of view of Lie algebra
expansions
\cite{Hansen:2019svu,Bergshoeff:2019ctr,Gomis:2019nih,Hansen:2020wqw}.
In the present case, the infinite-dimensional algebra
underlying the expansion of the gravitational gauge
fields is the so-called Poincar\'e$_\infty$ algebra
considered in \cite{Gomis:2020wrv}. Different finite
truncations of this algebra provide the algebraic
structure underlying finite-order expansions of
(anti-)de Sitter gravity. In particular, retaining the
next-to-leading order in the expansion of both the
vielbein and the spin connection naturally leads to
the extension of the Maxwell algebra considered in
\cite{Edelstein:2006se}.

We apply this construction to different gravity theories
in two, three and four spacetime dimensions. In the
two-dimensional case, we consider the BF formulation
of Jackiw--Teitelboim gravity and its generalization to
other dilaton gravity models by means of their formulation
as Poisson--Sigma models. We show that the singular
behavior of the invariant bilinear form in the flat limit
allows us to consider different expansions of the scalar
fields, which lead to different gravitational theories
at leading and next-to-leading order. An interesting
feature of the expansion of Poisson--Sigma models is
that, unlike BF theories, their gauge structure is
described in terms of Lie algebroids rather than ordinary
Lie algebras \cite{Bojowald:2004wu}. In this way, the
construction presented here allows us to go beyond Lie
algebra expansions and to obtain nonlinear generalizations
of the Maxwell symmetry, which we will refer to as
Maxwell algebroids.

In three spacetime dimensions, different expansions
of the constants entering the invariant bilinear form
of the (A)dS algebra allow us to recover either the
ordinary Maxwell Chern--Simons theory or its extension
involving the subleading component of the vielbein.
In particular, we show that the latter naturally arises
when keeping Newton's constant finite in the flat limit.

We also apply this procedure to three-dimensional
massive gravity models that admit a Chern--Simons-like
formulation \cite{Bergshoeff:2014bia}. In order to
construct Maxwellian extensions of these theories
within the same framework, we consider generalized
minimal massive gravity \cite{Setare:2014zea}, which
contains topologically massive gravity
\cite{Deser:1981wh,Deser:1982vy}, minimal massive gravity
\cite{Bergshoeff:2014pca}, new massive gravity and
general massive gravity
\cite{Bergshoeff:2009hq,Bergshoeff:2009aq}
as particular cases. In the case of minimal massive
gravity, we show that the third-way consistency of
the original theory is inherited order by order by
the expanded equations of motion.

In the four-dimensional case, we make use of the
MacDowell--Mansouri formulation of gravity to relate
the cosmological constant expansion to the Maxwellian
extension of Einstein--Cartan gravity considered in
\cite{deAzcarraga:2010sw,deAzcarraga:2012qj}.
In particular, we discuss the role played by the
subleading component of the vielbein in the construction
of an action invariant under the homogeneous Maxwell
subalgebra. We also discuss the extension of this
construction to higher-dimensional gravity theories,
including Lovelock gravity, Chern--Simons and Born--Infeld
gravity, and topological gravity in even dimensions.

Besides the expansion of the gravitational actions,
we also consider the expansion of different solutions
of the original gravitational models. By expanding
the fields that describe these solutions, we show
how solutions of the equations of motion of the
expanded theories can be systematically obtained.
This allows us to give a geometrical interpretation
to the additional fields entering the Maxwellian
gravity models and to understand how they encode
the first corrections to the flat limit.

The paper is structured as follows.
In Section~\ref{sec:Maxwell}, we review different
gravity theories based on the Maxwell algebra in
two, three and four spacetime dimensions.
In Section~\ref{ssec:CCExp}, we introduce the general
prescription for the cosmological constant expansion
of the gravitational gauge fields and discuss the
algebraic structure underlying this expansion.
Section~\ref{sec:Expansion2D} deals with the expansion
of two-dimensional dilaton gravity models, including
BF theories and Poisson--Sigma models.
In Section~\ref{sec:Expansion3D}, we consider the
expansion of Chern--Simons gravity and three-dimensional
massive gravity theories.
In Section~\ref{sec:Expansion4D}, we discuss the expansion
of four-dimensional Einstein--Cartan gravity and its
relation to Maxwellian gravity.
Finally, in Section~\ref{sec:HigherD}, we extend our
construction to higher-dimensional gravity theories
and conclude with a discussion of our results and
possible applications. Throughout the paper and in
the appendices, we illustrate our construction by
considering the expansion of different solutions
of the original gravitational models.

\section{Maxwellian gravity}
\label{sec:Maxwell}

The Maxwell algebra is spanned by the Lorentz generators
$\mathcal J_{AB}$, the translation generators $\mathcal P_A$,
and the additional antisymmetric tensorial generators
$\mathcal Z_{AB}$, satisfying the following non-vanishing
commutation relations:
\begin{equation}\label{MaxAlg}
\begin{aligned}
[\mathcal J_{AB},\mathcal J_{CD}]
&=\eta_{[A[C}\mathcal J_{D]B]}\, ,&\qquad&
[\mathcal J_{AB},\mathcal P_C]
=\eta_{C[B}\mathcal P_{A]}\, ,\\
[\mathcal J_{AB},\mathcal Z_{CD}]
&=\eta_{[A[C}\mathcal Z_{D]B]}\, ,&\qquad&
[\mathcal P_A,\mathcal P_B]
=\varepsilon\mathcal Z_{AB}\, .
\end{aligned}
\end{equation}
Here and in what follows antisymmetrization of indices is understood
without normalization. We have introduced a sign $\varepsilon=\pm1$
which, as we will see in the following sections, allows us to
distinguish the anti-de Sitter and de Sitter origins of the Maxwell
algebra. Both choices define isomorphic algebras, since the sign
can be absorbed into a redefinition of the generators
$\mathcal Z_{AB}$. This algebra was first considered as an extension
of the Poincar\'e symmetry that accounts for magnetic translations
in the presence of a constant electromagnetic field
\cite{Bacry:1970ye,Schrader:1972zd}.

In the context of gravity, the Maxwell algebra can be gauged to define extensions of Einstein--Cartan gravity \cite{deAzcarraga:2010sw,deAzcarraga:2012qj}. The idea is to introduce a Maxwell Lie algebra valued connection one-form
\begin{equation}\label{MaxwellConnection}
\mathcal A=e^A\mathcal P_A
+\frac12\omega^{AB}\mathcal J_{AB}
+\frac12\sigma^{AB}\mathcal Z_{AB},
\end{equation}
where $A=0,1,\cdots,D-1$ are tangent space indices raised and lowered
with the Minkowski metric $\eta_{AB}$. The one-form gauge fields
$e^A$ and $\omega^{AB}$ correspond to the standard vielbein and spin
connection that underlie Riemann--Cartan geometry. The new field
$\sigma^{AB}$ is the Maxwell extension and we will refer to it as
the Maxwellian gauge field.

The curvature two-form associated with the gauge connection is given by
\begin{equation}\label{MaxwellCurvature}
\mathcal F=d\mathcal A+\mathcal A\wedge\mathcal A
=T^A\mathcal P_A
+\frac12R^{AB}\mathcal J_{AB}
+\frac12F^{AB}\mathcal Z_{AB},
\end{equation}
which encodes the torsion $T^A$, the Lorentz curvature $R^{AB}$ and
a new field strength component $F^{AB}$ associated with the Maxwellian
gauge field. They read
\begin{subequations}\label{MaxAlgF}
\begin{align}
T^A&=De^A,\label{TorsionT}\\
R^{AB}&=d\omega^{AB}+\omega^A{}_C\wedge\omega^{CB},
\label{CurvatureR}\\
F^{AB}&=D\sigma^{AB}+\varepsilon e^A\wedge e^B,
\end{align}
\end{subequations}
where $D$ denotes the exterior Lorentz covariant derivative, which
acts on Lorentz-tensor-valued differential forms
$X^{A_1A_2\cdots A_N}$ in the standard way
\begin{equation}
DX^{A_1A_2\cdots A_N}
=dX^{A_1A_2\cdots A_N}
+\omega^{A_1}{}_B\wedge X^{BA_2\cdots A_N}
+\cdots+\omega^{A_N}{}_B\wedge X^{A_1\cdots A_{N-1}B}.
\end{equation}

Under local gauge transformations
$\delta\mathcal A=d\mathcal G+[\mathcal A,\mathcal G]$, with $\mathcal G$
a Lie algebra valued gauge parameter
\begin{equation}
\mathcal G=\xi^A\mathcal P_A
+\frac12\theta^{AB}\mathcal J_{AB}
+\frac12\zeta^{AB}\mathcal Z_{AB},
\end{equation}
the gauge fields transform as
\begin{subequations}\label{MaxAlgGT}
\begin{align}
\delta e^A&=D\xi^A-\theta^A{}_Be^B,\\
\delta\omega^{AB}&=D\theta^{AB},\\
\delta\sigma^{AB}&=D\zeta^{AB}
-\theta^{[A}{}_C\sigma^{C|B]}
+\varepsilon e^{[A}\xi^{B]}.
\end{align}
\end{subequations}
%Similarly, the curvatures transform as
%\begin{subequations}\label{MaxAlgCurvGT}\begin{align}\delta T^A&=R^A{}_B\zeta^B-\theta^A{}_BT^B,\\\delta R^{AB}&=-\theta^{[A}{}_CR^{C|B]},\\\delta F^{AB}&=R^{[A}{}_C\xi^{C|B]}-\theta^{[A}{}_CF^{C|B]}+\varepsilon T^{[A}\zeta^{B]}.\end{align}\end{subequations}
In what follows, we review different gravitational models based on the Maxwell algebra in two, three and four spacetime dimensions, considering their formulation in terms of BF theories, Chern--Simons theories and MacDowell--Mansouri-like actions, respectively.

\subsection{$2D$ case: BF theory}

In the case of two spacetime dimensions, the construction shown
above can be simplified by Hodge dualizing antisymmetric rank-two tensors to scalars, i.e.,
\begin{equation}\label{MaxwellDual2D}
\mathcal J=-\frac12\epsilon^{AB}\mathcal J_{AB},
\qquad
\omega=\frac12\epsilon_{AB}\omega^{AB},
\end{equation}
and similarly for $\mathcal Z_{AB}$ and $\sigma^{AB}$. Here
$\epsilon_{AB}$ is the two-dimensional Levi-Civita symbol with
$\epsilon_{01}=1$.

The Maxwell algebra \eqref{MaxAlg} in this case reads
\begin{equation}\label{MaxAlg2D}
[\mathcal J,\mathcal P_A]
=\epsilon_A{}^B\mathcal P_B,
\qquad
[\mathcal P_A,\mathcal P_B]
=\varepsilon\epsilon_{AB}\mathcal Z,
\end{equation}
where $\mathcal Z$ is now a central generator.
Similarly, the gauge connection \eqref{MaxwellConnection} and the
curvature \eqref{MaxwellCurvature} can be simplified to
\begin{equation}\label{MaxwellConnection2D}
\mathcal A=e^A\mathcal P_A+\omega\mathcal J
+\sigma\mathcal Z
\end{equation}
and
\begin{equation}\label{MaxwellCurvature2D}
\mathcal F=T^A\mathcal P_A+R\mathcal J+F\mathcal Z,
\end{equation}
where now
\begin{equation}\label{MaxAlgF2D}
T^A=de^A-\epsilon^A{}_B\omega\wedge e^B,
\qquad R=d\omega,\qquad
F=d\sigma+\frac{\varepsilon}{2}
\epsilon_{AB}e^A\wedge e^B.
\end{equation}
The corresponding expressions for the gauge transformations
\eqref{MaxAlgGT} can be obtained by applying the same prescription
\eqref{MaxwellDual2D} to the gauge parameters $\theta^{AB}$
and $\zeta^{AB}$.

In this case it is possible to construct a gauge theory fully
invariant under the Maxwell algebra. This is due to the existence
of an invariant bilinear form $\left\langle\,,\,\right\rangle$ whose non-vanishing components read
\begin{equation}\label{MaxwellPair2D}
\left\langle\mathcal J\mathcal J\right\rangle=\alpha_0,
\qquad
\left\langle\mathcal J\mathcal Z\right\rangle=\alpha_1,
\qquad
\left\langle\mathcal P_A\mathcal P_B\right\rangle
=\varepsilon\alpha_1\eta_{AB},
\end{equation}
which is non-degenerate provided $\alpha_1\neq0$.
Apart from the gauge connection and the curvature, the BF action
requires the introduction of a Lie algebra valued zero-form $\mathcal B$,
\begin{equation}
\mathcal B=\phi\mathcal J+b^A\mathcal P_A+\chi\mathcal Z.
\end{equation}
The BF action
\begin{equation}\label{GenBFaction}
S_{BF}=\int_{\mathcal M_2}
\left\langle \mathcal B\mathcal F\right\rangle
\end{equation}
then takes the explicit form
\begin{equation}\label{SBFCGHS}
S_{BF}^{Maxwell}
=\alpha_0\int_{\mathcal M_2}\phi R
+\alpha_1\int_{\mathcal M_2}
\left(\chi R+\varepsilon b^AT_A+\phi F\right).
\end{equation}
The term proportional to $\alpha_1$ corresponds to the first-order
formulation of the two-dimensional dilaton gravity theory developed
by Callan--Giddings--Harvey--Strominger (CGHS)
\cite{Callan:1992rs,Verlinde:1991rf}
(see also \cite{deMontigny:1999ax}). The fact that this theory admits
a gauge theoretical formulation in terms of a central extension of
the two-dimensional Poincar\'e algebra was first considered by
Cangemi and Jackiw
\cite{Cangemi:1992bj,Cangemi:1992up,Cangemi:1993sd}.
Notice that the Maxwell algebra in two spacetime dimensions can be
regarded as the Lorentzian counterpart of the Nappi--Witten algebra
\cite{Nappi:1993ie}, which corresponds to a central extension of
the two-dimensional Euclidean algebra. More recently, the BF
formulation of flat dilaton gravity has also been considered in
connection with the complex SYK model \cite{Afshar:2019axx}.

\subsection{$3D$ case: Chern--Simons theory}

In $2+1$ dimensions it is also possible to construct a gauge theory
for gravity that is fully invariant under a certain gauge group,
provided its Lie algebra admits a non-degenerate invariant bilinear
form. The action in this case is given
by the integral of the Chern--Simons form
\be\label{CSaction}
S=\int_{\mathcal M_3}
\left\langle
\mathcal A\wedge d\mathcal A
+\frac23\mathcal A\wedge\mathcal A\wedge\mathcal A
\right\rangle.
\ee
where the overall Chern--Simons level has been absorbed into the
coefficients of the invariant bilinear form, which, as in the previous section, is denoted by
$\left\langle\,,\,\right\rangle$. Both in the (A)dS and in the Poincar\'e cases, the Chern--Simons
formulation leads to Einstein gravity with and without cosmological
constant, respectively \cite{Achucarro:1987vz,Witten:1988hc}.

In the case of the Maxwell algebra, the Chern--Simons action
defines an extension of the Poincar\'e gauging. Similarly to what happens in
the two-dimensional case, it is convenient to dualize the Lorentz
generators and the spin connection entering the gauge connection
\eqref{MaxwellConnection} by considering
\be
\mathcal J_A=-\frac12\epsilon_A{}^{BC}\mathcal J_{BC},
\qquad
\omega^A=\frac12\epsilon^A{}_{BC}\omega^{BC},
\ee
and similarly for $\mathcal Z_{AB}$ and $\sigma^{AB}$.
Here $\epsilon_{ABC}$ is the three-dimensional Levi-Civita symbol
with $\epsilon_{012}=1$. The commutation relations
\eqref{MaxAlg} then take the form
\be\label{MaxAlg3D}
\ba
[\mathcal J_A,\mathcal J_B]
&=\epsilon_{AB}{}^C\mathcal J_C,
\qquad
[\mathcal J_A,\mathcal P_B]
=\epsilon_{AB}{}^C\mathcal P_C,\\
[\mathcal J_A,\mathcal Z_B]
&=\epsilon_{AB}{}^C\mathcal Z_C,
\qquad
[\mathcal P_A,\mathcal P_B]
=\varepsilon\epsilon_{AB}{}^C\mathcal Z_C.
\ea
\ee
This leads to the following form for the connection
\begin{equation}\label{MaxwellConnection3D}
\mathcal A=e^A\mathcal P_A+\omega^A\mathcal J_A
+\sigma^A\mathcal Z_A,
\end{equation}
whereas the curvature simplifies to
\begin{equation}\label{MaxwellCurvature3D}
\mathcal F=T^A\mathcal P_A+R^A\mathcal J_A
+F^A\mathcal Z_A,
\end{equation}
with
\begin{subequations}\label{MaxAlgF3D}
\begin{align}
T^A&=de^A+\epsilon^A{}_{BC}\omega^B\wedge e^C,\\
R^A&=d\omega^A
+\frac12\epsilon^A{}_{BC}\omega^B\wedge\omega^C,\\
F^A&=D\sigma^A
+\frac{\varepsilon}{2}\epsilon^A{}_{BC}e^B\wedge e^C,
\end{align}
\end{subequations}
where the Lorentz covariant derivative in the dualized notation
is given by
$D\sigma^A=d\sigma^A+\epsilon^A{}_{BC}\omega^B\wedge\sigma^C$.
The non-vanishing components of the invariant bilinear form
on the Maxwell algebra are
\begin{equation}\label{MaxwellPair3D}
\begin{aligned}
\left\langle\mathcal J_A\mathcal J_B\right\rangle
&=\alpha_0\eta_{AB},
&\qquad
\left\langle\mathcal J_A\mathcal P_B\right\rangle
&=\alpha_1\eta_{AB},\\
\left\langle\mathcal J_A\mathcal Z_B\right\rangle
&=\alpha_2\eta_{AB},
&\qquad
\left\langle\mathcal P_A\mathcal P_B\right\rangle
&=\varepsilon\alpha_2\eta_{AB},
\end{aligned}
\end{equation}
which is non-degenerate provided $\alpha_2\neq0$.
All these ingredients together yield the following Chern--Simons
action invariant under the Maxwell algebra, up to boundary terms,
\be\label{MaxwellCSAction3D}
S_{CS}^{Maxwell}={}
\alpha_0\int_{\mathcal M_3}CS(\omega)
+2\alpha_1\int_{\mathcal M_3}e^A\wedge R_A+\alpha_2\int_{\mathcal M_3}
\left(2\sigma^A\wedge R_A
+\varepsilon e^A\wedge T_A\right),
\ee
where $CS(\omega)$ stands for the Chern--Simons form associated
with the spin connection $\omega^A$,
\be
CS(\omega)=\omega^A\wedge d\omega_A
+\frac13\epsilon_{ABC}
\omega^A\wedge\omega^B\wedge\omega^C.
\ee
This theory was first introduced as a means of obtaining CGHS
dilaton gravity in first-order form \eqref{SBFCGHS} through
dimensional reduction \cite{Cangemi:1992ri,Duval:2008tr}.
Similarly, a dimensional reduction of this theory also allows
one to obtain the first-order formulation of Jackiw--Teitelboim
gravity \cite{Teitelboim:1983ux,Jackiw:1984je}, which is given
by a BF theory invariant under the (A)dS$_2$ algebra
\cite{Fukuyama:1985gg,Isler:1989hq,Chamseddine:1989yz}.
Such BF theory will be considered in Section~\ref{sec:BF}.

\subsection{$4D$ case: MacDowell--Mansouri-like actions}
\label{sec:Maxwell4D}

Unlike the lower-dimensional gravity examples considered
in the previous subsections, the four-dimensional actions
considered here are not invariant under the full Maxwell gauge symmetry, but only under its Lorentz subalgebra or the extension of the Lorentz symmetry by the generator $\mathcal Z_{AB}$. This is analogous
to the Einstein--Cartan action following from the gauging of
the Poincar\'e symmetry, which is also only Lorentz invariant.

The first action to be considered here, originally proposed by de Azc\'arraga, Kamimura
and Lukierski (dAKL)
\cite{deAzcarraga:2010sw,deAzcarraga:2012qj}, can be obtained from a MacDowell--Mansouri-like construction,
\be\label{MMAction4D}
S_{MM}=4\int_{\mathcal M_4}
\left\langle\mathcal F\wedge\mathcal F\right\rangle.
\ee
Using the curvatures \eqref{MaxAlgF} and the Lorentz invariant
pairing
\be\label{LorentzInvT}
\left\langle\mathcal J_{AB}\mathcal Z_{CD}\right\rangle
=\alpha_1\epsilon_{ABCD},
\qquad
\left\langle\mathcal Z_{AB}\mathcal Z_{CD}\right\rangle
=\alpha_2\epsilon_{ABCD},
\ee
where the remaining components are set to zero, we obtain the
following Maxwellian gravity action
\be\label{MMMaxwell4D}
\ba
S_{MM}^{Maxwell}={}&
2\varepsilon\alpha_1\int_{\mathcal M_4}
\epsilon_{ABCD}R^{AB}\wedge e^C\wedge e^D\\
&+\alpha_2\int_{\mathcal M_4}\epsilon_{ABCD}\left(
D\sigma^{AB}\wedge D\sigma^{CD}
+2\varepsilon D\sigma^{AB}\wedge e^C\wedge e^D
+e^A\wedge e^B\wedge e^C\wedge e^D\right).
\ea
\ee
Here we have neglected boundary terms and used the Bianchi
identity $DR^{AB}=0$. Notice that the action
\eqref{MMMaxwell4D} for $\alpha_2\neq0$ is not invariant under
the transformations generated by $\mathcal Z_{AB}$ in
\eqref{MaxAlgGT}. Thus, it is not invariant under the subalgebra
spanned by $\mathcal J_{AB}$ and $\mathcal Z_{AB}$, which we
will refer to as the homogeneous Maxwell subalgebra.

In order to find an action invariant under the homogeneous Maxwell subalgebra, it is useful
to start from a semisimple deformation of the Maxwell algebra,
referred to as the (A)dS--Lorentz algebra
\cite{Soroka:2004fj,Soroka:2006aj,Gomis:2009dm}. Its commutation
relations are obtained by supplementing the commutation relations
\eqref{MaxAlg} with the following relations:
\be\label{(A)dSLorentzAlg4D}
[\mathcal Z_{AB},\mathcal Z_{CD}]
=\tau^2\eta_{[A[C}\mathcal Z_{D]B]},
\qquad
[\mathcal Z_{AB},\mathcal P_C]
=\tau^2\eta_{C[B}\mathcal P_{A]}.
\ee
The sign $\varepsilon=\pm1$ entering the commutator between
translations in \eqref{MaxAlg} distinguishes the anti-de Sitter
($\varepsilon=+1$) and de Sitter ($\varepsilon=-1$) branches.
It is clear that the Maxwell algebra is recovered in the limit
$\tau\to0$. For $\tau\neq0$, the (A)dS--Lorentz algebra is
isomorphic to the direct sum of the Lorentz and (A)dS algebras.
In particular, the homogeneous subalgebra spanned by
$\mathcal J_{AB}$ and $\mathcal Z_{AB}$ is isomorphic to the
direct sum of two Lorentz algebras, as can be seen by considering
the generators $\mathcal J_{AB}-\tau^{-2}\mathcal Z_{AB}$ and
$\tau^{-2}\mathcal Z_{AB}$.

Therefore, using a connection of the same form as
\eqref{MaxwellConnection}, the curvature components associated
with \eqref{(A)dSLorentzAlg4D} read
\begin{subequations}\label{(A)dSLorentzCurv4D}
\begin{align}
T^A&=De^A+\tau^2\sigma^A{}_B\wedge e^B,\\
R^{AB}&=d\omega^{AB}+\omega^A{}_C\wedge\omega^{CB},\\
F^{AB}&=D\sigma^{AB}
+\tau^2\sigma^A{}_C\wedge\sigma^{CB}
+\varepsilon e^A\wedge e^B.
\end{align}
\end{subequations}
In analogy with \eqref{LorentzInvT}, we consider the most general
Lorentz invariant pairing constructed with the Levi-Civita tensor,
\begin{subequations}\label{(A)dSLorentzPair4D}
\begin{align}
\left\langle\mathcal J_{AB}\mathcal J_{CD}\right\rangle
&=\tilde\alpha_0\epsilon_{ABCD},\\
\left\langle\mathcal J_{AB}\mathcal Z_{CD}\right\rangle
&=\tilde\alpha_1\epsilon_{ABCD},\\
\left\langle\mathcal Z_{AB}\mathcal Z_{CD}\right\rangle
&=\tilde\alpha_2\epsilon_{ABCD},
\end{align}
\end{subequations}
where the remaining components vanish. However, if we require
invariance under the whole homogeneous (A)dS--Lorentz subalgebra
spanned by $\mathcal J_{AB}$ and $\mathcal Z_{AB}$, the commutation
relations \eqref{(A)dSLorentzAlg4D} impose the additional condition
\be\label{(A)dSLorentzEnhance4D}
\tilde\alpha_2=\tau^2\tilde\alpha_1.
\ee

Using the pairing \eqref{(A)dSLorentzPair4D}, and discarding the
Lorentz Euler invariant as well as other boundary terms, the
MacDowell--Mansouri action reads
\be\label{MM(A)dSLorentzExpl4D}
\ba
S_{MM}^{(A)dS-Lorentz}={}&
2\tilde\alpha_1\int_{\mathcal M_4}\epsilon_{ABCD}\left(
\varepsilon R^{AB}\wedge e^C\wedge e^D
+\tau^2R^{AB}\wedge\sigma^C{}_E\wedge\sigma^{ED}\right)\\
&+\tilde\alpha_2\int_{\mathcal M_4}\epsilon_{ABCD}\left(
D\sigma^{AB}\wedge D\sigma^{CD}
+2\varepsilon D\sigma^{AB}\wedge e^C\wedge e^D
\right.\\
&\hspace{37mm}\left.
+2\varepsilon\tau^2\sigma^A{}_E\wedge\sigma^{EB}
\wedge e^C\wedge e^D
+e^A\wedge e^B\wedge e^C\wedge e^D\right).
\ea
\ee
Notice also that the Bianchi identity $DR^{AB}=0$ allows us to
discard terms proportional to $R^{AB}\wedge D\sigma^{CD}$.
For later convenience, let us also consider the identity
\be\label{(A)dSLorentzBoundary4D}
\epsilon_{ABCD}\left(
D\sigma^{AB}\wedge D\sigma^{CD}
+2R^{AB}\wedge\sigma^C{}_E\wedge\sigma^{ED}\right)=d\left(\epsilon_{ABCD}\,
\sigma^{AB}\wedge D\sigma^{CD}\right).
\ee

\paragraph{Lorentz invariant limit and dAKL action.}

Let us first keep the coupling constants $\tilde\alpha_1$ and
$\tilde\alpha_2$ independent and take the limit $\tau\to0$ in
the action \eqref{MM(A)dSLorentzExpl4D}. We obtain
\be\label{(A)dSLorentzLimitI4D}
\ba
\lim_{\tau\to0}S_{MM}^{(A)dS-Lorentz}={}&
2\varepsilon\tilde\alpha_1\int_{\mathcal M_4}
\epsilon_{ABCD}R^{AB}\wedge e^C\wedge e^D\\
&+\tilde\alpha_2\int_{\mathcal M_4}\epsilon_{ABCD}\left(
D\sigma^{AB}\wedge D\sigma^{CD}
+2\varepsilon D\sigma^{AB}\wedge e^C\wedge e^D
\right.\\
&\hspace{37mm}\left.
+e^A\wedge e^B\wedge e^C\wedge e^D\right).
\ea
\ee
This reproduces the dAKL action \eqref{MMMaxwell4D} for both
the anti-de Sitter and de Sitter branches. Notice that in this
prescription the term $R\wedge\sigma\wedge\sigma$ is of higher
order in $\tau$ than the term $D\sigma\wedge D\sigma$. Thus, the
latter survives the contraction for generic values of
$\tilde\alpha_2$.

\paragraph{Expansion of (A)dS--Lorentz invariant action.}

Let us now impose the condition \eqref{(A)dSLorentzEnhance4D},
so that the pairing is invariant under the homogeneous
(A)dS--Lorentz subalgebra for nonzero $\tau$. In order to retain
an independent Einstein--Hilbert contribution at subleading
order, we consider the expansion
\be
\tilde\alpha_1=\varepsilon(\beta_0+\tau^2\beta_1),
\ee
where $\beta_0$ and $\beta_1$ are independent constants.
Using the identity \eqref{(A)dSLorentzBoundary4D} and neglecting
the corresponding boundary term, the action \eqref{MM(A)dSLorentzExpl4D} boils down to
\be\label{(A)dSLorentzActionII4D}
\ba
S=(\beta_0+\tau^2\beta_1)
\int_{\mathcal M_4}\epsilon_{ABCD}\bigg[
&2R^{AB}\wedge e^C\wedge e^D\\
&+\tau^2\left(
2D\sigma^{AB}\wedge e^C\wedge e^D
+\varepsilon e^A\wedge e^B\wedge e^C\wedge e^D
\right)\\
&+2\tau^4\sigma^A{}_E\wedge\sigma^{EB}
\wedge e^C\wedge e^D
\bigg].
\ea
\ee
For finite $\tau$, this action is equivalent, up to boundary
terms and redefinitions of the fields and coupling constants,
to a four-dimensional Born--Infeld action based on the
(A)dS--Lorentz algebra, whose anti-de Sitter branch was considered
in \cite{Salgado:2014qqa}. Expanding
\eqref{(A)dSLorentzActionII4D} in powers of $\tau^2$ gives
\be\label{(A)dSLorentzExpansion4D}
S=\int_{\mathcal M_4}
\left(L_{(0)}+\tau^2L_{(1)}
+\mathcal O(\tau^4)\right),
\ee
where the leading term is the Einstein-Cartan action
\be\label{(A)dSLorentzL0}
L_{(0)}=2\beta_0\epsilon_{ABCD}
R^{AB}\wedge e^C\wedge e^D
\ee
whereas the next-to-leading order reads
\be\label{(A)dSLorentzL1}
L_{(1)}=\epsilon_{ABCD}\left(
2\beta_1R^{AB}\wedge e^C\wedge e^D
+2\beta_0D\sigma^{AB}\wedge e^C\wedge e^D
+\varepsilon\beta_0 e^A\wedge e^B\wedge e^C\wedge e^D
\right).
\ee
In this case, the leading order in the expansion is the
Einstein--Cartan Lagrangian without cosmological constant,
whereas at next-to-leading order we obtain a Maxwellian extension
of Einstein--Cartan gravity with a cosmological term. Notice that
the Einstein--Hilbert contribution at leading order is controlled
by $\beta_0$, whereas $\beta_1$ allows us to retain an independent
Einstein--Hilbert contribution at next-to-leading order. Unlike the dAKL theory \eqref{MMMaxwell4D}, this Lagrangian
does not contain a term quadratic in $D\sigma^{AB}$.

Although the full action \eqref{(A)dSLorentzActionII4D} is invariant,
up to boundary terms, under the homogeneous (A)dS--Lorentz
subalgebra, $L_{(1)}$ is not invariant by itself under the
homogeneous Maxwell subalgebra. Indeed, using the transformations
\eqref{MaxAlgGT}, the variation under $\zeta^{AB}$ reads
\be\label{(A)dSLorentzL1Variation4D}
\delta_\zeta L_{(1)}
=2\beta_0\epsilon_{ABCD}
R^{[A}{}_E\zeta^{E|B]}\wedge e^C\wedge e^D,
\ee
which does not vanish off shell. In the full expansion
\eqref{(A)dSLorentzExpansion4D}, this variation is cancelled by
the subleading part of the transformation of $L_{(0)}$, which
is proportional to $\tau^2$. As we will see in the following
sections, the expansion of the vierbein yields an additional
vector gauge field $k^A$. Including this field will allow us
to construct a subleading Lagrangian which is invariant by itself
under the homogeneous Maxwell subalgebra.

From the algebraic point of view, the introduction of the additional
vector gauge field $k^A$ corresponds to enlarging the Maxwell algebra
with an additional Lorentz-vector generator $\mathcal K_A$. This
leads to an extension of the Maxwell algebra whose commutation
relations are obtained by supplementing \eqref{MaxAlg} with
\be\label{ExtendedMaxAlg}
[\mathcal J_{AB},\mathcal K_C]
=\eta_{C[B}\mathcal K_{A]},
\qquad
[\mathcal Z_{AB},\mathcal P_C]
=\eta_{C[B}\mathcal K_{A]},
\ee
where the remaining new commutators vanish. Notice that the sign
$\varepsilon$ entering the commutator between translations in
\eqref{MaxAlg} can now be absorbed by simultaneously redefining
the generators $\mathcal Z_{AB}$ and $\mathcal K_A$.
The five-dimensional version of this algebra was considered in
\cite{Edelstein:2006se,Izaurieta:2009hz,Salgado:2014qqa} in the
context of Lie algebra expansions of Chern--Simons AdS gravity.
In what follows, we will refer to this algebra as the extended
Maxwell algebra.

The corresponding extension of the gauge connection
\eqref{MaxwellConnection} and the curvature two-form
\eqref{MaxwellCurvature} read
\be\label{ExtendedMaxwellConnection}
\mathcal A=e^A\mathcal P_A
+\frac12\omega^{AB}\mathcal J_{AB}
+\frac12\sigma^{AB}\mathcal Z_{AB}
+k^A\mathcal K_A,
\ee
and
\be\label{ExtendedMaxwellCurvature}
\mathcal F=T^A\mathcal P_A
+\frac12R^{AB}\mathcal J_{AB}
+\frac12F^{AB}\mathcal Z_{AB}
+H^A\mathcal K_A,
\ee
respectively, where $T^A$, $R^{AB}$ and $F^{AB}$ are given by
\eqref{MaxAlgF}, whereas the curvature associated with the
additional gauge field $k^A$ reads
\be\label{ExtendedMaxwellCurvatureG}
H^A=Dk^A+\sigma^A{}_B\wedge e^B.
\ee
Notice that the homogeneous subalgebra of the extended Maxwell
algebra is still spanned by the generators $\mathcal J_{AB}$ and
$\mathcal Z_{AB}$. However, unlike in the Maxwell case, the latter
now act non-trivially on the vector sector of the algebra.
In particular, under the gauge transformations generated by
$\mathcal Z_{AB}$, the additional gauge field transforms as
\be\label{ExtendedMaxwellGTk}
\delta_\zeta k^A=-\zeta^A{}_B e^B.
\ee

Taking advantage of this transformation, it is possible to
construct an extension of the action associated with the
Lagrangian $L_{(1)}$ in \eqref{(A)dSLorentzL1} which is invariant
under the homogeneous subalgebra of the extended Maxwell algebra.
It reads
\be\label{ExtendedMaxwellAction4D}
\ba
S_{Ext-Maxwell}&=
2\beta_1\int_{\mathcal M_4}\epsilon_{ABCD}
R^{AB}\wedge e^C\wedge e^D\\
&\hskip-.3truecm+\beta_0\int_{\mathcal M_4}\epsilon_{ABCD}\left(
2D\sigma^{AB}\wedge e^C\wedge e^D
+4R^{AB}\wedge e^C\wedge k^D
+\varepsilon e^A\wedge e^B\wedge e^C\wedge e^D
\right).
\ea
\ee
Indeed, the variation of the additional term involving $k^A$
under \eqref{ExtendedMaxwellGTk} precisely cancels the variation
\eqref{(A)dSLorentzL1Variation4D}. Thus, unlike the dAKL action
\eqref{MMMaxwell4D} for generic values of the coupling constants,
the action \eqref{ExtendedMaxwellAction4D} is invariant under
the homogeneous Maxwell subalgebra.

As we will see in the following sections, both the Maxwell algebra
and its extension \eqref{ExtendedMaxAlg} naturally arise when
considering the expansion of the (A)dS algebra and its associated
gravitational gauge fields in powers of the cosmological constant.
In this context, the gauge fields $\sigma^{AB}$ and $k^A$ will
correspond to the next-to-leading order terms in the expansion of
the spin connection and the vierbein, respectively.
Whether both fields contribute to the expanded action at a given
order will depend on the particular gravitational model under
consideration.

\section{Expansion of (A)dS gravity in the cosmological constant}
\label{ssec:CCExp}
%%%%%%%%%%%%%%%%%%%%%%%%%%%%%%

%%%%%%%%%%%%%%%%%%%%%%%%%%%%%%

In this section, we show that Maxwellian gravity models can be interpreted as the next-to-leading order in the cosmological constant expansion of (A)dS gravity and extend the construction to all orders in the expansion of the gravitational gauge fields.

\subsection{Expansion of the gauge fields}
We will consider a generic expansion of a gravitational Lagrangian $\mathcal L$ written in terms of a set of fields $\Phi^\mathcal{I}$, which can be Taylor expanded in powers of a parameter $\sigma$ around $\sigma=0$ \cite{Hansen:2019svu}
\be\label{expPhi}
\Phi^\mathcal{I}(\sigma,x)= \Phi^\mathcal{I}_{(0)}(x)+\sigma \Phi^\mathcal{I}_{(1)}(x)+ \sigma^2 \Phi^\mathcal{I}_{(2)}(x)+\cdots
\ee
Consequently, the Lagrangian density $\mathcal{L}(\sigma)\equiv \mathcal{L}[\sigma,\Phi^\mathcal{I}(\sigma,x),\partial \Phi^\mathcal{I}(\sigma,x)]$ can be expanded as
\be
\mathcal L(\sigma)=\mathcal L(0)+\sigma \mathcal L'(0)+\frac{1}{2}\sigma^2\mathcal L''(0)+O(\sigma^3)
\ee
where primes denote total derivatives with respect to $\sigma$, evaluated at $\sigma=0$.

Notice that such an expansion also provides a systematic way of
obtaining solutions of the expanded theories from solutions of
the original theory. Indeed, considering the expansion of the action,
\be
S[\sigma,\Phi(\sigma)]=\sum_{n=0}^\infty\sigma^n S_{(n)},
\ee
and treating the fields $\Phi^\mathcal I_{(m)}$ as independent
fields, we find
\be\label{ExpandedEOM}
\frac{\delta S_{(n)}}{\delta\Phi^\mathcal I_{(m)}}
=\left[
\frac{\delta S[\sigma,\Phi]}{\delta\Phi^\mathcal I}
\bigg|_{\Phi=\Phi(\sigma)}
\right]_{(n-m)},
\qquad n\geq m,
\ee
where the subscript on the right-hand side denotes the corresponding
coefficient in the expansion of the original equations of motion
in terms of the rescaled fields. Here we have used the fact that, at fixed $\sigma$,
a variation of the full field $\Phi^\mathcal I(\sigma)$
in which only the component $\Phi^\mathcal I_{(m)}$ is varied
takes the form
$\delta\Phi^\mathcal I(\sigma)
=\sigma^m\delta\Phi^\mathcal I_{(m)}$. Thus, provided the
rescaled action and a solution of the original theory admit
regular formal expansions, the expanded fields satisfy the
equations of motion obtained from the corresponding orders in
the expansion of the action. As we will see in the following
sections, this allows us to construct solutions of different
Maxwellian gravity theories starting from known solutions of
the original gravitational models.

On the other hand, a given model might admit a gauge theoretical description in terms of Lie algebra valued fields
\be\label{AIgen}
\mathcal A=\mathcal A^\mathcal{I} T_\mathcal{I}
\ee
where $T_\mathcal{I}$ are the generators of some Lie algebra
\be\label{GenLieAlg}
[T_\mathcal{I},T_\mathcal{J}]= f^\mathcal{K}{}_{\mathcal{I}\mathcal{J}} T_\mathcal{K}.
\ee
Consider now that the fields $\mathcal A^\mathcal{I}$ are related to the fields $\Phi^\mathcal{I}$ by means of a certain rescaling rule
\be\label{alphasDef}
\mathcal A^\mathcal{I}= \sigma^{\alpha_\mathcal{I}} \Phi^\mathcal{I}
\ee
with $\alpha_\mathcal I$ a set of constants. Such a rescaling defines the dual rescaling of the Lie algebra generators,
\be\label{RescaledGen}
T_\mathcal I=\sigma^{-\alpha_\mathcal I}L_\mathcal I.
\ee
Notice that in expressions like \eqref{GenLieAlg}, repeated Lie algebra indices are understood to be summed over according to the Einstein convention. However, indices appearing in the rescaling exponents $\alpha_{\mathcal I}$, as in \eqref{alphasDef} or \eqref{RescaledGen}, do not imply summation. 

The rescaled generators $L_\mathcal I$ satisfy the commutation
relations
\be
[L_\mathcal I,L_\mathcal J]
=\sigma^{\alpha_\mathcal I+\alpha_\mathcal J-\alpha_\mathcal K}
f^\mathcal K{}_{\mathcal I\mathcal J}L_\mathcal K.
\ee
In the limit $\sigma\rightarrow0$, provided the rescaling defines
a consistent contraction, these generators satisfy a different
Lie algebra
\be
[L_\mathcal{I},L_\mathcal{J}]= h^\mathcal{K}{}_{\mathcal{I}\mathcal{J}} L_\mathcal{K},\qquad
 h^\mathcal{K}{}_{\mathcal{I}\mathcal{J}} = \lim_{\sigma\rightarrow0} \sigma^{\alpha_\mathcal{I}+\alpha_\mathcal{J}-\alpha_\mathcal{K}} f^\mathcal{K}{}_{\mathcal{I}\mathcal{J}}
\ee

Using the expansion \eqref{expPhi} in the gauge connection
\eqref{AIgen}, we obtain
\be
\mathcal A=\Phi^\mathcal I_{(0)}L_\mathcal I^{(0)}
+\Phi^\mathcal I_{(1)}L_\mathcal I^{(1)}
+\Phi^\mathcal I_{(2)}L_\mathcal I^{(2)}+\cdots
=\sum_{n=0}^\infty\Phi^\mathcal I_{(n)}L_\mathcal I^{(n)}.
\ee
where we have defined the infinite set of expanded Lie algebra generators
\be\label{expandedGen}
L_\mathcal{I}^{(n)}\equiv  T_\mathcal{I}\otimes \sigma ^{\alpha_\mathcal{I} + n} = L_\mathcal{I}\otimes \sigma ^n
\ee
which in general will satisfy commutation relations of the form
\be\label{expandedAlg}
[L_\mathcal{I}^{(m)}, L_\mathcal{J}^{(n)}]= f^\mathcal{K}{}_{\mathcal{I}\mathcal{J}}\,L_{\mathcal{K}}^{(m+n+\alpha_\mathcal{I}+\alpha_\mathcal{J}-\alpha_\mathcal{K})}
\ee
Here we consider rescalings for which
$\alpha_\mathcal I+\alpha_\mathcal J-\alpha_\mathcal K$
is a non-negative integer whenever
$f^\mathcal K{}_{\mathcal I\mathcal J}\neq0$, so that the
expanded algebra closes on the generators \eqref{expandedGen}
with non-negative integer levels.

\subsubsection{Warm up example: Non-relativistic expansion of Poincar\'e}
As a warm up example, we review the non-relativistic expansion of the Poincar\'e symmetry in $D$ dimensions. In this case the gauge fields of the theory are the vielbein $e^A$ and the spin connection $\omega^{AB}$, which are encoded in the gauge connection \eqref{AIgen}
\be\label{APoincare}
\mathcal A= e^A \mathcal P_A + \frac12 \omega^{AB} \mathcal J_{AB}.
\ee
where $\mathcal J_{AB}$ and $\mathcal P_{A}$ stand for Lorentz generators and Poincar\'e translations, respectively, and satisfy the commutation relations
\be \label{PoincareAlg}
[\mathcal J_{AB}, \mathcal J_{CD}] = \eta_{[A[C } \mathcal J_{D]B]}\, ,\quad
[\mathcal J_{AB}, \mathcal P_{C}]  = \eta_{C[B} \mathcal P_{A]}\,
\ee
After splitting tangent space indices into space and time components $A=(0,a)$, $a=1,\dots,D-1$, the fields $\mathcal A^\mathcal{I}$ in \eqref{AIgen} correspond to
\be
\mathcal A^\mathcal{I} = \{e^0,e^a,\omega^{0a},\omega^{ab}\}
\ee
The non-relativistic expansion of the Poincar\'e gravitational gauge fields corresponds to the following $1/c$ series for the vielbein and spin connection components \cite{Bergshoeff:2019ctr,Gomis:2019nih,Hansen:2020wqw}
\begin{multicols}{2}
\begin{subequations}\label{ExpFieldsNR1}
\setlength{\abovedisplayskip}{-14pt}
\allowdisplaybreaks
\begin{align}
e^0 &= \sum_{m=0}^{\infty} c^{-2m+1}\,\tau_{(m)}, \\
e^a &= \sum_{m=0}^{\infty} c^{-2m}\,e^{a}_{(m)}, \\
\omega^{0a} &= \sum_{m=0}^{\infty} c^{-2m-1}\,\omega^{a}_{(m)}, \\
\omega^{ab} &= \sum_{m=0}^{\infty} c^{-2m}\,\omega^{ab}_{(m)}.
\end{align}
\end{subequations}
\end{multicols}
In order to define the expansion in terms of a dimensionless parameter $\sigma$, we follow \cite{Hansen:2020pqs} and consider $c$ to be the following rescaling of the physical speed of light $c_{phys}$,
\be\label{Defcphys}
c=\sigma^{-1/2} c_{phys}.
\ee
Thus, setting $c_{phys}=1$ leads to $\sigma=c^{-2}$. Now we can compare this expansion with the gauge field expansion \eqref{expPhi}. This has the form
\be\label{expPhi2}
\Phi^\mathcal{I}=\sum_{m=0}^\infty c^{-2m}\Phi^\mathcal{I}_{(m)}
\ee
for all the fields in the theory. Therefore, this requires introducing a different set of vielbein and spin connection fields
\be\label{PreNRvar}
\Phi^\mathcal{I} = \{\tilde e^0,\tilde e^a,\tilde \omega^{0a},\tilde \omega^{ab}\}
\ee
for which \eqref{expPhi2} implies\footnote{Notice that the expansion of the Poincar\'e gauge fields used in \cite{Bergshoeff:2019ctr} differs from the one used here by a global rescaling of both space and time translations. Such rescaling does not affect the form of the Poincar\'e algebra or the infinite dimensional symmetry \eqref{expandedNR}.}
\begin{multicols}{2}
\begin{subequations}\label{ExpFieldsNR2}
\setlength{\abovedisplayskip}{-14pt}
\allowdisplaybreaks
\begin{align}
\tilde e^0 &= \sum_{m=0}^{\infty} c^{-2m}\,\tau_{(m)}, \\
\tilde e^a &= \sum_{m=0}^{\infty} c^{-2m}\,e^{a}_{(m)}, \\
\tilde \omega^{0a} &= \sum_{m=0}^{\infty} c^{-2m}\,\omega^{a}_{(m)}, \\
\tilde \omega^{ab} &= \sum_{m=0}^{\infty} c^{-2m}\,\omega^{ab}_{(m)}.
\end{align}
\end{subequations}
\end{multicols}\noindent
and where we have introduced the infinite set of fields
\be
\Phi^\mathcal{I}_{(m)}= \{\tau_{(m)}, e^a_{(m)},\omega^a_{(m)},\omega^{ab}_{(m)}\}
\ee
These correspond to a generalization of the pre-non-relativistic variables introduced in \cite{Hansen:2020pqs} to include the spin-connection components. The latter admit the same expansion in powers of $c^{-2}$ as the pre-non-relativistic vielbein, as can be inferred from the vielbein postulate associated with the pre-non-relativistic affine connection. The relation between the gauge fields entering the Poincar\'e gauge connection \eqref{APoincare} and the tilded fields is
\begin{multicols}{2}
\begin{subequations}\label{rescalingNRfields}
\setlength{\abovedisplayskip}{-14pt}
\allowdisplaybreaks
\begin{align}
e^0 &= c \tilde e^0
, \\
e^a &= \tilde e^a
, \\
\omega^{0a} &=c^{-1} \tilde \omega^{0a}
, \\
\omega^{ab} &= \tilde \omega^{ab}
.
\end{align}
\end{subequations}
\end{multicols}\noindent
and defines the dual rescaling of Lie algebra generators that connect the Poincar\'e and the Galilean symmetry \cite{inonuWigner,bacry1968possible}.
\begin{multicols}{2}
\begin{subequations}\label{rescalingNRgen}
\setlength{\abovedisplayskip}{-14pt}
\allowdisplaybreaks
\begin{align}
\mathcal P_0&= c^{-1} H
, \\
\mathcal P_a &= P_a
, \\
\mathcal J_{0a} &=c B_a
, \\
\mathcal J_{ab} &= J_{ab}
.
\end{align}
\end{subequations}
\end{multicols}
These relations define the rescaling coefficients \eqref{alphasDef} that in this example read
\be
\alpha_H=-1/2, \quad
\alpha_P= 0, \quad
\alpha_B=1/2, \quad
\alpha_J= 0.
\ee
Thus, the expanded generators \eqref{expandedGen} in this case have the form $H^{(m)}$, $P_a^{(m)}$, $B_a^{(m)}$, $J_{ab}^{(m)}$ and the algebra \eqref{expandedAlg} takes the form \cite{Hansen:2019vqf,Gomis:2019fdh,Gomis:2019sqv}

\begin{multicols}{2}
\begin{subequations}\label{expandedNR}
\setlength{\abovedisplayskip}{-14pt}
\allowdisplaybreaks
\begin{align}
[  J^{(m)}_{ab},   P^{(n)}_{c}]&= \delta_{c[b}    P^{(m+n)}_{a]}\, ,\\
[  J^{(m)}_{ab},   J^{(n)}_{cd}]&=\delta_{[a[c}    J^{(m+n)}_{d]b]}\, ,\\
[  B^{(m)}_{a},   P^{(n)}_{b}]&=\delta_{ab}    H^{(m+n+1)}\, , \\
[  B^{(m)}_{a},   H^{(n)}]&=   P^{(m+n)}_{a}\, ,\\
[  J^{(m)}_{ab},   B^{(n)}_{c}]&=\delta_{c[b}    B^{(m+n)}_{a]}\, ,\\
[  B^{(m)}_{a},   B^{(n)}_{b}]&=    J^{(m+n+1)}_{ab}
\end{align}
\end{subequations}
\end{multicols}\noindent

A similar construction holds in the Carrollian case \cite{Gomis:2019nih,Hansen:2021fxi}, where the pre-ultra-relativistic variables introduced in \cite{Hansen:2021fxi} can be extended to include the spin-connection components through the vielbein postulate associated with the pre-ultra-relativistic affine connection. The rescalings relating the resulting set of variables to their relativistic counterparts are dual to those relating the relativistic and Carrollian generators through the corresponding contraction procedure.

\subsection{Expansion of (A)dS in the cosmological constant}

Following the steps outlined in the previous subsections, we can construct the cosmological constant expansion of (A)dS gravity by starting from the contraction that relates the (A)dS and Poincar\'e algebras \cite{bacry1968possible}.

In $D$ spacetime dimensions, the (A)dS algebra is spanned by the Lorentz generators $\mathbb J_{AB}$ and the (A)dS translation generators $\mathbb P_A$, satisfying the commutation relations
\be\label{(A)dSAlg}
[\mathbb J_{AB}, \mathbb J_{CD}]=\eta_{[A[C} \mathbb J_{D]B]}, \qquad
[\mathbb J_{AB}, \mathbb P_C]=\eta_{C[B} \mathbb P_{A]}, \qquad
[\mathbb P_A, \mathbb P_B]= \varepsilon \mathbb J_{AB},
\ee
where $\varepsilon=+1$ and $\varepsilon=-1$ correspond to the anti-de Sitter and de Sitter algebras, respectively.

In analogy with the gauging of the Poincar\'e algebra, we introduce an (A)dS Lie algebra valued connection one-form
\be\label{A(A)dS}
\mathcal A = E^A \mathbb P_A+ \frac12 \Omega^{AB} \mathbb J_{AB},
\ee
where $E^A$ and $\Omega^{AB}$ denote the (A)dS vielbein and spin connection, respectively. The corresponding curvature two-form is given by
\be
\mathcal F= d\mathcal A + \mathcal A \wedge \mathcal A
=\mathcal T^A \mathbb P_A +\frac12 \mathcal R^{AB} \mathbb J_{AB},
\ee
with
\begin{subequations}\label{(A)dSRandT}
\begin{align}
&\mathcal T^A= d E^A + \Omega^A{}_B\wedge E^B, \\
&\mathcal R^{AB}= R^{AB}(\Omega)+\varepsilon E^A \wedge E^B, \quad
R^{AB}(\Omega)=d\Omega^{AB}+\Omega^A{}_C\wedge\Omega^{CB}.
\end{align}
\end{subequations}

Under an infinitesimal gauge transformation
$\delta\mathcal A=d\mathcal G
+[\mathcal A,\mathcal G]$, with
\be\label{(A)dSGaugeParam}
\mathcal G=\lambda^A\mathbb P_A
+\frac12\lambda^{AB}\mathbb J_{AB},
\ee
the vielbein and spin connection transform as
\begin{subequations}\label{(A)dSGT}
\begin{align}
\delta E^A&=d\lambda^A
+\Omega^A{}_B\lambda^B-\lambda^A{}_BE^B,\\
\delta\Omega^{AB}&=d\lambda^{AB}
+\Omega^A{}_C\lambda^{CB}
+\Omega^B{}_C\lambda^{AC}
+\varepsilon E^{[A}\lambda^{B]}.
\end{align}
\end{subequations}
Here $\lambda^A$ and $\lambda^{AB}$ denote the gauge
parameters associated with the (A)dS translations and
Lorentz transformations, respectively.

In order to construct the cosmological constant expansion of the gravitational gauge fields, we follow the same strategy as in the non-relativistic case (see Eq. \eqref{Defcphys}) and introduce the dimensionless parameter $\sigma$ by considering
the following rescaling of the (A)dS radius,
\be\label{elldimensionless}
\ell=\sigma^{-1/2}\ell_{\mathrm{phys}},
\ee
where $\ell_{\mathrm{phys}}$ denotes a fixed reference length scale.
By measuring lengths in units of $\ell_{\mathrm{phys}}$, i.e.,
setting $\ell_{\mathrm{phys}}=1$, we can define an expansion in powers of the dimensionless parameter $\sigma=\ell^{-2}$, with the flat limit corresponding to $\sigma\rightarrow0$.

Following the general prescription \eqref{expPhi}, we introduce a set of vielbein and spin connection variables
\be
\Phi^\mathcal{I}=\{\bar E^A,\bar \Omega^{AB}\},
\ee
which admit an expansion in integer powers of $\sigma$,
\be\label{PreFlatVar}
\bar E^A= \sum_{m=0}^{\infty} \ell^{-2m}\, e^A_{(m)} ,\qquad
\bar \Omega^{AB}= \sum_{m=0}^{\infty} \ell^{-2m} \omega^{AB}_{(m)}.
\ee
In analogy with the pre-non-relativistic variables \eqref{PreNRvar} introduced in the previous subsection, we will refer to $\bar E^A$ and $\bar\Omega^{AB}$ as pre-flat variables.

On the other hand, the rescaling of the (A)dS generators underlying the contraction to the Poincar\'e algebra can be written as
\be\label{resc(A)dSgen}
\mathbb P_A =\sigma^{-1/2} \mathcal P_A,\qquad
\mathbb J_{AB} =\mathcal J_{AB}.
\ee
In terms of the rescaled generators, the commutator between translations takes the form
\be
[\mathcal P_A,\mathcal P_B]=\varepsilon\sigma\mathcal J_{AB},
\ee
while the remaining commutation relations retain their original form. Thus, in the limit $\sigma\rightarrow0$, we recover the Poincar\'e algebra \eqref{PoincareAlg}, independently of the choice of the anti-de Sitter or de Sitter branch.

The rescaling \eqref{resc(A)dSgen} defines the dual rescaling of the corresponding gauge fields, relating the (A)dS vielbein $E^A$ and spin connection $\Omega^{AB}$ entering the gauge connection \eqref{A(A)dS} to the pre-flat variables \eqref{PreFlatVar},
\be\label{resc(A)dSfields}
E^A=\ell^{-1} \bar E^A,\qquad
\Omega^{AB}= \bar \Omega^{AB}.
\ee
In particular, the spacetime metric in the flat limit is defined
in terms of the leading order of the pre-flat vielbein.
This leads to the following expansion of the (A)dS gravitational gauge fields in inverse powers of the (A)dS radius,
\be\label{ExpFieldsEll}
E^A= \sum_{m=0}^{\infty} \ell^{-2m-1}\, e^A_{(m)}, \qquad
\Omega^{AB}= \sum_{m=0}^{\infty} \ell^{-2m} \omega^{AB}_{(m)}.
\ee
Moreover, the relations \eqref{resc(A)dSfields} determine the rescaling coefficients \eqref{alphasDef}, which in this case read
\be
\alpha_{\mathcal P}= 1/2 , \qquad \alpha_{\mathcal J}=0.
\ee
The expanded generators \eqref{expandedGen} are therefore given by
\be
\mathcal J_{AB}^{(m)}=\mathbb J_{AB}\otimes\sigma^m,\qquad
\mathcal P_A^{(m)}=\mathbb P_A\otimes\sigma^{m+1/2},
\ee
and the expanded algebra \eqref{expandedAlg} takes the form
\begin{subequations}\label{PoincareInftyAlg}
\begin{align}
[ \mathcal J^{(m)}_{AB},   \mathcal J^{(n)}_{CD}]&=\eta_{[A[C} \mathcal J^{(m+n)}_{D]B]}\, ,\\
[ \mathcal J^{(m)}_{AB},   \mathcal P^{(n)}_C]&= \eta_{C[B} \mathcal P^{(m+n)}_{A]}\, ,\\
[ \mathcal P^{(m)}_A,   \mathcal P^{(n)}_B]&=\varepsilon \mathcal J_{AB}^{(m+n+1)}.
\end{align}
\end{subequations}
This is precisely the $\textit{Poincar\'e}_\infty$ algebra considered in \cite{Gomis:2020wrv}. We have thus shown that, in the same way as the expanded algebra \eqref{expandedNR} underlies the non-relativistic expansion of the Poincar\'e gravitational gauge fields, the $\textit{Poincar\'e}_\infty$ algebra underlies the cosmological constant expansion \eqref{ExpFieldsEll} of the (A)dS gravitational gauge fields.

Notice that finite truncations of the vielbein and spin
connection expansions \eqref{ExpFieldsEll}, as well as of
the $\textit{Poincar\'e}_\infty$ algebra \eqref{PoincareInftyAlg}, were
already considered in Ref.~\cite{Edelstein:2006se} in the
context of Lie algebra expansions of five-dimensional
Chern--Simons AdS gravity and its generalization to
higher odd spacetime dimensions.

By taking the quotient of this infinite-dimensional algebra with respect to suitable ideals, it is possible to construct finite-dimensional extensions of the Poincar\'e algebra. The simplest non-trivial example is the Maxwell algebra \eqref{MaxAlg}, which is obtained by retaining the generators
\be
\mathcal J_{AB}\equiv\mathcal J_{AB}^{(0)},\qquad
\mathcal P_A\equiv\mathcal P_A^{(0)},\qquad
\mathcal Z_{AB}\equiv\mathcal J_{AB}^{(1)}.
\ee
More precisely, this corresponds to taking the quotient of
\eqref{PoincareInftyAlg} by the ideal spanned by the generators
$\mathcal J_{AB}^{(m)}$ with $m\geq2$ and
$\mathcal P_A^{(m)}$ with $m\geq1$.
Notice that the sign $\varepsilon$ is retained in the commutator
between translations, consistently with the convention introduced
in \eqref{MaxAlg}.

Similarly, the extended Maxwell algebra \eqref{ExtendedMaxAlg}
introduced in Section~\ref{sec:Maxwell4D} is obtained by also
retaining the generators
\be
\mathcal K_A\equiv\mathcal P_A^{(1)}.
\ee
In this case, we take the quotient of \eqref{PoincareInftyAlg}
by the ideal spanned by $\mathcal J_{AB}^{(m)}$ and
$\mathcal P_A^{(m)}$ with $m\geq2$. Indeed, the commutation
relations \eqref{PoincareInftyAlg} imply that
\be
[\mathcal J_{AB}^{(0)},\mathcal P_C^{(1)}]
=\eta_{C[B}\mathcal P_{A]}^{(1)},
\qquad
[\mathcal J_{AB}^{(1)},\mathcal P_C^{(0)}]
=\eta_{C[B}\mathcal P_{A]}^{(1)},
\ee
which reproduce precisely the additional commutators in
\eqref{ExtendedMaxAlg}. The expansion of the gravitational gauge
fields associated with this algebra is therefore given by
\be\label{GFexpExtMax}
E^A=\ell^{-1}e^A+\ell^{-3}k^A,\qquad
\Omega^{AB}=\omega^{AB}+\ell^{-2}\sigma^{AB},
\ee
where we have identified the expanded gauge fields as
\be
e^A_{(0)}=e^A,\qquad
e^A_{(1)}=k^A, \qquad
\omega^{AB}_{(0)}=\omega^{AB},\qquad
\omega^{AB}_{(1)}=\sigma^{AB}.
\ee
Thus, the additional vector gauge
field $k^A$ entering the extended Maxwell connection
\eqref{ExtendedMaxwellConnection} arises as the first
subleading contribution to the (A)dS vielbein, whereas the fields $e^A$, $\omega^{AB}$ and $\sigma^{AB}$ are precisely the gauge fields entering the Maxwell connection \eqref{MaxwellConnection}, with the Maxwellian gauge field arising as the first subleading contribution to the (A)dS spin connection.

\paragraph{Expansion of the curvature.}

The expansion of the (A)dS gravitational gauge fields
\eqref{ExpFieldsEll} induces a corresponding expansion of
the (A)dS curvature two-form. Using the expressions
\eqref{(A)dSRandT}, one finds
\be\label{ExpCurvEll}
\mathcal T^A=\sum_{m=0}^\infty \ell^{-2m-1}\,T^A_{(m)},
\qquad
\mathcal R^{AB}=\sum_{m=0}^\infty \ell^{-2m}\,R^{AB}_{(m)},
\ee
where the expanded curvature components are given by
\be\label{ExpCurvComponents}
\begin{aligned}
T^A_{(m)}&=de^A_{(m)}
+\sum_{n=0}^{\infty}\omega^A{}_{B(n)}\wedge e^B_{(m-n)},\\
R^{AB}_{(m)}&=R^{AB}(\omega)_{(m)}
+\varepsilon\sum_{n=0}^{\infty}
e^A_{(n)}\wedge e^B_{(m-n-1)},\\
R^{AB}(\omega)_{(m)}&=d\omega^{AB}_{(m)}
+\sum_{n=0}^{\infty}
\omega^A{}_{C(n)}\wedge\omega^{CB}_{(m-n)}.
\end{aligned}
\ee
Here, fields and gauge parameters with
negative level indices are understood to vanish.

Restricting the expansion to include next-to-leading-order gauge fields, we obtain
the following curvature components
\be\label{ExpCurvMaxwell}
T^A_{(0)}=T^A,\qquad
R^{AB}_{(0)}=R^{AB},\qquad
R^{AB}_{(1)}=F^{AB},\qquad T^A_{(1)}=H^A,
\ee
where the first three definitions reproduce precisely the components of the Maxwell
curvature two-form \eqref{MaxwellCurvature}. The field strength component $H^A$, defined in \eqref{ExtendedMaxwellCurvatureG}, is associated with the new generator $\mathcal K^A$ in extended Maxwell algebra \eqref{ExtendedMaxAlg}, and can be interpreted as a next-to-leading order
component of the torsion. Thus, in this case the
expansion of the original (A)dS curvature components reads
\be
\begin{aligned}
\mathcal T^A&=\ell^{-1}T^A+\ell^{-3}H^A
+\mathcal O(\ell^{-5}),\\
\mathcal R^{AB}&=R^{AB}+\ell^{-2}F^{AB}
+\mathcal O(\ell^{-4}).
\end{aligned}
\ee

\paragraph{Expansion of the gauge transformations.}

In analogy with the expansion of the gravitational
gauge fields \eqref{ExpFieldsEll}, we consider the
following expansion of the gauge parameters entering
\eqref{(A)dSGaugeParam},
\be\label{ExpGaugeParamEll}
\lambda^A=\sum_{m=0}^{\infty}
\ell^{-2m-1}\lambda^A_{(m)},\qquad
\lambda^{AB}=\sum_{m=0}^{\infty}
\ell^{-2m}\lambda^{AB}_{(m)}.
\ee
Using these expressions, the gauge transformations
\eqref{(A)dSGT} can be expanded in inverse powers of
the (A)dS radius as
\be
\delta E^A=\sum_{m=0}^{\infty}
\ell^{-2m-1}\delta e^A_{(m)},\qquad
\delta\Omega^{AB}=\sum_{m=0}^{\infty}
\ell^{-2m}\delta\omega^{AB}_{(m)},
\ee
where
\begin{subequations}\label{ExpGaugeTransEll}
\begin{align}
\delta e^A_{(m)}={}&d\lambda^A_{(m)}
+\sum_{n=0}^{\infty}\left(
\omega^A_{(n)B}\lambda^B_{(m-n)}
-\lambda^A_{(n)B}e^B_{(m-n)}
\right),\\
\delta\omega^{AB}_{(m)}={}&d\lambda^{AB}_{(m)}
+\sum_{n=0}^{\infty}\bigg(
\omega^A_{(n)C}\lambda^{CB}_{(m-n)}
+\omega^B_{(n)C}\lambda^{AC}_{(m-n)}
+\varepsilon
e^{[A}_{(n)}\lambda^{B]}_{(m-n-1)}\bigg).
\end{align}
\end{subequations}
Here and in what follows, gauge fields and gauge
parameters with negative level indices are understood
to vanish. These transformations are precisely those
associated with the gauging of the expanded algebra
\eqref{PoincareInftyAlg}.

In particular, when restricting the expansion to the
orders associated with the extended Maxwell algebra \eqref{ExtendedMaxAlg}, the
identification of the gauge parameters
\be\label{MaxwellGaugeParamExp}
\lambda^A_{(0)}=\xi^A,\qquad
\lambda^A_{(1)}=\rho^A,\qquad
\lambda^{AB}_{(0)}=\theta^{AB},\qquad
\lambda^{AB}_{(1)}=\zeta^{AB}
\ee
allows us to recover the Maxwell gauge transformations
\eqref{MaxAlgGT} plus the gauge transformation for the vector field $k^A$
\be\label{ExtMaxGaugeTransk}
\delta k^A=D\rho^A+\sigma^A{}_B\xi^B
-\theta^A{}_Bk^B-\zeta^A{}_Be^B.
\ee
This transformation generalizes \eqref{ExtendedMaxwellGTk}
to the case in which we consider all the gauge transformations of the extended Maxwell algebra.

Thus while the Maxwell algebra is associated
with an expansion in which only the next-to-leading order of the
spin connection is retained, its extension \eqref{ExtendedMaxAlg}
naturally arises when considering the next-to-leading order of
both gravitational gauge fields \cite{Edelstein:2006se}. In the following sections we
will see how different gravitational theories based on these
algebras can be obtained by considering the corresponding
expansion of the gravitational actions.
%%%%%%%%%%%%%%%%%%%%%
%%%%%%%%%%%%%%%%%%%%%
%%%%%%%%%%%%%%%%%%%%%
%%%%%%%%%%%%%%%%%%%%%
%%%%%%%%%%%%%%%%%%%%%
%%%%%%%%%%%%%%%%%%%%%

\section{2D gravity models}
\label{sec:Expansion2D}

In this section we develop the cosmological expansion of two-dimensional dilaton gravity models. We first consider Jackiw--Teitelboim gravity in its BF formulation and subsequently extend this construction to more general models in the Poisson--Sigma formulation.

We start with the (A)dS$_2$ algebra, spanned by a Lorentz generator $\mathbb J$ and translation generators $\mathbb P_A$, with $A=0,1$. The commutation relations are
\be
[\mathbb J,\mathbb P_A]=\epsilon_A{}^B\mathbb P_B,\qquad
[\mathbb P_A,\mathbb P_B]=\varepsilon\epsilon_{AB}\mathbb J,
\ee
where we have dualized the antisymmetric Lorentz generator $\mathbb J_{AB}$ introduced in \eqref{(A)dSAlg} and, similarly, the spin connection one-form $\Omega^{AB}$ as follows:
\be
\mathbb J=-\frac12\epsilon^{AB}\mathbb J_{AB},\qquad \Omega=\frac12\epsilon_{AB}\Omega^{AB}.
\ee
Here $\epsilon_{AB}$ is the two-dimensional Levi-Civita symbol with the convention $\epsilon_{01}=1$, and $\varepsilon=\pm1$ distinguishes the AdS and dS branches, respectively. The zweibein and the spin connection can be combined into the gauge connection
\be
\mathcal A=E^A\mathbb P_A+\Omega\mathbb J,
\ee
whose curvature two-form is
\be
\mathcal F=d\mathbb A+\mathcal A\wedge\mathcal A=\mathcal T^A\mathbb P_A+\mathcal R\,\mathbb J,
\ee
where
\be\label{CurvTor1+1}
\mathcal T^A=dE^A-\epsilon^A{}_B\Omega\wedge E^B,\qquad
\mathcal R=R+\frac{\varepsilon}{2}\epsilon_{AB}E^A\wedge E^B,\qquad R=d\Omega.
\ee

Similarly to the dualization of the spin connection,
we can dualize the Lorentz gauge parameter introduced
in \eqref{(A)dSGaugeParam} as $\lambda=\frac12\epsilon_{AB}\lambda^{AB}$. Thus, the gauge parameter takes the form
\be
\mathcal G=\lambda\mathbb J+\lambda^A\mathbb P_A,
\ee
and the
gauge transformations \eqref{(A)dSGT} read
\begin{equation}\label{bf omega and e}
\begin{split}
\delta_{\rm BF}\Omega
&=d\lambda+\varepsilon\epsilon_{AB}E^A\lambda^B,\\
\delta_{\rm BF}E^A
&=d\lambda^A+\epsilon^A{}_B
\left(E^B\lambda-\Omega\lambda^B\right).
\end{split}
\end{equation}

Following \eqref{ExpFieldsEll}, we expand the gauge fields in powers of $\ell^{-1}$ as
\begin{equation}\label{e omega lambda sum}
E^A=\sum_{m=0}^\infty\ell^{-2m-1}e^A_{(m)},\qquad
\Omega=\sum_{m=0}^\infty\ell^{-2m}\omega_{(m)}.
\end{equation}
Similarly, following \eqref{ExpGaugeParamEll}, the
gauge parameters are expanded as
\be
\lambda^A=\sum_{m=0}^\infty\ell^{-2m-1}\lambda^A_{(m)},\qquad
\lambda=\sum_{m=0}^\infty\ell^{-2m}\lambda_{(m)}.
\ee
Inserting these expansions into the gauge transformations \eqref{bf omega and e} gives
\begin{equation}\label{omega_m and e^A_m}
\begin{split}
\delta_{\rm BF}\omega_{(m)}&=d\lambda_{(m)}+\varepsilon\epsilon_{AB}\sum_{p=0}^\infty e^A_{(p)}\lambda^B_{(m-p-1)},\\
\delta_{\rm BF}e^A_{(m)}&=d\lambda^A_{(m)}-\epsilon^A{}_B\sum_{p=0}^\infty\left(\omega_{(p)}\lambda^B_{(m-p)}-e^B_{(p)}\lambda_{(m-p)}\right).
\end{split}
\end{equation}
The curvatures \eqref{CurvTor1+1} can also be expanded in powers of $\ell^{-1}$,
\be
\mathcal R=\sum_{m=0}^\infty\ell^{-2m}R_{(m)},\qquad
\mathcal T^A=\sum_{m=0}^\infty\ell^{-2m-1}T^A_{(m)},
\ee
with
\begin{equation}\label{ExpandedCurv2D}
\begin{split}
R_{(m)}&=d\omega_{(m)}+\frac{\varepsilon}{2}\epsilon_{AB}\sum_{p=0}^\infty e^A_{(p)}\wedge e^B_{(m-p-1)},\\
T^A_{(m)}&=de^A_{(m)}-\epsilon^A{}_B\sum_{p=0}^\infty \omega_{(p)}\wedge e^B_{(m-p)}.
\end{split}
\end{equation}
As before, the gauge fields, gauge parameters and curvatures with negative indices are understood to vanish.

\subsection{$\ell$-expansion of (A)dS$_2$ BF theory}
\label{sec:BF}

The first example corresponds to an (A)dS$_2$ invariant BF theory with action \eqref{GenBFaction}, where in this case $\mathcal B$ is an (A)dS$_2$ algebra valued zero-form,
\be\label{Beq}
\mathcal B=X^A\mathbb P_A+X\mathbb J.
\ee
Here $X$ is the dilaton and $X^A$ are auxiliary Lorentz-vector fields. Their infinitesimal gauge transformations follow from $\delta_{\rm BF}\mathcal B=[\mathcal B,\mathcal G]$ and are given by
\begin{equation}\label{X X^ var}
\delta_{\rm BF}X^A=\epsilon^A{}_B\left(X^B\lambda-X\lambda^B\right),\qquad
\delta_{\rm BF}X=\varepsilon\epsilon_{AB}X^A\lambda^B.
\end{equation}
The non-vanishing components of the invariant bilinear form are
\be\label{IT1+1}
\left\langle\mathbb J,\mathbb J\right\rangle=\mu,\qquad
\left\langle\mathbb P_A,\mathbb P_B\right\rangle=\varepsilon\mu\,\eta_{AB}.
\ee
Using this bilinear form, the action \eqref{GenBFaction} can be written as
\be\label{BFAction2}
S_{\rm BF}=\mu\int_{\mathcal M_2}\left(X\mathcal R+\varepsilon X^A\mathcal T_A\right),
\ee
which describes Jackiw--Teitelboim gravity in first-order form \cite{Fukuyama:1985gg,Isler:1989hq,Chamseddine:1989yz}.

\paragraph{Expansion of the scalar fields.}
The invariant bilinear form \eqref{IT1+1}, which allows us to relate the adjoint and coadjoint representations of the (A)dS$_2$ algebra, becomes degenerate in the flat limit. Indeed, in the basis defined by the rescaling \eqref{resc(A)dSgen}, the invariant bilinear form \eqref{IT1+1} takes the form
\be\label{ContractedPair2D}
\left\langle\mathcal J,\mathcal J\right\rangle=\mu,\qquad
\left\langle\mathcal P_A,\mathcal P_B\right\rangle=\ell^{-2}\varepsilon\mu\,\eta_{AB},
\ee
where $\mathcal J$ denotes the dualized Lorentz generator in the contracted basis. In the limit $\ell\to\infty$, assuming $\mu$ has a finite non-vanishing limit, the pairing of the translation generators vanishes.
In this basis the $\mathcal B$-field reads
\be
\mathcal B=X\mathcal J+\ell X^A\mathcal P_A.
\ee
Thus, the adjoint components of the $\mathcal B$-field and the coadjoint components obtained by lowering the algebra indices using \eqref{ContractedPair2D} are, respectively,
\be\label{AdjCoadjRelation2D}
B^{\mathcal I}=\left(X,\ell X^A\right),\qquad
B_{\mathcal I}=\left(\mu X,\varepsilon\mu\ell^{-1}X_A\right).
\ee
Notice that the identification of these two representations by means of the bilinear form is invertible for finite $\ell$ but becomes singular in the flat limit. 

However, one can formulate a Poincar\'e invariant BF theory directly in terms of coadjoint scalar fields, without the need to introduce a non-degenerate invariant bilinear form on the algebra. Therefore, there are two natural ways of defining the expansion of the components of the $\mathcal B$-field.

If we consider the scalar fields in the adjoint representation, the rescaling of the generators suggests, in analogy with \eqref{e omega lambda sum}, the expansion
\be\label{AdjXExp2D}
X=\sum_{m=0}^{\infty}\ell^{-2m}X_{(m)},\qquad
X^A=\sum_{m=0}^{\infty}\ell^{-2m-1}X^A_{(m)}.
\ee
Indeed, in this case both $X$ and $\ell X^A$ admit a regular expansion in powers of $\ell^{-2}$. On the other hand, if we consider a regular expansion of the coadjoint components in \eqref{AdjCoadjRelation2D}, after factoring out the constant $\mu$ we find
\be\label{CoadjXExp2D}
\ell^{-1}X^A=\sum_{m=0}^{\infty}\ell^{-2m}X^A_{(m-1)}.
\ee
In this case the adjoint components $\ell X^A$ can diverge in the flat limit. 

Both prescriptions can be captured by the following expansion of the scalar fields:
\be\label{x and xa sum}
X=\sum_{m=0}^{\infty}\ell^{-2m}X_{(m)},\qquad
X^A=\sum_{m=-1}^{\infty}\ell^{-2m-1}X^A_{(m)}.
\ee
The expansion associated with the adjoint representation \eqref{AdjXExp2D} is recovered by setting $X^A_{(-1)}=0$. 

Using \eqref{x and xa sum} and the expansion of the gauge parameters, the transformations \eqref{X X^ var} can be written as
\be
\delta_{\rm BF}X=\sum_{m=0}^{\infty}\ell^{-2m}\delta_{\rm BF}X_{(m)},\qquad
\delta_{\rm BF}X^A=\sum_{m=-1}^{\infty}\ell^{-2m-1}\delta_{\rm BF}X^A_{(m)},
\ee
where
\begin{equation}\label{X^A_m and X_m var}
\begin{split}
\delta_{\rm BF}X^A_{(m)}&=\epsilon^A{}_B\left(\sum_{p=-1}^{\infty}X^B_{(p)}\lambda_{(m-p)}-\sum_{p=0}^{\infty}X_{(p)}\lambda^B_{(m-p)}\right),\\
\delta_{\rm BF}X_{(m)}&=\varepsilon\epsilon_{AB}\sum_{p=-1}^{\infty}X^A_{(p)}\lambda^B_{(m-p-1)}.
\end{split}
\end{equation}
Here it is understood that all coefficients with negative indices vanish, except $X^A_{(-1)}$. Notice that $\delta_{\rm BF}X^A_{(-1)}=\epsilon^A{}_Ba^B\lambda_{(0)}$, so that the condition $X^A_{(-1)}=0$ is preserved by the gauge transformations.

In the same spirit, if we also expand the constant $\mu$ in powers of $\ell^{-2}$ as
\be\label{mu expan}
\mu=\sum_{m=0}^{\infty}\ell^{-2m}\mu_{(m)},
\ee
we find, using \eqref{ExpandedCurv2D} and \eqref{x and xa sum}, that the BF action \eqref{BFAction2} expands as
\be
S_{\rm BF}=\sum_{m=0}^{\infty}\ell^{-2m}S_{(m)},
\ee
where
\be
S_{(m)}=\int_{\mathcal M_2}\sum_{n=0}^{\infty}\mu_{(n)}\mathcal L_{(m-n)},
\qquad
\mathcal L_{(m)}=\sum_{p=0}^{\infty}X_{(p)}R_{(m-p)}+\varepsilon\sum_{p=-1}^{\infty}X^A_{(p)}T_{A(m-p-1)}.
\ee
Notice that the contribution of $X^A_{(-1)}$ to this expression appears at every order in the expansion, including the leading order.

\paragraph{Expansion up to next-to-leading order.}
Let us now consider the expansion of the zweibein and the spin connection up to next-to-leading order,
\be\label{ea_omega_exp}
E^A=\ell^{-1}e^A+\ell^{-3}k^A,\qquad \Omega=\omega+\ell^{-2}\sigma.
\ee
where we use \eqref{GFexpExtMax}. Similarly, expanding the components of the $\mathcal B$-field and the constant $\mu$ in the invariant bilinear form up to the order relevant for the action, we write
\be\label{xa_a_mu_exp}
X^A=\ell a^A+\ell^{-1}b^A,\qquad X=\phi+\ell^{-2}\chi,\qquad \mu=\alpha+\ell^{-2}\beta,
\ee
where $X_{(0)}=\phi$, $X_{(1)}=\chi$ and $X^A_{(-1)}=a^A$, $X^A_{(0)}=b^A$. 
Renaming the gauge parameters as in \eqref{MaxwellGaugeParamExp} and implementing the dualization $\lambda_{(m)}=\frac12\epsilon_{AB}\lambda^{AB}_{(m)}$, the gauge transformations
\eqref{omega_m and e^A_m} take the form
\begin{equation}\label{CoadjGaugeExp2D}
\begin{split}
\delta_{\rm BF}\omega&=d\theta,\\
\delta_{\rm BF}\sigma
&=d\zeta+\varepsilon\epsilon_{AB}e^A\xi^B,\\
\delta_{\rm BF}e^A
&=d\xi^A-\epsilon^A{}_B
\left(\omega\xi^B-e^B\theta\right),\\
\delta_{\rm BF}k^A
&=d\rho^A-\epsilon^A{}_B
\left(\omega\rho^B+\sigma\xi^B-e^B\zeta-k^B\theta\right),
\end{split}
\end{equation}
whereas the gauge transformations of the scalar fields,
following from \eqref{X^A_m and X_m var}, read
\begin{equation}\label{CoadjNLOExp2D}
\begin{split}
\delta_{\rm BF}a^A&=\epsilon^A{}_Ba^B\theta,\\
\delta_{\rm BF}b^A
&=\epsilon^A{}_B\left(a^B\zeta+b^B\theta-\phi\xi^B\right),\\
\delta_{\rm BF}\phi&=\varepsilon\epsilon_{AB}a^A\xi^B,\\
\delta_{\rm BF}\chi
&=\varepsilon\epsilon_{AB}\left(a^A\rho^B+b^A\xi^B\right).
\end{split}
\end{equation}
The Lagrangian now takes the form
\be
\mathcal L=\alpha\mathcal L_0+\frac{1}{\ell^2}\left(\alpha\mathcal L_1+\beta\mathcal L_0\right)+\mathcal O(\ell^{-4}),
\ee
where
\begin{equation}\label{CoadjLagrangians2D}
\begin{split}
\mathcal L_0&=\phi R+\varepsilon a^AT_A,\\
\mathcal L_1&=\chi R+\varepsilon b^AT_A+\phi F+\varepsilon a^AH_A,
\end{split}
\end{equation}
and we have introduced the following notation for the expanded curvature components:
\begin{equation}\label{ExpandedBF2DCurv}
\begin{aligned}
R&=d\omega,& F&=d\sigma+\frac{\varepsilon}{2}\epsilon_{AB}e^A\wedge e^B,\\
T^A&=De^A,& H^A&=Dk^A-\epsilon^A{}_B\sigma\wedge e^B,
\end{aligned}
\end{equation}
with $D$ denoting the covariant derivative with respect to the spin connection $\omega$, i.e., $De^A=de^A-\epsilon^A{}_B\omega\wedge e^B$. Let us discuss these Lagrangians for the two choices of the expansion of the scalar fields introduced above.

\paragraph{Adjoint prescription.}
For $X^A_{(-1)}\equiv a^A=0$, the Lagrangians \eqref{CoadjLagrangians2D} reduce to
\begin{equation}\label{2d Lagrangian}
\begin{split}
\left.\mathcal L_0\right|_{a^A=0}&=\phi R,\\
\left.\mathcal L_1\right|_{a^A=0}&=\chi R+\varepsilon b^AT_A+\phi\left(d\sigma+\frac{\varepsilon}{2}\epsilon_{AB}e^A\wedge e^B\right).
\end{split}
\end{equation}
This corresponds precisely to the BF theory for the Maxwell algebra \eqref{SBFCGHS}. The Lagrangian $\mathcal L_1$ with $a^A=0$ is the Cangemi--Jackiw first order formulation of the CGHS dilaton gravity model \cite{Cangemi:1992bj,Cangemi:1992up,Cangemi:1993sd}. Notice that, as opposed to the higher-dimensional examples that we will discuss later, the subleading zweibein $k^A$ does not enter the subleading Lagrangian in this case.

\paragraph{Coadjoint prescription.}
If the field $X^A_{(-1)}\equiv a^A$ is kept, the leading order Lagrangian in \eqref{CoadjLagrangians2D} corresponds to a Poincar\'e invariant BF theory associated with JT gravity with vanishing cosmological constant \cite{Bekaert:2026mmp}, which does not follow from a non-degenerate invariant bilinear form on the Poincar\'e algebra. Unlike in the previous case, at next-to-leading order the Lagrangian $\mathcal L_1$ in \eqref{CoadjLagrangians2D} contains the field $k^A$ and thus involves all the components of the connection associated with the extended Maxwell algebra \eqref{ExtendedMaxAlg}.

In the following, we illustrate the two prescriptions by considering two different expansions of the JT black hole.

\subsection{The JT black hole and its expansion}
\label{sec:JTBlackHoleExpansion}

Let us consider the black hole solution of the
Jackiw--Teitelboim model in the AdS branch
($\varepsilon=1$), whose metric is given by \cite{Harlow:2018tqv}
\be
ds^2=-f(r)dt^2+\frac{dr^2}{f(r)},\qquad
f(r)=\frac{r^2-r_h^2}{\ell^2}.
\ee
The corresponding zweibein and spin connection read
\be\label{2d bh vielbein}
\bar E^0=Ndt,\qquad
\bar E^1=\frac{dr}{N},\qquad
\Omega=\frac{r}{\ell^2}dt,
\ee
where $N=\sqrt{f(r)}$, while the dilaton and the
auxiliary fields are given by
\be
X=Cr,\qquad
X^0=C\ell N,\qquad X^1=0,
\ee
with $C$ an arbitrary constant. These fields satisfy
the equations of motion obtained from the (A)dS$_2$
BF action \eqref{BFAction2}, namely
\begin{equation}\label{2d eom}
\begin{split}
&\mathcal R=d\Omega+
\frac{\varepsilon}{2\ell^2}
\epsilon_{AB}\bar E^A\wedge\bar E^B=0,\\
&d\bar E^A-\epsilon^A{}_B\Omega\wedge\bar E^B=0,\\
&dX-\frac{\varepsilon}{\ell}
\epsilon_{AB}X^A\bar E^B=0,\\
&dX^A-\epsilon^A{}_B\Omega X^B
+\frac{1}{\ell}X\epsilon^A{}_B\bar E^B=0,
\end{split}
\end{equation}
where we have used the rescaling
$\bar E^A=\ell E^A$ introduced in
\eqref{resc(A)dSfields}.

\paragraph{Expansion at fixed surface gravity.}
In order to perform the expansion of the JT black hole,
we need to decide which parameters of the solution are
kept fixed as $\ell\to\infty$. Keeping the horizon
radius $r_h$ fixed does not admit a regular flat
limit since $f(r)\to0$ when choosing static coordinates. Therefore we keep the surface gravity
$\kappa=f'(r_h)/2=r_h/\ell^2$ fixed and introduce
the shifted coordinate $x=r-r_h$ to find
\be\label{JTRindlerFunction}
f(r)=2\kappa x+\frac{x^2}{\ell^2},
\ee
which admits a regular flat limit corresponding to
Rindler space. In these coordinates the zweibein
and the spin connection take the form
\be
\bar E^0=Ndt,\qquad
\bar E^1=\frac{dx}{N},\qquad
\Omega=\left(\kappa+\frac{x}{\ell^2}\right)dt.
\ee
Furthermore, in order to have a regular expansion of
the dilaton, we set $C=a/\ell^2$, where $a$ is a
constant which we also keep fixed in the expansion.
Thus, the components of the $\mathcal B$-field read
\be\label{JTRindlerDilaton}
X=a\left(\kappa+\frac{x}{\ell^2}\right),\qquad
X^0=\frac{a}{\ell}N,\qquad X^1=0.
\ee
Notice that both $X$ and $\ell X^A$ admit a regular
expansion in powers of $\ell^{-2}$, so that the
expansion of the $\mathcal B$-field takes precisely
the form of the adjoint prescription
\eqref{AdjXExp2D} discussed above.

Introducing the notation $N_0=\sqrt{2\kappa x}$,
we find
\be
N=N_0\left(1+\frac{x}{4\kappa\ell^2}
+\mathcal O(\ell^{-4})\right).
\ee
Thus, the leading and subleading components of the fields
introduced in \eqref{ea_omega_exp} and \eqref{xa_a_mu_exp}
are summarized in Table~\ref{tab:JTExpandedFields}.

\begin{table}[htbp]
\centering
\renewcommand{\arraystretch}{1.6}
\begin{tabular}{c|c|c}
 & leading order & next-to-leading order \\ \hline
zweibein &
$e^0=N_0dt,\quad e^1=\dfrac{dx}{N_0}$ &
$k^0=\dfrac{x}{4\kappa}e^0,\quad
k^1=-\dfrac{x}{4\kappa}e^1$\\
spin connection &
$\omega=\kappa dt$ &
$\sigma=xdt$\\
dilaton &
$\phi=a\kappa$ &
$\chi=ax$\\
auxiliary fields &
$a^0=a^1=0$ &
$b^0=aN_0,\quad b^1=0$
\end{tabular}
\caption{Leading and subleading fields in the expansion of
the JT black hole at fixed surface gravity.}
\label{tab:JTExpandedFields}
\end{table}

One can verify that the fields in
Table~\ref{tab:JTExpandedFields} satisfy the equations of
motion of the Maxwell BF theory described by the
next-to-leading order Lagrangian in \eqref{2d Lagrangian},
which for $\varepsilon=1$ read
\begin{equation}\label{MaxwellBFEOM2D}
\begin{split}
&R=0,\qquad F=0,\qquad T^A=0,\qquad d\phi=0,\\
&d\chi-\epsilon_{AB}b^Ae^B=0,\qquad Db^A+\phi\epsilon^A{}_Be^B=0.
\end{split}
\end{equation}
Furthermore, although the field $k^A$ does not enter the Maxwell
BF Lagrangian \eqref{2d Lagrangian}, the subleading zweibein obtained from
the expansion satisfies $H^A=0$. Therefore, the
expanded fields also define a solution of the more
general theory described by \eqref{CoadjLagrangians2D}
with $a^A=0$.

The metric defined by the leading order zweibein is
\be
ds^2=-2\kappa x\,dt^2+\frac{dx^2}{2\kappa x}.
\ee
Introducing the coordinate $\rho=\sqrt{2x/\kappa}$,
this takes the Rindler form
$ds^2=-\kappa^2\rho^2dt^2+d\rho^2$. While the leading
order dilaton $\phi$ is constant, the field $\chi=ax$
plays the role of the non-constant dilaton of the
Cangemi--Jackiw model. The Maxwellian gauge field
$\sigma=xdt$ encodes the first correction to the
AdS spin connection. Thus, the expansion of the
JT black hole naturally leads to a solution of the
Cangemi--Jackiw model at next-to-leading order.

In Appendix~\ref{app:JTCoadjointExpansion} we consider
a different expansion of the JT black hole, keeping
the horizon radius fixed instead of the surface gravity.
In this case, using Eddington--Finkelstein
coordinates and keeping the coefficient $C$ of the
dilaton fixed, we obtain a solution for which $a^A\neq0$. This provides an example of the coadjoint prescription
discussed above. 

Notice that a similar expansion can be performed in the
dS branch ($\varepsilon=-1$), where the horizon corresponds
to a cosmological horizon rather than a black hole horizon.
In this case, by introducing the shifted coordinate
$x=r_h-r$ and keeping the surface gravity fixed, we find
\be
f(r)=2\kappa x-\frac{x^2}{\ell^2}.
\ee
Thus, both branches lead to the same Rindler geometry
at leading order, but differ in the sign of the
subleading correction.

%%%%%%%%%%%%%%%%%%%%%
%%%%%%%%%%%%%%%%%%%%%

\subsection{$\ell$-expansion of the Poisson--Sigma model}
\label{sec:PSM}

Let us now extend the construction developed in the previous
section to more general two-dimensional dilaton gravity models
by means of their formulation as Poisson--Sigma models (PSM)
\cite{Grumiller:2002nm,Grumiller:2021cwg}.
In this formulation the scalar fields naturally pair with the
one-form fields without requiring an invariant bilinear form,
so that the coadjoint expansion prescription
\eqref{CoadjXExp2D} provides a natural starting point.

The PSM is defined by the action
\begin{equation}
S_{\rm PSM}=-\int_{\mathcal M_2}\left[
dX^{\mathcal I}\wedge A_{\mathcal I}
-\frac12\mathcal P^{\mathcal I\mathcal J}(X)A_{\mathcal I}\wedge A_{\mathcal J}
\right],
\end{equation}
where $X^{\mathcal I}$ are target-space coordinates, $A_{\mathcal I}$ are one-form gauge fields on $\mathcal M_2$ taking values in the pullback of the cotangent bundle of the target space, and $\mathcal P^{\mathcal I\mathcal J}(X)$ is an antisymmetric Poisson tensor,
\begin{equation}
\mathcal P^{\mathcal I\mathcal J}=-\mathcal P^{\mathcal J\mathcal I}.
\end{equation}
The consistency condition is the generalized Jacobi identity
\begin{equation}\label{GenJI}
\mathcal P^{\mathcal I\mathcal L}\frac{\partial\mathcal P^{\mathcal J\mathcal K}}{\partial X^{\mathcal L}}
+\mathcal P^{\mathcal J\mathcal L}\frac{\partial\mathcal P^{\mathcal K\mathcal I}}{\partial X^{\mathcal L}}
+\mathcal P^{\mathcal K\mathcal L}\frac{\partial\mathcal P^{\mathcal I\mathcal J}}{\partial X^{\mathcal L}}=0.
\end{equation}
Equivalently, the generalized Jacobi identity can be
written as $[\mathcal P,\mathcal P]_{\rm SN}=0$, where
$[\cdot,\cdot]_{\rm SN}$ denotes the Schouten--Nijenhuis
bracket \cite{Cattaneo:1999fm}.

The action is invariant, up to boundary terms, under the gauge transformations
\begin{equation}\label{gauge_transformation}
\begin{aligned}
\delta_{\rm PSM}X^{\mathcal I}&=-\mathcal P^{\mathcal I\mathcal J}\mathcal G_{\mathcal J},\\
\delta_{\rm PSM}A_{\mathcal I}&=d\mathcal G_{\mathcal I}+\frac{\partial\mathcal P^{\mathcal J\mathcal K}}{\partial X^{\mathcal I}}A_{\mathcal J}\mathcal G_{\mathcal K},
\end{aligned}
\end{equation}
where $\mathcal G_{\mathcal I}$ are arbitrary local gauge parameters.

Unlike in the BF construction, the gauge transformations
\eqref{gauge_transformation} generically involve structure
functions rather than structure constants and close only
on shell. The underlying gauge structure is thus described
in terms of a Lie algebroid associated with the Poisson
structure of the target space \cite{Bojowald:2004wu}.

In analogy with the BF formulation of (A)dS$_2$ gravity considered in the previous section, at finite $\ell$ we can choose $\mathcal I=(*,A)$, with $A=0,1$, and write
\begin{equation}
X^{\mathcal I}=(X,X^A),\qquad A^{\mathcal I}=(\Omega,E^A),\qquad A_{\mathcal I}=G_{\mathcal I\mathcal J}A^{\mathcal J},
\end{equation}
where $G_{\mathcal I\mathcal J}$ is the invariant bilinear form \eqref{IT1+1}, whose non-vanishing components read
\be
G_{**}=\mu,\qquad G_{AB}=\varepsilon\mu\,\eta_{AB}.
\ee
Here the use of $G_{\mathcal I\mathcal J}$ is convenient to make contact with the BF formulation, but an invariant bilinear form is not required in the definition of the PSM. Local Lorentz symmetry fixes the components
\begin{equation}
\mathcal P^{A*}=\frac{1}{\mu}X^B\epsilon_B{}^A,
\end{equation}
where the constant $\mu$ has been included for later convenience. Since in two dimensions any antisymmetric tensor with Lorentz indices $A,B$ is proportional to $\epsilon^{AB}$, the remaining components can be written as
\begin{equation}
\mathcal P^{AB}=-\frac{1}{\mu}\mathcal V(X,X^A)\epsilon^{AB}.
\end{equation}
Under the local gauge transformations \eqref{gauge_transformation}, the scalar fields and the gauge fields transform as follows
\begin{equation}\label{gauge_field_trans}
\begin{split}
\delta_{\rm PSM}X&=\varepsilon\epsilon_{AB}X^A\lambda^B,\\
\delta_{\rm PSM}X^A&=\epsilon^A{}_B\left(X^B\lambda+\varepsilon\mathcal V(X,X^C)\lambda^B\right),\\
\delta_{\rm PSM}\Omega&=d\lambda-\epsilon_{AB}E^A\lambda^B\frac{\partial\mathcal V(X,X^C)}{\partial X},\\
\delta_{\rm PSM}E^A&=d\lambda^A-\epsilon^A{}_B\Omega\lambda^B+\epsilon^A{}_BE^B\lambda
-\varepsilon\eta^{AB}\epsilon_{CD}E^C\lambda^D\frac{\partial\mathcal V(X,X^F)}{\partial X^B},
\end{split}
\end{equation}
where we have parametrized $\mathcal G_{\mathcal I}=G_{\mathcal I\mathcal J}\lambda^{\mathcal J}$, with $\lambda^{\mathcal J}=(\lambda,\lambda^A)$.
The Jacobi identity for the indices $(\mathcal I,\mathcal J,\mathcal K)=(*,A,B)$ reads
\begin{equation}
\mathcal P^{*\mathcal L}\partial_{\mathcal L}\mathcal P^{AB}
+\mathcal P^{A\mathcal L}\partial_{\mathcal L}\mathcal P^{B*}
+\mathcal P^{B\mathcal L}\partial_{\mathcal L}\mathcal P^{*A}=0.
\end{equation}
Using the components of the Poisson tensor given above, this reduces to the condition
\begin{equation}
X^C\epsilon_C{}^D\frac{\partial\mathcal V}{\partial X^D}=0.
\end{equation}
Therefore, $\mathcal V$ must be invariant under local Lorentz transformations of $X^A$. We consider potentials for which the dependence on $X^A$ is through the Lorentz scalar $X^AX_A$. The standard class of two-dimensional dilaton gravity models is obtained by choosing the dependence on $X^AX_A$ to be linear,
\begin{equation}
\mathcal V(X,X^AX_A)=V(X)+\frac12 U(X)X^AX_A.
\end{equation}
Substituting these components into the PSM action and integrating by parts gives, up to boundary terms,
\begin{equation}
S_{\rm PSM}=\mu\int_{\mathcal M_2}\left[X\,d\Omega+\varepsilon X_A\left(dE^A-\epsilon^A{}_B\Omega\wedge E^B\right)
-\left(V(X)+\frac12 U(X)X^CX_C\right)\frac12\epsilon_{AB}E^A\wedge E^B\right].
\end{equation}
Using the notation introduced in \eqref{CurvTor1+1}, the action can be written as
\begin{equation}\label{PSM_action}
S_{\rm PSM}=\mu\int_{\mathcal M_2}\left(X\mathcal R+\varepsilon X^A\mathcal T_A+\Upsilon\right)
=S_{\rm BF}+\mu\int_{\mathcal M_2}\Upsilon,
\end{equation}
where
\begin{equation}
\Upsilon=-\left(W(X)+\frac12 U(X)X^CX_C\right)\frac12\epsilon_{AB}E^A\wedge E^B,
\end{equation}
and we have defined $W(X)=V(X)+\varepsilon X$. Note that for $W=U=0$, the action \eqref{PSM_action} reduces to the BF action \eqref{BFAction2}.
With this choice of the potential, the gauge transformations \eqref{gauge_field_trans} can be written as
\begin{equation}\label{psm gauge var}
\begin{split}
\delta_{\rm PSM}X&=\delta_{\rm BF}X,\\
\delta_{\rm PSM}X^A&=\delta_{\rm BF}X^A+\varepsilon\epsilon^A{}_B\left(W(X)+\frac12 U(X)X^CX_C\right)\lambda^B,\\
\delta_{\rm PSM}\Omega&=\delta_{\rm BF}\Omega-\epsilon_{AB}\left(W'(X)+\frac12 U'(X)X^CX_C\right)E^A\lambda^B,\\
\delta_{\rm PSM}E^A&=\delta_{\rm BF}E^A-\varepsilon\epsilon_{BC}U(X)X^AE^B\lambda^C,
\end{split}
\end{equation}
where a prime denotes the derivative with respect to $X$.

\paragraph{Expansion of the PSM.}
In analogy with the BF formulation, the rescaling \eqref{resc(A)dSfields} of the zweibein implies that the scalar field that pairs with the curvature of the translation connection is $\ell^{-1}X^A$. As discussed in \eqref{AdjCoadjRelation2D}--\eqref{CoadjXExp2D}, requiring a regular expansion of these scalar fields leads to the general expansion \eqref{x and xa sum}, i.e.,
\begin{equation}\label{PSMXExp2D}
X=\sum_{m=0}^\infty\ell^{-2m}X_{(m)},\qquad
X^A=\sum_{m=-1}^\infty\ell^{-2m-1}X^A_{(m)}.
\end{equation}
As before, the expansion based on the adjoint representation is recovered by setting $X^A_{(-1)}=0$. The gauge fields and gauge parameters are expanded as in the BF construction above. In terms of the rescaled gauge fields and target-space coordinates, the potential that enters the PSM action is
\be
\ell^{-2}\mathcal V(X,X^AX_A)=\ell^{-2}V(X)+\frac12 U(X)(\ell^{-1}X^A)(\ell^{-1}X_A).
\ee
In particular, the second term in the potential can contribute to the leading order in the expansion.

Considering the Taylor series expansion of the potential, we write
\begin{equation}\label{W(X) exp}
W(X)=\sum_{m=0}^\infty\frac{1}{m!}
\sum_{k_1,\ldots,k_m=1}^\infty
\ell^{-2\sum_{n=1}^{m}k_n}
\left(\prod_{n=1}^{m}X_{(k_n)}\right)
\frac{\partial^mW(X)}{\partial X^m}\Bigg|_{X=X_{(0)}},
\end{equation}
which can equivalently be written as
\be
W(X)=\sum_{m=0}^\infty
\sum_{\substack{k_1,k_2,\ldots\geq0\\k_1+k_2+\cdots=m}}
\frac{\ell^{-2\sum_{n=1}^\infty nk_n}}{k_1!k_2!\cdots}
\left(\prod_{n=1}^\infty X_{(n)}^{k_n}\right)
\frac{\partial^mW(X)}{\partial X^m}\Bigg|_{X=X_{(0)}}.
\ee
A similar expansion holds for the potential $U(X)$. The expansion \eqref{W(X) exp} can be rewritten as
\begin{equation}\label{W sum}
W(X)=\sum_{q=0}^\infty\ell^{-2q}W_{(q)},\qquad U(X)=\sum_{q=0}^\infty\ell^{-2q}U_{(q)},
\end{equation}
where
\begin{equation}
\begin{split}
W_{(q)}&=\sum_{m=0}^\infty\frac{1}{m!}\sum_{k_1,\ldots,k_m=1}^\infty\delta_q^{\sum_{n=1}^{m}k_n}
\left(\prod_{n=1}^{m}X_{(k_n)}\right)
\frac{\partial^m W(X)}{\partial X^m}\Bigg|_{X=X_{(0)}},\\
U_{(q)}&=\sum_{m=0}^\infty\frac{1}{m!}\sum_{k_1,\ldots,k_m=1}^\infty\delta_q^{\sum_{n=1}^{m}k_n}
\left(\prod_{n=1}^{m}X_{(k_n)}\right)
\frac{\partial^m U(X)}{\partial X^m}\Bigg|_{X=X_{(0)}}.
\end{split}
\end{equation}
For $m=0$ the empty product is one and the sum in the Kronecker delta is zero. The coefficients $W'_{(q)}$ and $U'_{(q)}$ are defined in the same way by replacing $W(X)$ and $U(X)$ by their derivatives in these expressions.

Following \eqref{e omega lambda sum}, \eqref{PSMXExp2D} and \eqref{W sum}, one can expand the gauge transformations \eqref{psm gauge var} as follows
\begin{equation}
\begin{split}
\delta_{\rm PSM}X&=\sum_{m=0}^\infty\ell^{-2m}\delta_{\rm PSM}X_{(m)},\qquad
\delta_{\rm PSM}X^A=\sum_{m=-1}^\infty\ell^{-2m-1}\delta_{\rm PSM}X^A_{(m)},\\
\delta_{\rm PSM}\Omega&=\sum_{m=0}^\infty\ell^{-2m}\delta_{\rm PSM}\omega_{(m)},\qquad
\delta_{\rm PSM}E^A=\sum_{m=0}^\infty\ell^{-2m-1}\delta_{\rm PSM}e^A_{(m)}.
\end{split}
\end{equation}
The coefficients are given by
\begin{equation}\label{gauge var}
\begin{split}
\delta_{\rm PSM}X_{(m)}&=\delta_{\rm BF}X_{(m)},\\
\delta_{\rm PSM}X^A_{(m)}&=\delta_{\rm BF}X^A_{(m)}+\varepsilon\epsilon^A{}_B\Bigg(\sum_{p=0}^\infty W_{(p)}\lambda^B_{(m-p)}\\
&\hspace{29mm}+\frac12\sum_{r=0}^\infty\sum_{n,p=-1}^\infty U_{(r)}X^C_{(n)}X_{C(p)}\lambda^B_{(m-r-n-p-1)}\Bigg),\\
\delta_{\rm PSM}\omega_{(m)}&=\delta_{\rm BF}\omega_{(m)}-\epsilon_{AB}\Bigg(\sum_{q,n=0}^\infty W'_{(q)}e^A_{(n)}\lambda^B_{(m-q-n-1)}\\
&\hspace{29mm}+\frac12\sum_{r,s=0}^\infty\sum_{n,p=-1}^\infty U'_{(r)}X^C_{(n)}X_{C(p)}e^A_{(s)}\lambda^B_{(m-r-n-p-s-2)}\Bigg),\\
\delta_{\rm PSM}e^A_{(m)}&=\delta_{\rm BF}e^A_{(m)}-\varepsilon\epsilon_{BC}\sum_{r,p=0}^\infty\sum_{n=-1}^\infty U_{(r)}X^A_{(n)}e^B_{(p)}\lambda^C_{(m-r-n-p-1)}.
\end{split}
\end{equation}
Here, $\delta_{\rm BF}$ denotes the transformations \eqref{omega_m and e^A_m} and \eqref{X^A_m and X_m var} obtained in the expansion of the BF theory. As in the previous section, all coefficients with negative indices are understood to vanish, with the exception of $X^A_{(-1)}$ and its gauge transformation.

Let us now consider the expansion of the action. While the term proportional to $W(X)$ in $\Upsilon$ contributes only to subleading and higher orders due to the factor $E^A\wedge E^B$, the term proportional to $U(X)$ also contributes to leading order, as a consequence of the expansion \eqref{PSMXExp2D}. Using \eqref{PSMXExp2D}, \eqref{e omega lambda sum} and \eqref{W sum}, we can write
\begin{equation}
\Upsilon=\sum_{m=0}^\infty\ell^{-2m}\Upsilon_{(m)},
\end{equation}
where
\begin{equation}
\begin{split}
\Upsilon_{(m)}=-\frac12\epsilon_{AB}\Bigg(&\sum_{n,p=0}^\infty W_{(p)}e^A_{(n)}\wedge e^B_{(m-p-n-1)}\\
&+\frac12\sum_{r,s=0}^\infty\sum_{n,p=-1}^\infty U_{(r)}X^C_{(n)}X_{C(p)}e^A_{(s)}\wedge e^B_{(m-r-n-p-s-2)}\Bigg).
\end{split}
\end{equation}
Finally, also expanding the constant $\mu$ as in \eqref{mu expan}, the action \eqref{PSM_action} becomes
\be
S_{\rm PSM}=\sum_{m=0}^\infty\ell^{-2m}\left(S^{\rm BF}_{(m)}+\int_{\mathcal M_2}\sum_{n=0}^\infty\mu_{(n)}\Upsilon_{(m-n)}\right)
=\sum_{m=0}^\infty\ell^{-2m}S^{\rm PSM}_{(m)},
\ee
where $S^{\rm BF}_{(m)}$ are the action coefficients of the BF theory obtained from the general expansion in the previous section, and
\be
S^{\rm PSM}_{(m)}=\int_{\mathcal M_2}\sum_{n=0}^\infty\mu_{(n)}\Bigg(\sum_{p=0}^\infty X_{(p)}R_{(m-n-p)}+\varepsilon\sum_{p=-1}^\infty X^A_{(p)}T_{A(m-n-p-1)}+\Upsilon_{(m-n)}\Bigg).
\ee
Equivalently, we can collect these terms as
\be
S^{\rm PSM}_{(m)}=\int_{\mathcal M_2}\sum_{n=0}^\infty\mu_{(n)}\mathcal L^{\rm PSM}_{(m-n)},
\ee
where
\be
\mathcal L^{\rm PSM}_{(m)}=\sum_{p=0}^\infty X_{(p)}R_{(m-p)}+\varepsilon\sum_{p=-1}^\infty X^A_{(p)}T_{A(m-p-1)}+\Upsilon_{(m)}.
\ee

\paragraph{Expansion up to next-to-leading order.}
Let us now explicitly write the terms in the PSM action up to
next-to-leading order, considering the same expansion of the
fields and of the coupling constant as in \eqref{ea_omega_exp}
and \eqref{xa_a_mu_exp}. At leading order, the potential functions
are given by $W_{(0)}=W(\phi)$ and $U_{(0)}=U(\phi)$, while the
subleading contributions follow from the Taylor expansion
\eqref{W(X) exp}. Using the identification of the expanded gauge
parameters \eqref{MaxwellGaugeParamExp}, with the corresponding
dualization of the Lorentz and Maxwell parameters in two dimensions,
the transformations \eqref{gauge var} take the form
\begin{equation}
\begin{split}
\delta_{\rm PSM}\omega
&=d\theta-\frac12\epsilon_{AB}U'(\phi)a^Ca_Ce^A\xi^B,\\
\delta_{\rm PSM}\sigma
&=d\zeta+\varepsilon\epsilon_{AB}e^A\xi^B
-\epsilon_{AB}\Bigg[\frac12U'(\phi)a^Ca_C
\left(e^A\rho^B+k^A\xi^B\right)\\
&+\left(W'(\phi)+U'(\phi)a^Cb_C
+\frac12\chi U''(\phi)a^Ca_C\right)e^A\xi^B\Bigg],\\
\delta_{\rm PSM}e^A
&=d\xi^A-\epsilon^A{}_B\left(\omega\xi^B-e^B\theta\right)
-\varepsilon\epsilon_{BC}U(\phi)a^Ae^B\xi^C,\\
\delta_{\rm PSM}k^A
&=d\rho^A-\epsilon^A{}_B
\left(\omega\rho^B+\sigma\xi^B-e^B\zeta-k^B\theta\right)\\
&\quad-\varepsilon\epsilon_{BC}\Big[
U(\phi)a^A\left(e^B\rho^C+k^B\xi^C\right)
+\left(U(\phi)b^A+\chi U'(\phi)a^A\right)e^B\xi^C\Big].
\end{split}
\end{equation}
The scalar fields transform as
\begin{equation}
\begin{split}
\delta_{\rm PSM}\phi
&=\varepsilon\epsilon_{AB}a^A\xi^B,\\
\delta_{\rm PSM}\chi
&=\varepsilon\epsilon_{AB}\left(a^A\rho^B+b^A\xi^B\right),\\
\delta_{\rm PSM}a^A
&=\epsilon^A{}_B a^B\theta
+\frac{\varepsilon}{2}\epsilon^A{}_BU(\phi)a^Ca_C\xi^B,\\
\delta_{\rm PSM}b^A
&=\epsilon^A{}_B\left(a^B\zeta+b^B\theta-\phi\xi^B\right)\\
&\quad+\varepsilon\epsilon^A{}_B\Bigg[
\frac12U(\phi)a^Ca_C\rho^B
+\left(W(\phi)+U(\phi)a^Cb_C
+\frac12\chi U'(\phi)a^Ca_C\right)\xi^B\Bigg].
\end{split}
\end{equation}
The corresponding Lagrangian up to next-to-leading order reads
\begin{equation}
\mathcal L=\alpha\mathcal L^{\rm PSM}_0
+\ell^{-2}\left(\alpha\mathcal L^{\rm PSM}_1
+\beta\mathcal L^{\rm PSM}_0\right)+\mathcal O(\ell^{-4}),
\end{equation}
where
\begin{equation}\label{PSMCoadjLagrangians}
\begin{split}
\mathcal L^{\rm PSM}_0={}&
\phi R+\varepsilon a^AT_A
-\frac14 U(\phi)a^Ca_C\epsilon_{AB}e^A\wedge e^B,\\
\mathcal L^{\rm PSM}_1={}&
\chi R+\varepsilon b^AT_A+\phi F+\varepsilon a^AH_A
-\frac12 U(\phi)a^Ca_C\epsilon_{AB}e^A\wedge k^B\\
&-\frac12\left(W(\phi)+U(\phi)a^Cb_C
+\frac12\chi U'(\phi)a^Ca_C\right)
\epsilon_{AB}e^A\wedge e^B,
\end{split}
\end{equation}
with the curvature components introduced in \eqref{ExpandedBF2DCurv}. Notice that for $W=U=0$ we recover precisely the general BF Lagrangians \eqref{CoadjLagrangians2D}. On the other hand, by setting $a^A=0$, we obtain the following Lagrangians
\begin{equation}\label{PSMAdjLagrangians}
\begin{split}
\left.\mathcal L^{\rm PSM}_0\right|_{a^A=0}&=\phi R,\\
\left.\mathcal L^{\rm PSM}_1\right|_{a^A=0}&=\chi R+\varepsilon b^AT_A+\phi F-\frac12W(\phi)\epsilon_{AB}e^A\wedge e^B.
\end{split}
\end{equation}
For $W=0$ these coincide with the Lagrangians \eqref{2d Lagrangian} obtained in the BF construction using the adjoint prescription. Notice that, in this case, the contribution of the potential $U(X)$, as well as that of the subleading zweibein $k^A$, appears only at order $\ell^{-4}$. Moreover, as can be seen from the gauge transformation of $a^A$, the condition $a^A=0$ is preserved by the PSM gauge transformations.

\paragraph{Maxwell algebroids.}
Let us now show that the next-to-leading order Lagrangian
in \eqref{PSMCoadjLagrangians} can itself be written as a
PSM. To this end, it is convenient to
introduce the rescaled target-space coordinates and the
corresponding one-form fields
\be
Y^{\mathcal I}=(X,\ell^{-1}X^A),\qquad
\bar A_{\mathcal I}=(\Omega,\varepsilon\bar E_A).
\ee
In terms of these fields, the action \eqref{PSM_action}
can be written as
\be
S_{\rm PSM}=\mu\int_{\mathcal M_2}\left(
\bar A_{\mathcal I}\wedge dY^{\mathcal I}
+\frac12\Pi^{\mathcal I\mathcal J}(Y;\ell)
\bar A_{\mathcal I}\wedge\bar A_{\mathcal J}
\right),
\ee
up to boundary terms, where the non-vanishing components
of the rescaled Poisson tensor read
\be
\Pi^{A*}=Y^B\epsilon_B{}^A,\qquad
\Pi^{AB}=-\left(
\ell^{-2}V(Y^*)+\frac12 U(Y^*)Y^CY_C
\right)\epsilon^{AB}.
\ee
Notice that, for fixed target-space coordinates
$Y^{\mathcal I}$, the Poisson tensor takes the form
\be
\Pi^{\mathcal I\mathcal J}(Y;\ell)
=\Pi_0^{\mathcal I\mathcal J}(Y)
+\ell^{-2}\Pi_1^{\mathcal I\mathcal J}(Y).
\ee
Using the expansion of the fields introduced in
\eqref{ea_omega_exp} and \eqref{xa_a_mu_exp}, we find
\be
Y^{\mathcal I}=Y^{\mathcal I}_{(0)}
+\ell^{-2}Y^{\mathcal I}_{(1)}
+\mathcal O(\ell^{-4}),\qquad
\bar A_{\mathcal I}=\bar A_{\mathcal I(0)}
+\ell^{-2}\bar A_{\mathcal I(1)}
+\mathcal O(\ell^{-4}),
\ee
where
\be
\begin{aligned}
Y^{\mathcal I}_{(0)}&=(\phi,a^A),&
Y^{\mathcal I}_{(1)}&=(\chi,b^A),\\
\bar A_{\mathcal I(0)}&=(\omega,\varepsilon e_A),&
\bar A_{\mathcal I(1)}&=(\sigma,\varepsilon k_A).
\end{aligned}
\ee
Therefore, introducing an extended set of target-space
coordinates and one-form fields
\be
\widehat Y^{\widehat{\mathcal I}}
=\left(Y^{\mathcal I}_{(0)},Y^{\mathcal I}_{(1)}\right),
\qquad
\widehat A_{\widehat{\mathcal I}}
=\left(\bar A_{\mathcal I(1)},\bar A_{\mathcal I(0)}\right),
\ee
the next-to-leading order Lagrangian
$\mathcal L^{\rm PSM}_1$ in \eqref{PSMCoadjLagrangians}
can be written, up to boundary terms, as
\be
\mathcal L^{\rm PSM}_1
=\widehat A_{\widehat{\mathcal I}}\wedge
d\widehat Y^{\widehat{\mathcal I}}
+\frac12
\widehat\Pi^{\widehat{\mathcal I}\widehat{\mathcal J}}
\widehat A_{\widehat{\mathcal I}}\wedge
\widehat A_{\widehat{\mathcal J}},
\ee
where the Poisson tensor associated with the extended
target space is given by
\be\label{ExpandedPSMPoisson}
\widehat\Pi=
\begin{pmatrix}
0 & \Pi_0\\
\Pi_0 &
Y^{\mathcal K}_{(1)}\partial_{\mathcal K}\Pi_0+\Pi_1
\end{pmatrix},
\ee
with all the components of $\Pi_0$, $\Pi_1$ and their
derivatives evaluated at $Y=Y_{(0)}$.

The generalized Jacobi identity \eqref{GenJI} for the original Poisson
tensor implies, at leading and next-to-leading order,
\be
[\Pi_0,\Pi_0]_{\rm SN}=0,\qquad
[\Pi_0,\Pi_1]_{\rm SN}=0.
\ee
Using these conditions, one can verify that the extended
Poisson tensor \eqref{ExpandedPSMPoisson} also satisfies
the generalized Jacobi identity, i.e.,
\be
[\widehat\Pi,\widehat\Pi]_{\rm SN}=0.
\ee
Thus, the next-to-leading order theory is again a
PSM, now defined on a six-dimensional target space.

In the particular case $W=U=0$, the Poisson tensor
\eqref{ExpandedPSMPoisson} becomes linear in the
extended target-space coordinates and reproduces the
Lie--Poisson structure associated with the extended
Maxwell algebra. For generic choices of the potentials
$W(X)$ and $U(X)$, this construction leads instead to
a nonlinear Poisson structure and its associated Maxwellian
algebroid.

\paragraph{Expansion of solutions.}
In Appendix~\ref{app:PSMSolutions} we consider the expansion of a black hole solution of deformed JT gravity and of a black hole solution in dilaton gravity with a sinh potential. These examples allow us to explore models whose formulation goes beyond the BF construction.

%%%%%%%%%%%%%%%%%%%%%%%%%%
%%%%%%%%%%%%%%%%%%%%%%%%%%

\section{3D gravity models}
\label{sec:Expansion3D}

\subsection{$\ell$-expansion of Chern--Simons gravity}
\label{sec:3D}
In three spacetime dimensions, Einstein--Cartan gravity
with a nonzero cosmological constant admits a Chern--Simons
formulation invariant under the (A)dS gauge symmetry
\cite{Achucarro:1987vz,Witten:1988hc}, with the action
given by \eqref{CSaction}.
% Similarly to the construction in the Maxwell case, it is convenient to
Like in the Maxwell case, we 
dualize the Lorentz generators, the spin connection and the Lorentz
component of the curvature introduced in \eqref{(A)dSAlg},
\eqref{A(A)dS} and \eqref{(A)dSRandT}, respectively, as follows:
\be
\mathbb J^A=-\frac12\epsilon^A{}_{BC}\mathbb J^{BC},\qquad
\Omega^A=\frac12\epsilon^A{}_{BC}\Omega^{BC},\qquad
\mathcal R^A=\frac12\epsilon^A{}_{BC}\mathcal R^{BC}.
\ee
The (A)dS commutation relations can then be written as
\be
[\mathbb J_A,\mathbb J_B]=\epsilon_{AB}{}^C\mathbb J_C,\qquad
[\mathbb J_A,\mathbb P_B]=\epsilon_{AB}{}^C\mathbb P_C,\qquad
[\mathbb P_A,\mathbb P_B]=\varepsilon\epsilon_{AB}{}^C\mathbb J_C,
\ee
where $A=0,1,2$ and $\varepsilon=\pm1$ distinguishes the anti-de Sitter
and de Sitter cases, respectively. The non-vanishing components of the
most general invariant bilinear form are
\be\label{(A)dSPair3D}
\begin{aligned}
\left\langle\mathbb J_A\mathbb J_B\right\rangle&=\mu\eta_{AB},&
\left\langle\mathbb P_A\mathbb P_B\right\rangle&=\varepsilon\mu\eta_{AB},&
\left\langle\mathbb J_A\mathbb P_B\right\rangle&=\nu\eta_{AB}.
\end{aligned}
\ee
In terms of the dualized generators, the gauge connection and its
curvature take the form
\be
\mathcal A=E^A\mathbb P_A+\Omega^A\mathbb J_A,\qquad
\mathcal F=\mathcal T^A\mathbb P_A+\mathcal R^A\mathbb J_A,
\ee
where
\begin{subequations}\label{3d curv and torsion}
\begin{align}
\mathcal T^A&=dE^A+\epsilon^A{}_{BC}\Omega^B\wedge E^C,\\
\mathcal R^A&=R^A(\Omega)
+\frac{\varepsilon}{2}\epsilon^A{}_{BC}E^B\wedge E^C,\\
R^A(\Omega)&=d\Omega^A
+\frac12\epsilon^A{}_{BC}\Omega^B\wedge\Omega^C.
\end{align}
\end{subequations}

Similarly to the dualization of the spin connection,
we can dualize the Lorentz gauge parameter introduced in
\eqref{(A)dSGaugeParam} as
$\tilde{\lambda}^A=\frac12\epsilon^A{}_{BC}\lambda^{BC}$.
Thus, the gauge parameter takes the form
\be
\mathcal G=\lambda^A\mathbb P_A+\tilde{\lambda}^A\mathbb J_A.
\ee
In terms of the dualized Lorentz parameter, the gauge
transformations \eqref{(A)dSGT} read
\begin{equation}\label{cs omega and e}
\begin{split}
\delta E^A&=d\lambda^A+\epsilon^A{}_{BC}
\left(\Omega^B\lambda^C+E^B\tilde{\lambda}^C\right),\\
\delta\Omega^A&=d\tilde{\lambda}^A+\epsilon^A{}_{BC}
\left(\Omega^B\tilde{\lambda}^C+\varepsilon E^B\lambda^C\right).
\end{split}
\end{equation}

Using the invariant bilinear form \eqref{(A)dSPair3D}, the
Chern--Simons action \eqref{CSaction} can be written as
\begin{equation}\label{cs action}
\begin{aligned}
S_{CS}[\mathbb A]=\int_{\mathcal M_3}\bigg[
&\mu\left(CS(\Omega)+\varepsilon E^A\wedge\mathcal T_A\right)\\
&+\nu\left(2E^A\wedge R_A(\Omega)
+\frac{\varepsilon}{3}\epsilon_{ABC}E^A\wedge E^B\wedge E^C
+d(E^A\wedge\Omega_A)\right)
\bigg],
\end{aligned}
\end{equation}
where
\be
CS(\Omega)=\Omega^A\wedge d\Omega_A+
\frac13\epsilon_{ABC}\Omega^A\wedge\Omega^B\wedge\Omega^C.
\ee
The contributions proportional to $\mu$ and $\nu$ correspond to
the exotic and Einstein--Hilbert sectors of three-dimensional
(A)dS gravity, respectively.

\paragraph{Expansion of the invariant bilinear form.}
Before expanding the action, it is useful to temporarily restore the
dimensions of the (A)dS radius $\ell$. The rescalings
\eqref{resc(A)dSgen} and \eqref{resc(A)dSfields} relating the (A)dS
and Poincar\'e generators and their associated gauge fields can be
written as
\be
\mathbb J_A=\mathcal J_A,\qquad
\mathbb P_A=\ell\mathcal P_A,\qquad
\Omega^A=\bar\Omega^A,\qquad E^A=\ell^{-1}\bar E^A,
\ee
where $\bar\Omega^A$ denotes the dualized pre-flat spin connection.
While the original (A)dS generators are dimensionless,
$\mathcal P_A$ has dimensions of inverse length and $\bar E^A$ has
dimensions of length. In the rescaled basis, the invariant bilinear
form \eqref{(A)dSPair3D} reads
\be\label{RescaledAdSPair3D}
\begin{aligned}
\left\langle\mathcal J_A\mathcal J_B\right\rangle&=\mu\eta_{AB},\qquad
\left\langle\mathcal J_A\mathcal P_B\right\rangle
=\frac{\nu}{\ell}\eta_{AB},\\
\left\langle\mathcal P_A\mathcal P_B\right\rangle
&=\frac{\varepsilon\mu}{\ell^2}\eta_{AB}.
\end{aligned}
\ee
Keeping both coefficients $\mu$ and $\nu$ fixed while taking
$\ell\rightarrow\infty$ would therefore yield a degenerate
invariant bilinear form on the Poincar\'e algebra, and only the
Lorentz Chern--Simons term would survive at leading order. In order
to recover the Einstein--Hilbert action in the flat limit with a
finite Newton constant $G$, we instead require
\be
\lim_{\ell\rightarrow\infty}\frac{\nu}{\ell}=\beta_0,
\qquad
\beta_0=\frac{1}{16\pi G}.
\ee
Here the normalization follows from
$2\beta_0\int_{\mathcal M_3} e^A\wedge R_A(\omega)$.
In units in which $\hbar=c=1$, $G$ has dimensions of length, so this
requires the dimensionless coefficient $\nu$ to scale linearly
with $\ell$. We thus consider the following expansion of the
invariant bilinear form coefficients:
\be\label{ExpPair3D}
\mu=\sum_{m=0}^{\infty}\ell^{-2m}\alpha_m,\qquad
\nu=\ell\sum_{m=0}^{\infty}\ell^{-2m}\beta_m.
\ee
In the following we return to
the dimensionless expansion parameter introduced in Eq. \eqref{elldimensionless}. The coefficients $\beta_m$ with $m\geq1$
allow for subleading corrections to the Einstein--Hilbert
normalization. If one requires Newton's constant to be strictly
independent of $\ell$ at every order, these coefficients should
instead be set to zero.

\paragraph{Expansion of the Chern--Simons action.}
Following \eqref{ExpFieldsEll}, we expand the dreibein and dualized
spin connection in inverse powers of the (A)dS radius,
\be\label{ExpFields3D}
E^A=\sum_{m=0}^{\infty}\ell^{-2m-1}e^A_{(m)},\qquad
\Omega^A=\sum_{m=0}^{\infty}\ell^{-2m}\omega^A_{(m)},
\ee
where $\omega^A_{(m)}=\frac12\epsilon^A{}_{BC}\omega^{BC}_{(m)}$.
Similarly, we expand the gauge parameters as
\be\label{cs lambda and zeta sum}
\lambda^A=\sum_{m=0}^{\infty}\ell^{-2m-1}\lambda^A_{(m)},\qquad
\tilde \lambda^A=\sum_{m=0}^{\infty}\ell^{-2m}\tilde \lambda^A_{(m)}.
\ee
Inserting these expressions into \eqref{cs omega and e}, we find
\begin{equation}\label{cs omega_m and e^A_m}
\begin{split}
\delta\omega^A_{(m)}
&=d\tilde \lambda^A_{(m)}+
\sum_{n=0}^{\infty}\epsilon^A{}_{BC}
\left(\omega^B_{(n)}\tilde \lambda^C_{(m-n)}
+\varepsilon e^B_{(n)}\lambda^C_{(m-n-1)}\right),\\
\delta e^A_{(m)}
&=d\lambda^A_{(m)}+
\sum_{n=0}^{\infty}\epsilon^A{}_{BC}
\left(\omega^B_{(n)}\lambda^C_{(m-n)}
+e^B_{(n)}\tilde \lambda^C_{(m-n)}\right).
\end{split}
\end{equation}
Here and in what follows, fields and gauge parameters with negative
level indices are understood to vanish.

The expansion of the torsion and (A)dS curvature defined in
\eqref{3d curv and torsion} reads
\be\label{ExpCurv3D}
\mathcal T^A=\sum_{m=0}^{\infty}\ell^{-2m-1}T^A_{(m)},\qquad
\mathcal R^A=\sum_{m=0}^{\infty}\ell^{-2m}R^A_{(m)},
\ee
where
\be\label{CurvComponents3D}
\begin{aligned}
T^A_{(m)}&=de^A_{(m)}
+\sum_{n=0}^{\infty}\epsilon^A{}_{BC}
\omega^B_{(n)}\wedge e^C_{(m-n)},\\
R^A_{(m)}&=R^A(\omega)_{(m)}
+\frac{\varepsilon}{2}\sum_{n=0}^{\infty}\epsilon^A{}_{BC}
e^B_{(n)}\wedge e^C_{(m-n-1)},\\
R^A(\omega)_{(m)}&=d\omega^A_{(m)}
+\frac12\sum_{n=0}^{\infty}\epsilon^A{}_{BC}
\omega^B_{(n)}\wedge\omega^C_{(m-n)}.
\end{aligned}
\ee

Substituting \eqref{ExpPair3D} and \eqref{ExpFields3D} into
\eqref{cs action}, and neglecting boundary terms, the action admits
an expansion in integer powers of $\ell^{-2}$,
\be\label{ExpCS3D}
S_{CS}=\sum_{m=0}^{\infty}\ell^{-2m}S_{(m)},\qquad
S_{(m)}=\int_{\mathcal M_3}L_{(m)}.
\ee
The expanded
Lagrangians can be written as
\be\label{ExpCSLagrangians3D}
L_{(m)}=\sum_{n=0}^{m}
\left(\alpha_n\mathcal U_{(m-n)}+\beta_n\mathcal V_{(m-n)}\right),
\ee
with
\be
\begin{aligned}
\mathcal U_{(m)}={}&CS(\Omega)_{(m)}
+\varepsilon\sum_{p=0}^{\infty}
e^A_{(p)}\wedge T_{A(m-p-1)},\\
\mathcal V_{(m)}={}&2\sum_{p=0}^{\infty}
e^A_{(p)}\wedge R_A(\omega)_{(m-p)}+\frac{\varepsilon}{3}\epsilon_{ABC}
\sum_{p,q=0}^{\infty}
e^A_{(p)}\wedge e^B_{(q)}\wedge e^C_{(m-p-q-1)},
\end{aligned}
\ee
and
\be
\begin{aligned}
CS(\Omega)_{(m)}={}&\sum_{p=0}^{\infty}
\omega^A_{(p)}\wedge d\omega_{A(m-p)}\\
&+\frac13\epsilon_{ABC}\sum_{p,q=0}^{\infty}
\omega^A_{(p)}\wedge\omega^B_{(q)}\wedge\omega^C_{(m-p-q)}.
\end{aligned}
\ee
Notice that the factor of $\ell$ in the expansion of $\nu$ in
\eqref{ExpPair3D} is responsible for the fact that both invariant
tensor sectors contribute at leading order.

\paragraph{Next-to-leading-order truncation.}
Let us now consider the truncation of \eqref{ExpFields3D} in which
both the dreibein and the spin connection contain a leading and a
subleading component,
\be\label{3d veilbien}
E^A=\ell^{-1}e^A+\ell^{-3}k^A,\qquad
\Omega^A=\omega^A+\ell^{-2}\sigma^A,
\ee
where we have identified
\be
e^A_{(0)}=e^A,\qquad \omega^A_{(0)}=\omega^A,\qquad
e^A_{(1)}=k^A,\qquad
\omega^A_{(1)}=\sigma^A.
\ee
As in the two-dimensional construction, we keep the sign
$\varepsilon$ in the commutation relations of the expanded algebra
rather than absorbing it into the subleading generators and gauge
fields.

In the present case, we retain the generators
$\mathcal J_A=\mathcal J_A^{(0)}$,
$\mathcal P_A=\mathcal P_A^{(0)}$,
$\mathcal Z_A=\mathcal J_A^{(1)}$ and
$\mathcal K_A=\mathcal P_A^{(1)}$.
Their non-vanishing commutation relations read
\be\label{ExtMaxAlg3D}
\begin{aligned}
[\mathcal J_A,\mathcal J_B]&=\epsilon_{AB}{}^C\mathcal J_C,&
[\mathcal J_A,\mathcal P_B]&=\epsilon_{AB}{}^C\mathcal P_C,\\
[\mathcal J_A,\mathcal Z_B]&=\epsilon_{AB}{}^C\mathcal Z_C,&
[\mathcal J_A,\mathcal K_B]&=\epsilon_{AB}{}^C\mathcal K_C,\\
[\mathcal P_A,\mathcal P_B]&=\varepsilon\epsilon_{AB}{}^C\mathcal Z_C,&
[\mathcal Z_A,\mathcal P_B]&=\epsilon_{AB}{}^C\mathcal K_C.
\end{aligned}
\ee
This extension of the Maxwell algebra by an additional Lorentz-vector
generator is the three-dimensional counterpart of the algebra
considered in \cite{Edelstein:2006se} in the context of
five-dimensional Chern--Simons gravity. The ordinary Maxwell
algebra is recovered as the quotient by the ideal spanned by
$\mathcal K_A$. Notice that the algebras corresponding to the two
values of $\varepsilon$ are isomorphic, as the sign can be absorbed
by simultaneously redefining $\mathcal Z_A$ and $\mathcal K_A$.
Here we retain it in order to keep track of the original (A)dS branch.

Using the identification of the expanded gauge parameters
\eqref{MaxwellGaugeParamExp}, and taking into account the
dualization of the Lorentz gauge parameters
$\lambda^{AB}_{(m)}$ into $\tilde{\lambda}^A_{(m)}$,
the truncated transformations following from
\eqref{cs omega_m and e^A_m} take the form
\be\label{ExtMaxGT3D}
\begin{aligned}
\delta\omega^A&=D\theta^A,\\
\delta e^A&=D\xi^A+\epsilon^A{}_{BC}e^B\theta^C,\\
\delta\sigma^A&=D\zeta^A+\epsilon^A{}_{BC}
\left(\sigma^B\theta^C+\varepsilon e^B\xi^C\right),\\
\delta k^A&=D\rho^A+\epsilon^A{}_{BC}
\left(k^B\theta^C+\sigma^B\xi^C+e^B\zeta^C\right),
\end{aligned}
\ee
where $D$ denotes the exterior Lorentz covariant derivative
associated with $\omega^A$.

Evaluating \eqref{ExpCSLagrangians3D} for $m=0,1$,
we obtain
\be\label{CSLOandNLO3D}
S_{CS}=\int_{\mathcal M_3}
\left(L_{(0)}+\ell^{-2}L_{(1)}+
\mathcal O(\ell^{-4})\right),
\ee
with
\begin{subequations}\label{CSL0L1}
\begin{align}
L_{(0)}={}&\alpha_0 CS(\omega)+2\beta_0 e^A\wedge R_A,
\label{CSL0}\\
L_{(1)}={}&\alpha_1 CS(\omega)+2\beta_1 e^A\wedge R_A
+\alpha_0\left(2\sigma^A\wedge R_A
+\varepsilon e^A\wedge T_A\right)
\nonumber\\
&+\beta_0\left(
2k^A\wedge R_A+2e^A\wedge D\sigma_A+
\frac{\varepsilon}{3}\epsilon_{ABC}
e^A\wedge e^B\wedge e^C\right).
\label{CSL1}
\end{align}
\end{subequations}
Here $R^A=d\omega^A+\frac12\epsilon^A{}_{BC}
\omega^B\wedge\omega^C$ and $T^A=De^A$. The leading-order Lagrangian \eqref{CSL0} is the most general
Poincar\'e Chern--Simons Lagrangian and includes the Einstein--Hilbert
term with a finite Newton constant. Its first correction
\eqref{CSL1} depends on both the subleading spin connection
$\sigma^A$ and the subleading dreibein $k^A$.

In fact, \eqref{CSL1} is precisely the Chern--Simons Lagrangian
associated with the extended Maxwell algebra \eqref{ExtMaxAlg3D},
as can be seen by introducing the gauge connection
\be
\mathcal A=e^A\mathcal P_A+\omega^A\mathcal J_A+
\sigma^A\mathcal Z_A+k^A\mathcal K_A
\ee
and the invariant bilinear form
\begin{subequations}\label{ExtMaxPair3D}
\begin{align}
\left\langle\mathcal J_A\mathcal J_B\right\rangle
&=\alpha_1\eta_{AB},&
\left\langle\mathcal J_A\mathcal P_B\right\rangle
&=\beta_1\eta_{AB},\\
\left\langle\mathcal J_A\mathcal Z_B\right\rangle
&=\alpha_0\eta_{AB},&
\left\langle\mathcal P_A\mathcal P_B\right\rangle
&=\varepsilon\alpha_0\eta_{AB},\\
\left\langle\mathcal J_A\mathcal K_B\right\rangle
&=\beta_0\eta_{AB},&
\left\langle\mathcal P_A\mathcal Z_B\right\rangle
&=\beta_0\eta_{AB}.
\end{align}
\end{subequations}
The remaining components vanish. Using this pairing, the
Chern--Simons form agrees with \eqref{CSL1} up to a boundary term.
For $\beta_0\neq0$, the pairing is non-degenerate and the theory
does not descend to the ordinary Maxwell quotient.

\paragraph{Recovery of ordinary Maxwell Chern--Simons gravity.}
A different expansion prescription is obtained by choosing
$\beta_0=0$, so that the mixed component of the (A)dS invariant
bilinear form scales as $\nu=\ell^{-1}\beta_1+
\mathcal O(\ell^{-3})$. The leading-order Lagrangian then reduces
to the Lorentz Chern--Simons term, while the next-to-leading order
becomes
\be\label{CSOrdMax3D}
L_{(1)}=\alpha_1 CS(\omega)+2\beta_1 e^A\wedge R_A
+\alpha_0
\left(2\sigma^A\wedge R_A+\varepsilon e^A\wedge T_A\right),
\ee
which reproduces the ordinary Maxwell Chern--Simons action
introduced in Section~\ref{sec:Maxwell}. The invariant bilinear
form on the Maxwell quotient is non-degenerate provided
$\alpha_0\neq0$. In this case, even if the subleading
dreibein $k^A$ is kept in \eqref{3d veilbien}, it does not
contribute to the next-to-leading-order Lagrangian. 

Therefore, recovering the
ordinary Maxwell Chern--Simons action at next-to-leading order is
possible at the expense of losing the Einstein--Hilbert term at
leading order, whereas keeping a finite Newton constant in the
flat limit naturally leads to its extension by the subleading
dreibein $k^A$.

Notice the analogy with the construction in two dimensions discussed
in Section~\ref{sec:Expansion2D}. In both cases there is a prescription
which leads to a Poincar\'e invariant theory at leading order and to its
Maxwellian extension at next-to-leading order. By restricting the
expansion of the scalar fields in two dimensions, or that of the
invariant bilinear form in three dimensions, one obtains instead
a Lorentz invariant theory at leading order and a theory based on
the ordinary Maxwell algebra at next-to-leading order.

\subsection{The BTZ black hole and its expansion}
\label{sec:BTZExpansion}

In analogy with the two-dimensional examples discussed in the previous
section, we consider the expansion of a solution of the
original (A)dS three-dimensional gravity theory. In terms of
the expanded curvature components $R^A$ and $T^A$ introduced above, and
\be\label{ExtMaxCurv3D}
F^A=D\sigma^A+\frac{\varepsilon}{2}\epsilon^A{}_{BC}e^B\wedge e^C,\qquad
H^A=Dk^A+\epsilon^A{}_{BC}\sigma^B\wedge e^C,
\ee
the expansion of the original (A)dS curvature components reads
\be
\mathcal R^A=R^A+\ell^{-2}F^A+\mathcal O(\ell^{-4}),\qquad
\mathcal T^A=\ell^{-1}T^A+\ell^{-3}H^A+\mathcal O(\ell^{-5}).
\ee
The equations of motion of the leading-order Lagrangian
\eqref{CSL0} read
\be\label{PoincareCSEOM3D}
\beta_0 R_A=0,\qquad \alpha_0 R_A+\beta_0 T_A=0.
\ee
Similarly, varying the next-to-leading order Lagrangian \eqref{CSL1}
with respect to $k^A$, $\sigma^A$, $e^A$ and $\omega^A$, respectively,
we obtain
\begin{equation}\label{ExtMaxCSEOM3D}
\begin{split}
\beta_0 R_A&=0,\\
\alpha_0 R_A+\beta_0 T_A&=0,\\
\beta_1 R_A+\varepsilon\alpha_0 T_A+\beta_0 F_A&=0,\\
\alpha_1 R_A+\beta_1 T_A+\alpha_0 F_A
+\beta_0 H_A&=0.
\end{split}
\end{equation}
As expected from the Chern--Simons formulation, for $\beta_0\neq0$
these equations are equivalent to the vanishing of the curvature
components of the extended Maxwell connection, namely
\be\label{ExtMaxFlatness3D}
R_A=0,\qquad T_A=0,\qquad F_A=0,\qquad H_A=0.
\ee
Notice that the leading-order equations \eqref{PoincareCSEOM3D} are
contained in these equations. On the other hand, for $\beta_0=0$
and $\alpha_0\neq0$, the equations \eqref{ExtMaxCSEOM3D} reduce to
\be\label{MaxwellFlatness3D}
R_A=0,\qquad T_A=0,\qquad F_A=0,
\ee
which are precisely the equations of motion following from the
ordinary Maxwell Chern--Simons Lagrangian \eqref{CSOrdMax3D}.
In this case the leading-order equation is simply $R_A=0$.

\paragraph{Expansion of the BTZ solution.}
We consider the AdS branch, i.e., $\varepsilon=1$, for which the
metric of a rotating BTZ black hole is given by
\begin{equation}\label{BTZ metric}
ds^2=-f(r)dt^2+\frac{dr^2}{f(r)}
+r^2\left(d\phi-\frac{J}{2r^2}dt\right)^2,\qquad
f(r)=\frac{r^2}{\ell^2}-M+\frac{J^2}{4r^2},
\end{equation}
where $M$ and $J$ are the parameters associated with the mass and
angular momentum of the black hole. We take $M>0$ and $J\neq0$,
and consider a non-extremal black hole ($M\ell>|J|$). The location
of the horizons of the black hole is given by the zeros of $f(r)$,
i.e.,
\be
r_\pm^2=\frac{M\ell^2}{2}\left(
1\pm\sqrt{1-\frac{J^2}{M^2\ell^2}}\right).
\ee
We will consider the expansion keeping the parameters $M$ and $J$
fixed. In this case, the large $\ell$ behavior of the horizons is
given by
\be
r_+^2=M\ell^2-\frac{J^2}{4M}+\mathcal O(\ell^{-2}),\qquad
r_-^2=\frac{J^2}{4M}+\mathcal O(\ell^{-2}).
\ee
Hence, in the flat limit the outer horizon is sent to infinity,
whereas the inner horizon approaches a finite radius.

In order to analyze the solution in its first-order formulation,
we choose an orthonormal coframe $\bar E^A$ such that
$ds^2=\eta_{AB}\bar E^A\bar E^B$, with
\be\label{3d bh vielbein}
\bar E^0=Ndt,\qquad \bar E^1=\frac{dr}{N},\qquad
\bar E^2=r\,d\phi-\frac{J}{2r}dt,\qquad N=\sqrt{f(r)}.
\ee
We use $\eta_{AB}=\mathrm{diag}(-1,1,1)$ and $\epsilon_{012}=1$.
The spin connection can be obtained by solving the torsion-free
equations \eqref{3d curv and torsion}, i.e.,
\be
d\bar E^A+\epsilon^A{}_{BC}\Omega^B\wedge\bar E^C=0.
\ee
This gives
\be\label{BTZSpinConnection}
\Omega^0=N\,d\phi,\qquad
\Omega^1=\frac{J}{2r^2N}dr,\qquad
\Omega^2=\frac{r}{\ell^2}dt-\frac{J}{2r}d\phi.
\ee
These fields also satisfy the (A)dS curvature equation
\be\label{BTZFlatness}
\mathcal R^A=d\Omega^A
+\frac12\epsilon^A{}_{BC}\left(\Omega^B\wedge\Omega^C
+\frac{1}{\ell^2}\bar E^B\wedge\bar E^C\right)=0.
\ee

We now expand the fields in powers of $\ell^{-2}$ according to
\eqref{3d veilbien}, namely,
\be
\bar E^A=\ell E^A=e^A+\ell^{-2}k^A+\mathcal O(\ell^{-4}),\qquad
\Omega^A=\omega^A+\ell^{-2}\sigma^A+\mathcal O(\ell^{-4}).
\ee
Defining
\be
f_0=-M+\frac{J^2}{4r^2},\qquad N_0=\sqrt{f_0},
\ee
we find
\be
N=N_0+\frac{r^2}{2\ell^2N_0}+\mathcal O(\ell^{-4}),\qquad
\frac1N=\frac1{N_0}-\frac{r^2}{2\ell^2N_0^3}
+\mathcal O(\ell^{-4}).
\ee
The leading and subleading contributions to the dreibein
and spin connection are summarized in
Table~\ref{tab:BTZExpandedFields}.

\begin{table}[htbp]
\centering
\renewcommand{\arraystretch}{1.6}
\begin{tabular}{c|c|c}
 & leading order & next-to-leading order \\ \hline
dreibein &
$\begin{aligned}
e^0&=N_0dt\\
e^1&=\frac{dr}{N_0}\\
e^2&=r\,d\phi-\frac{J}{2r}dt
\end{aligned}$ &
$\begin{aligned}
k^0&=\frac{r^2}{2N_0}dt\\
k^1&=-\frac{r^2}{2N_0^3}dr\\
k^2&=0
\end{aligned}$ \\
\hline
spin connection &
$\begin{aligned}
\omega^0&=N_0\,d\phi\\
\omega^1&=\frac{J}{2r^2N_0}dr\\
\omega^2&=-\frac{J}{2r}d\phi
\end{aligned}$ &
$\begin{aligned}
\sigma^0&=\frac{r^2}{2N_0}d\phi\\
\sigma^1&=-\frac{J}{4N_0^3}dr\\
\sigma^2&=r\,dt
\end{aligned}$
\end{tabular}
\caption{Leading and subleading fields in the expansion of
the BTZ black hole at fixed $M$ and $J$.}
\label{tab:BTZExpandedFields}
\end{table}
As in the first example in two dimensions, this expansion of the
orthonormal coframe is performed in a region where the square root
$N_0$ is real and non-vanishing. In the present case, the expansion
in this frame is valid for $f_0>0$ with $r^2/(\ell^2 f_0)\ll1$.
In particular, it is not a uniform expansion in the vicinity of the
limiting horizon $f_0=0$.

By construction, the above field configuration satisfies the
equations of motion \eqref{ExtMaxFlatness3D}, since these equations
follow from the expansion of the (A)dS flatness conditions satisfied
by the original BTZ solution. Thus, the expanded fields provide
a solution of the equations of motion of the leading-order
Poincar\'e theory and its extended Maxwell theory at next-to-leading
order, as well as of the Lorentz and ordinary Maxwell theories
obtained by setting $\beta_0=0$ and $\alpha_0\neq0$.

Notice that the leading-order geometry corresponds to a flat space
cosmology, whose cosmological horizon arises from the flat limit
of the inner horizon of the BTZ black hole. By working in
Eddington--Finkelstein coordinates and choosing a suitable coframe,
one can also obtain an expansion that is regular at the limiting
horizon. In this case, both the dreibein and the spin connection
can be made linear in $\ell^{-2}$, so that all the fields beyond
next-to-leading order vanish.

%%%%%%%%%%%%%%%%%%%%%%%%%%
%%%%%%%%%%%%%%%%%%%%%%%%%%
%%%%%%%%%%%%%%%%%%%%%%%%%%

\subsection{$\ell$-expansion of massive gravity theories}
\label{sec:CSLikeExpansion}

Unlike the Chern--Simons theories considered in the previous
subsection, three-dimensional massive gravity theories describe
propagating gravitational degrees of freedom. Several of these
theories admit a Chern--Simons-like formulation
\cite{Bergshoeff:2014bia}. In particular, topologically massive
gravity (TMG) describes a single massive spin-2 mode \cite{Deser:1981wh,Deser:1982vy}, whereas
new massive gravity (NMG) and general massive gravity (GMG)
describe two massive helicity modes
\cite{Bergshoeff:2009hq,Bergshoeff:2009aq}. Minimal massive
gravity (MMG) has the same number of local degrees of freedom
as TMG, but allows for a resolution of the bulk-boundary
unitarity clash in AdS$_3$ gravity \cite{Bergshoeff:2014pca}.

In order to construct Maxwellian extensions of these theories
within the same framework, we start from generalized minimal
massive gravity (GMMG) \cite{Setare:2014zea}, which contains
all the models mentioned above as particular cases. This model
extends the MMG construction to a theory with two massive
spin-2 modes. In addition to the dreibein and spin connection, the model involves two
Lorentz-vector-valued one-forms $Q^A$ and $U^A$. In terms of
the pre-flat dreibein defined in \eqref{resc(A)dSfields},
the action reads
\be\label{GMMGActionOriginal}
S_{\rm GMMG}=\frac{1}{8\pi G}\int_{\mathcal M_3}
L^{\rm GMMG},
\ee
where
\be\label{GMMGLagrangian}
\ba
L^{\rm GMMG}={}&-s\bar E^A\wedge R_A(\widetilde\Omega)
+\frac{\Lambda_0}{6}\epsilon_{ABC}
\bar E^A\wedge\bar E^B\wedge\bar E^C+Q^A\wedge D_{\widetilde\Omega}\bar E_A
+\frac{1}{2m}CS(\widetilde\Omega)\\
&-\frac{1}{m_{\rm NMG}^2}\left(
U^A\wedge R_A(\widetilde\Omega)
+\frac12\epsilon_{ABC}\bar E^A\wedge U^B\wedge U^C
\right)+\frac{\alpha_{\rm MMG}}{2}\epsilon_{ABC}
\bar E^A\wedge Q^B\wedge Q^C.
\ea
\ee
Here $s=\pm1$ determines the sign of the Einstein--Hilbert
term, $m$ and $m_{\rm NMG}$ are mass parameters,
$\alpha_{\rm MMG}$ is a dimensionless constant and
$\Lambda_0$ is the cosmological parameter entering the action.
The Lorentz Chern--Simons form has the same definition as in
the previous subsection, with $\Omega$ replaced by
$\widetilde\Omega$. For simplicity, in what follows we write
\be\label{GMMGConstants}
\alpha=\alpha_{\rm MMG},\qquad
\beta=m_{\rm NMG}^{-2},\qquad K=1+s\alpha.
\ee

The term proportional to $m^{-1}$ breaks parity, while the
terms proportional to $m_{\rm NMG}^{-2}$ account for the
quadratic curvature contribution of NMG. In GMG, the presence
of both terms allows the two helicity modes to have different
masses. GMMG includes, in addition, the deformation introduced
in MMG. The different limits of \eqref{GMMGLagrangian} are
summarized in Table~\ref{tab:GMMGLimits}.
\begin{table}[htbp]
\centering
\begin{tabular}{lcccc}
\hline
Theory & $\alpha_{\rm MMG}$ & $m^{-1}$ & $m_{\rm NMG}^{-2}$
& Massive modes \\
\hline
GMMG & arbitrary & arbitrary & arbitrary & 2 \\
TMG  & $0$ & arbitrary & $0$ & 1 \\
MMG  & arbitrary & arbitrary & $0$ & 1 \\
NMG  & $0$ & $0$ & arbitrary & 2 \\
GMG  & $0$ & arbitrary & arbitrary & 2 \\
\hline
\end{tabular}
\caption{Massive gravity theories contained in GMMG and the
number of massive spin-2 modes for generic values of their
parameters.}
\label{tab:GMMGLimits}
\end{table}

The field equations following from \eqref{GMMGLagrangian} read
\begin{subequations}\label{GMMGOriginalEOM}
\begin{align}
D_{\widetilde\Omega}\bar E^A
+\alpha\epsilon^A{}_{BC}Q^B\wedge\bar E^C&=0,
\label{GMMGTorsionEOM}\\
R^A(\widetilde\Omega)
+\epsilon^A{}_{BC}\bar E^B\wedge U^C&=0,
\label{GMMGUEOM}\\
-sD_{\widetilde\Omega}\bar E^A
+\epsilon^A{}_{BC}\bar E^B\wedge Q^C
+\frac1m R^A(\widetilde\Omega)
-\beta D_{\widetilde\Omega}U^A&=0,
\label{GMMGOmegaEOM}\\
-sR^A(\widetilde\Omega)
+\frac{\Lambda_0}{2}\epsilon^A{}_{BC}\bar E^B\wedge\bar E^C
+D_{\widetilde\Omega}Q^A&\nonumber\\
-\frac{\beta}{2}\epsilon^A{}_{BC}U^B\wedge U^C
+\frac{\alpha}{2}\epsilon^A{}_{BC}Q^B\wedge Q^C&=0.
\label{GMMGEEOM}
\end{align}
\end{subequations}
Equation \eqref{GMMGUEOM} is present for $\beta\neq0$.
In the limit $\beta\to0$, the field $U^A$ decouples from the
action. Due to \eqref{GMMGTorsionEOM}, we introduce the
torsionless spin connection
\be\label{GMMGShiftedConnection}
\Omega^A=\widetilde\Omega^A+\alpha Q^A,
\qquad D_\Omega\bar E^A=0.
\ee
In this way, $\Omega^A$ has the same geometrical interpretation
as in the previous subsection.

\paragraph{Expansion of the cosmological parameter.}

The parameter $\Lambda_0$ in \eqref{GMMGLagrangian} does not
coincide in general with the cosmological constant $\Lambda$.
In order to establish the relation between them, let us consider
a maximally symmetric solution with
\be\label{GMMGVacuum}
R^A(\Omega)=\frac{\Lambda}{2}\epsilon^A{}_{BC}
\bar E^B\wedge\bar E^C,\qquad Q^A=c_\Lambda\bar E^A,\qquad
U^A=v_\Lambda\bar E^A.
\ee
Using \eqref{GMMGShiftedConnection}, the field equations
\eqref{GMMGOriginalEOM} reduce to
\be\label{GMMGVacuumRelations}
\ba
v_\Lambda&=-\frac12(\Lambda+\alpha^2c_\Lambda^2),\\
Kc_\Lambda-\frac{v_\Lambda}{m}
+\alpha\beta c_\Lambda v_\Lambda&=0,\\
\Lambda_0&=s\Lambda+\alpha Kc_\Lambda^2+\beta v_\Lambda^2.
\ea
\ee
We consider the branch for which $c_\Lambda$ and $v_\Lambda$
vanish at $\Lambda=0$. For $K\neq0$ this branch admits a regular
expansion with
\be
c_\Lambda=-\frac{\Lambda}{2mK}+\mathcal O(\Lambda^2),
\qquad
v_\Lambda=-\frac{\Lambda}{2}+\mathcal O(\Lambda^2).
\ee
Setting $\Lambda=-\varepsilon/\ell^2$ and keeping $G$, $m$,
$\beta$ and $\alpha$ fixed, we find
\be\label{GMMGLambdaExpansion}
\Lambda_0=\sum_{n=1}^{\infty}\ell^{-2n}\Lambda_{0(n)}=-\frac{s\varepsilon}{\ell^2}
+\frac{1}{4\ell^4}
\left(\frac{\alpha}{m^2K}+\beta\right)
+\mathcal O(\ell^{-6}).
\ee
All higher coefficients follow from \eqref{GMMGVacuumRelations}.
In particular, the terms of order $\ell^0$ and $\ell^{-2}$
are the same in all the models in Table~\ref{tab:GMMGLimits}.

\paragraph{Expansion of the auxiliary fields.}

While the expansion of the gravitational fields follows from
\eqref{ExpFields3D}, that of $Q^A$ and $U^A$ can be inferred
from their field equations. Using \eqref{GMMGShiftedConnection}
and combining \eqref{GMMGUEOM} and \eqref{GMMGEEOM}, we find
\be\label{GMMGAuxU}
R^A(\Omega)
+K\epsilon^A{}_{BC}\bar E^B\wedge U^C
+\frac{\alpha\Lambda_0}{2}\epsilon^A{}_{BC}
\bar E^B\wedge\bar E^C-\frac{\alpha\beta}{2}\epsilon^A{}_{BC}U^B\wedge U^C=0.
\ee
For a torsionless connection in three dimensions, the Lorentz
curvature can be expressed in terms of the Schouten one-form
as
\be\label{GMMGSchoutenIdentity}
R^A(\Omega)=\epsilon^A{}_{BC}\bar E^B\wedge S^C(\bar E),
\qquad S^A(\bar E)=\bar E^{A\nu}S_{\nu\mu}dx^\mu,
\ee
where $S_{\mu\nu}=R_{\mu\nu}-\frac14 g_{\mu\nu}R$ and
$g_{\mu\nu}=\eta_{AB}\bar E^A_\mu\bar E^B_\nu$. Thus,
\eqref{GMMGAuxU} gives the algebraic relation
\be\label{GMMGGeneralSchouten}
\epsilon^A{}_{BC}\bar E^B\wedge
\left(S^C(\bar E)+KU^C+\frac{\alpha\Lambda_0}{2}\bar E^C\right)=\frac{\alpha\beta}{2}\epsilon^A{}_{BC}
U^B\wedge U^C.
\ee
On the other hand, combining \eqref{GMMGOmegaEOM} with
\eqref{GMMGUEOM}, we obtain
\be\label{GMMGAuxQ}
\epsilon^A{}_{BC}\left(K\bar E^B+\alpha\beta U^B\right)
\wedge Q^C=\frac1m\epsilon^A{}_{BC}\bar E^B\wedge U^C
+\beta D_\Omega U^A.
\ee
Equation \eqref{GMMGGeneralSchouten} determines $U^A$ in
terms of the Schouten one-form on a given algebraic branch,
while \eqref{GMMGAuxQ} determines $Q^A$ in terms of $U^A$.
We restrict ourselves to a regular branch for which
$K\bar E^A\pm\alpha\beta U^A$ are invertible at leading
order, so that the auxiliary fields can be determined
order by order. In the limit $\beta\to0$, we consider
the regular continuation of these relations.

Thus, we consider the following expansion of the fields,
\be\label{GMMGFieldExpansion}
\ba
E^A&=\sum_{n=0}^{\infty}\ell^{-2n-1}e^A_{(n)},
&\bar E^A&=\ell E^A,\\
\Omega^A&=\sum_{n=0}^{\infty}\ell^{-2n}\omega^A_{(n)},\\
Q^A&=\sum_{n=0}^{\infty}\ell^{-2n}q^A_{(n)},
&U^A&=\sum_{n=0}^{\infty}\ell^{-2n}u^A_{(n)}.
\ea
\ee
In particular, the spin connection entering the original
action is given by
\be\label{GMMGShiftedExpansion}
\widetilde\Omega^A=\sum_{n=0}^{\infty}\ell^{-2n}
\widetilde\omega^A_{(n)},\qquad
\widetilde\omega^A_{(n)}=\omega^A_{(n)}-\alpha q^A_{(n)}.
\ee

\paragraph{Expansion of the action.}

In general, the expansion of a Chern--Simons-like action can
be performed along the lines of \eqref{alphasDef}. Writing its
Lagrangian in terms of Lorentz-vector-valued one-forms $a^{rA}$,
\be\label{CSLikeGeneral}
L=\frac12 g_{rs}a^{rA}\wedge da^s_A
+\frac16 f_{rst}\epsilon_{ABC}
a^{rA}\wedge a^{sB}\wedge a^{tC},
\ee
where $g_{rs}$ and $f_{rst}$ are symmetric in their indices.
We rescale $a^{rA}=\ell^{-2\alpha_r}\bar a^{rA}$ and
introduce the coefficients
\be
\bar g_{rs}=\ell^{-2(\alpha_r+\alpha_s)}g_{rs},\qquad
\bar f_{rst}=\ell^{-2(\alpha_r+\alpha_s+\alpha_t)}f_{rst}.
\ee
Expanding the
rescaled fields and coefficients as
\be\label{CSLikeFieldExpansion}
\bar a^{rA}=\sum_{n=0}^{\infty}\ell^{-2n}a^{rA}_{(n)},\qquad
\bar g_{rs}=\sum_{n=0}^{\infty}\ell^{-2n}g_{rs(n)},\qquad
\bar f_{rst}=\sum_{n=0}^{\infty}\ell^{-2n}f_{rst(n)},
\ee
we obtain $L=\sum_{n=0}^{\infty}\ell^{-2n}L_{(n)}$, with
\be\label{CSLikeAllOrders}
\ba
L_{(n)}={}&\frac12\sum_{p,j=0}^{\infty}
g_{rs(p)}a^{rA}_{(j)}\wedge da^s_{A(n-p-j)}\\
&+\frac16\epsilon_{ABC}\sum_{p,j,k=0}^{\infty}
f_{rst(p)}a^{rA}_{(j)}\wedge a^{sB}_{(k)}
\wedge a^{tC}_{(n-p-j-k)}.
\ea
\ee

In the case of GMMG, all the explicit dependence on $\ell$
in the coefficients of \eqref{GMMGLagrangian} is contained
in \eqref{GMMGLambdaExpansion}. The torsion and curvature
components associated with $\widetilde\Omega^A$ follow from
\eqref{CurvComponents3D} by replacing $\omega^A_{(n)}$ with
$\widetilde\omega^A_{(n)}$,
\be\label{GMMGCurvatureExpansion}
\ba
\widetilde T^A_{(n)}&=de^A_{(n)}
+\epsilon^A{}_{BC}\sum_{p=0}^{\infty}
\widetilde\omega^B_{(p)}\wedge e^C_{(n-p)},\\
\widetilde R^A_{(n)}&=d\widetilde\omega^A_{(n)}
+\frac12\epsilon^A{}_{BC}\sum_{p=0}^{\infty}
\widetilde\omega^B_{(p)}\wedge\widetilde\omega^C_{(n-p)}.
\ea
\ee
Using these expressions, we find
\be\label{GMMGActionExpansion}
S_{\rm GMMG}=\frac{1}{8\pi G}
\sum_{n=0}^{\infty}\ell^{-2n}
\int_{\mathcal M_3}L^{\rm GMMG}_{(n)},
\ee
where
\be\label{GMMGAllOrders}
\ba
L^{\rm GMMG}_{(n)}={}&-s\sum_{p=0}^{\infty}
e^A_{(p)}\wedge\widetilde R_{A(n-p)}
+\sum_{p=0}^{\infty}q^A_{(p)}\wedge\widetilde T_{A(n-p)}+\frac16\epsilon_{ABC}\sum_{r,p,j=0}^{\infty}
\Lambda_{0(r)}e^A_{(p)}\wedge e^B_{(j)}
\wedge e^C_{(n-r-p-j)}\\
&+\frac1{2m}CS(\widetilde\Omega)_{(n)}
-\beta\sum_{p=0}^{\infty}u^A_{(p)}
\wedge\widetilde R_{A(n-p)}-\frac{\beta}{2}\epsilon_{ABC}\sum_{p,j=0}^{\infty}
e^A_{(p)}\wedge u^B_{(j)}\wedge u^C_{(n-p-j)}\\
&+\frac{\alpha}{2}\epsilon_{ABC}\sum_{p,j=0}^{\infty}
e^A_{(p)}\wedge q^B_{(j)}\wedge q^C_{(n-p-j)}.
\ea
\ee
Here $CS(\widetilde\Omega)_{(n)}$ denotes the expansion of the
Lorentz Chern--Simons form introduced in the previous
subsection, with $\omega^A_{(n)}$ replaced by
$\widetilde\omega^A_{(n)}$. Fields and coefficients with
negative level indices are understood to vanish.
Equation \eqref{GMMGAllOrders} provides the expansion of all
the massive gravity theories in Table~\ref{tab:GMMGLimits}
to arbitrary orders.

\paragraph{Leading and next-to-leading orders.}

In analogy with \eqref{3d veilbien}, let us consider the
expansion of the fields up to next-to-leading order,
\be\label{MMGNLOFields}
\ba
E^A&=\ell^{-1}e^A+\ell^{-3}k^A,
&\Omega^A&=\omega^A+\ell^{-2}\sigma^A,\\
Q^A&=q^A+\ell^{-2}r^A,
&U^A&=u^A+\ell^{-2}v^A.
\ea
\ee
From \eqref{GMMGShiftedExpansion} we have
\be
\ba
\widetilde\Omega^A&=\widetilde\omega^A
+\ell^{-2}\widetilde\sigma^A,\\
\widetilde\omega^A&=\omega^A-\alpha q^A,\qquad
\widetilde\sigma^A=\sigma^A-\alpha r^A.
\ea
\ee
We denote by $\widetilde D$ the Lorentz covariant derivative
constructed with $\widetilde\omega^A$, and use the notation
\be\label{GMMGNLOCurvatures}
\ba
\widetilde R^A&=R^A(\widetilde\omega),\qquad
\widetilde T^A=\widetilde D e^A,\\
\widetilde H^A&=\widetilde D k^A
+\epsilon^A{}_{BC}\widetilde\sigma^B\wedge e^C.
\ea
\ee
Evaluating \eqref{GMMGAllOrders} for $n=0,1$ and discarding
boundary terms, we find
\be\label{GMMGNLOAction}
S_{\rm GMMG}=\frac{1}{8\pi G}\int_{\mathcal M_3}
\left(L^{\rm GMMG}_{(0)}+\ell^{-2}L^{\rm GMMG}_{(1)}
+\mathcal O(\ell^{-4})\right),
\ee
where
\begin{subequations}\label{GMMGL0L1}
\begin{align}
L^{\rm GMMG}_{(0)}={}&-se^A\wedge\widetilde R_A
+q^A\wedge\widetilde T_A+\frac1{2m}CS(\widetilde\omega)
\nonumber\\
&-\beta\left(
u^A\wedge\widetilde R_A
+\frac12\epsilon_{ABC}e^A\wedge u^B\wedge u^C
\right)
+\frac{\alpha}{2}\epsilon_{ABC}e^A\wedge q^B\wedge q^C,
\label{GMMGL0}\\
L^{\rm GMMG}_{(1)}={}&-s\left(
k^A\wedge\widetilde R_A+e^A\wedge\widetilde D\widetilde\sigma_A
+\frac{\varepsilon}{6}\epsilon_{ABC}e^A\wedge e^B\wedge e^C
\right)\nonumber\\
&+r^A\wedge\widetilde T_A+q^A\wedge\widetilde H_A
+\frac1m\widetilde\sigma^A\wedge\widetilde R_A\nonumber\\
&-\beta\bigg(
v^A\wedge\widetilde R_A
+u^A\wedge\widetilde D\widetilde\sigma_A\nonumber+\frac12\epsilon_{ABC}
\left(k^A\wedge u^B\wedge u^C
+2e^A\wedge u^B\wedge v^C\right)
\bigg)\nonumber\\
&+\frac{\alpha}{2}\epsilon_{ABC}
\left(k^A\wedge q^B\wedge q^C
+2e^A\wedge q^B\wedge r^C\right).
\label{GMMGL1}
\end{align}
\end{subequations}
The leading-order Lagrangian is that of GMMG with $\Lambda_0=0$.
Its Maxwellian extension is given by $L^{\rm GMMG}_{(1)}$.

The equations of motion of \eqref{GMMGL0} are given by
\eqref{GMMGOriginalEOM} with $\Lambda_0=0$ and all fields
replaced by their leading-order components. From
\eqref{GMMGL1} we obtain these equations together with
\begin{subequations}\label{GMMGNLOEOM}
\begin{align}
\widetilde H^A
+\alpha\epsilon^A{}_{BC}
\left(e^B\wedge r^C+k^B\wedge q^C\right)&=0,\\
\widetilde D\widetilde\sigma^A
+\epsilon^A{}_{BC}
\left(e^B\wedge v^C+k^B\wedge u^C\right)&=0,\\
-s\widetilde H^A
+\epsilon^A{}_{BC}\left(e^B\wedge r^C+k^B\wedge q^C\right)
+\frac1m\widetilde D\widetilde\sigma^A\nonumber\\
-\beta\left(\widetilde D v^A
+\epsilon^A{}_{BC}\widetilde\sigma^B\wedge u^C\right)&=0,\\
-s\widetilde D\widetilde\sigma^A
-\frac{s\varepsilon}{2}\epsilon^A{}_{BC}e^B\wedge e^C
+\widetilde D r^A
+\epsilon^A{}_{BC}\widetilde\sigma^B\wedge q^C\nonumber\\
-\beta\epsilon^A{}_{BC}u^B\wedge v^C
+\alpha\epsilon^A{}_{BC}q^B\wedge r^C&=0.
\end{align}
\end{subequations}
As in \eqref{GMMGOriginalEOM}, the second equation is present
for $\beta\neq0$. These are the first two orders in the
expansion of the original field equations, in agreement with
\eqref{ExpandedEOM}.

In particular, the torsion equations in terms of the shifted
spin connection $\Omega^A$ read $T^A=H^A=0$, where
$T^A$ and $H^A$ are defined in \eqref{ExtMaxCurv3D} and the
preceding text. In analogy with \eqref{GMMGSchoutenIdentity},
we expand the Schouten one-form as
\be\label{GMMGSchoutenExpansion}
S^A(\bar E)=S^A_{(0)}+\ell^{-2}S^A_{(1)}
+\mathcal O(\ell^{-4}).
\ee
Then
\be\label{GMMGExpandedSchoutenIdentity}
\ba
R^A&=\epsilon^A{}_{BC}e^B\wedge S^C_{(0)},\\
D\sigma^A&=\epsilon^A{}_{BC}
\left(e^B\wedge S^C_{(1)}+k^B\wedge S^C_{(0)}\right).
\ea
\ee
We will refer to the subleading component $S^A_{(1)}$ as the
Maxwellian Schouten one-form. Notice that it is determined by
the Lorentz curvature $D\sigma^A$, rather than the full
Maxwell curvature $F^A$ in \eqref{ExtMaxCurv3D}.

At leading and next-to-leading order, the equations
\eqref{GMMGAuxU} for the auxiliary field $U^A$ become
\begin{subequations}\label{GMMGExpandedU}
\begin{align}
R^A+K\epsilon^A{}_{BC}e^B\wedge u^C
-\frac{\alpha\beta}{2}\epsilon^A{}_{BC}u^B\wedge u^C&=0,\\
D\sigma^A+\epsilon^A{}_{BC}
(Ke^B-\alpha\beta u^B)\wedge v^C
+K\epsilon^A{}_{BC}k^B\wedge u^C
-\frac{s\alpha\varepsilon}{2}\epsilon^A{}_{BC}e^B\wedge e^C&=0.
\end{align}
\end{subequations}
Once $u^A$ and $v^A$ have been determined, the two orders
of \eqref{GMMGAuxQ} give
\begin{subequations}\label{GMMGExpandedQ}
\begin{align}
\epsilon^A{}_{BC}(Ke^B+\alpha\beta u^B)\wedge q^C
&=\frac1m\epsilon^A{}_{BC}e^B\wedge u^C+\beta Du^A,\\
\epsilon^A{}_{BC}(Ke^B+\alpha\beta u^B)\wedge r^C
&=\frac1m\epsilon^A{}_{BC}
\left(e^B\wedge v^C+k^B\wedge u^C\right)
\nonumber\\
&+\beta\left(Dv^A+\epsilon^A{}_{BC}\sigma^B\wedge u^C\right)
-\epsilon^A{}_{BC}(Kk^B+\alpha\beta v^B)\wedge q^C.
\end{align}
\end{subequations}
At higher orders, the corresponding equations are linear in
the highest-level components of the auxiliary fields, with
the same effective vielbeins as in
\eqref{GMMGExpandedU} and \eqref{GMMGExpandedQ}.

The subleading Lagrangian is invariant up to boundary terms
under the expansion of the local Lorentz transformations.
In particular, using the subleading Lorentz parameter
$\zeta^A$ of \eqref{ExtMaxGT3D}, we have
\be\label{GMMGExpandedLorentz}
\ba
\delta_\zeta\sigma^A&=D\zeta^A,
&\delta_\zeta k^A&=\epsilon^A{}_{BC}e^B\zeta^C,\\
\delta_\zeta r^A&=\epsilon^A{}_{BC}q^B\zeta^C,
&\delta_\zeta v^A&=\epsilon^A{}_{BC}u^B\zeta^C,
\ea
\ee
while the leading-order fields are invariant.

\paragraph{Maxwellian topologically massive gravity.}

In the limit $\alpha=\beta=0$, the subleading Lagrangian
\eqref{GMMGL1} reduces to
\be\label{TMGMaxwellLagrangian}
\ba
L^{\rm TMG}_{(1)}={}&-s\left(
k^A\wedge R_A+e^A\wedge D\sigma_A
+\frac{\varepsilon}{6}\epsilon_{ABC}e^A\wedge e^B\wedge e^C
\right)\\
&+r^A\wedge T_A+q^A\wedge H_A
+\frac1m\sigma^A\wedge R_A.
\ea
\ee
In this limit, the auxiliary field $U^A$ decouples from the
theory and the remaining equations determine
$Q^A=-S^A(\bar E)/m$. Hence, using
\eqref{GMMGSchoutenExpansion}, we find
\be\label{TMGExpandedSchouten}
q^A=-\frac1m S^A_{(0)},\qquad
r^A=-\frac1m S^A_{(1)}.
\ee

Notice that in the constant-curvature sector of TMG,
the auxiliary field takes the form
$Q^A=\frac{\varepsilon}{2m\ell^2}\bar E^A$,
whose expansion yields
\be
q^A=0,\qquad r^A=\frac{\varepsilon}{2m}e^A.
\ee
Restricting the auxiliary fields in this way,
the Lagrangians at leading and next-to-leading order
reduce to the Poincar\'e and extended Maxwell
Chern--Simons Lagrangians \eqref{CSL0} and
\eqref{CSL1}, respectively, with
$\alpha_0=1/(2m)$, $\beta_0=-s/2$ and
$\alpha_1=\beta_1=0$, up to the overall
normalization of the action.

\paragraph{Maxwellian minimal massive gravity.}

In the limit $\beta\to0$, keeping $\alpha$ arbitrary,
\eqref{GMMGL1} yields, up to boundary terms,
\be\label{MMGMaxwellLagrangian}
\ba
L^{\rm MMG}_{(1)}={}&L^{\rm TMG}_{(1)}
+s\alpha\left(r^A\wedge T_A+q^A\wedge H_A\right)-\frac{\alpha K}{2}\epsilon_{ABC}\left(
k^A\wedge q^B\wedge q^C
+2e^A\wedge q^B\wedge r^C\right)\\
&-\frac{\alpha}{m}\left(r^A\wedge R_A
+q^A\wedge D\sigma_A\right)+\frac{\alpha^2}{2m}\left(
2r^A\wedge Dq_A
+\epsilon_{ABC}\sigma^A\wedge q^B\wedge q^C\right)\\
&-\frac{\alpha^3}{2m}\epsilon_{ABC}
r^A\wedge q^B\wedge q^C.
\ea
\ee
The regular $\beta\to0$ limit of
\eqref{GMMGGeneralSchouten} and \eqref{GMMGAuxQ} gives
\be\label{MMGAuxSchouten}
Q^A=-\frac{1}{mK^2}\left(
S^A(\bar E)+\frac{\alpha\Lambda_0}{2}\bar E^A\right).
\ee
Using the cosmological parameter expansion in this limit,
\be\label{MMGLambdaExpansion}
\Lambda_0=-\frac{s\varepsilon}{\ell^2}
+\frac{\alpha}{4m^2K\ell^4}+\mathcal O(\ell^{-6}),
\ee
we obtain
\be\label{MMGExpandedSchouten}
\ba
q^A&=-\frac{1}{mK^2}S^A_{(0)},\\
r^A&=-\frac{1}{mK^2}
\left(S^A_{(1)}-\frac{s\alpha\varepsilon}{2}e^A\right).
\ea
\ee

\paragraph{Maxwellian new massive gravity.}

In the limit $\alpha=0$ and $m^{-1}=0$, we find
\be\label{NMGMaxwellLagrangian}
\ba
L^{\rm NMG}_{(1)}={}&
-s\left(k^A\wedge R_A+e^A\wedge D\sigma_A
+\frac{\varepsilon}{6}\epsilon_{ABC}e^A\wedge e^B\wedge e^C
\right)+r^A\wedge T_A+q^A\wedge H_A\\
&-\beta\bigg(v^A\wedge R_A+u^A\wedge D\sigma_A+\frac12\epsilon_{ABC}
\left(k^A\wedge u^B\wedge u^C
+2e^A\wedge u^B\wedge v^C\right)\bigg).
\ea
\ee

\paragraph{Maxwellian general massive gravity.}

Keeping $m^{-1}$ finite in the previous construction, we find
\be\label{GMGMaxwellLagrangian}
L^{\rm GMG}_{(1)}=L^{\rm NMG}_{(1)}
+\frac1m\sigma^A\wedge R_A.
\ee
For both NMG and GMG, the parameter $\alpha$ vanishes and
the spin connection $\widetilde\Omega^A$ coincides with
$\Omega^A$. The vacuum relation \eqref{GMMGVacuumRelations}
in this case reduces to
\be\label{GMGVacuumRelation}
\Lambda_0=s\Lambda+\frac{\beta}{4}\Lambda^2,
\ee
or equivalently,
\be\label{GMGLambdaExpansion}
\Lambda_0=-\frac{s\varepsilon}{\ell^2}
+\frac{\beta}{4\ell^4}.
\ee
From \eqref{GMMGGeneralSchouten} and \eqref{GMMGAuxQ}, we
find the auxiliary fields
\be\label{GMGAuxSchouten}
U^A=-S^A(\bar E),\qquad
Q^A=-\frac1m S^A(\bar E)-\beta\mathscr C^A(\bar E),
\ee
where the Cotton one-form $\mathscr C^A$ is defined by
\be\label{GMGCottonDefinition}
D_\Omega S^A=\epsilon^A{}_{BC}\bar E^B\wedge\mathscr C^C.
\ee
Expanding $\mathscr C^A=\mathscr C^A_{(0)}
+\ell^{-2}\mathscr C^A_{(1)}+\mathcal O(\ell^{-4})$, we obtain
\be\label{GMGExpandedCotton}
\ba
DS^A_{(0)}&=\epsilon^A{}_{BC}e^B\wedge\mathscr C^C_{(0)},\\
DS^A_{(1)}+\epsilon^A{}_{BC}\sigma^B\wedge S^C_{(0)}
&=\epsilon^A{}_{BC}\left(
e^B\wedge\mathscr C^C_{(1)}+k^B\wedge\mathscr C^C_{(0)}\right),
\ea
\ee
and
\be\label{GMGExpandedSchouten}
u^A=-S^A_{(0)},\qquad v^A=-S^A_{(1)},
\ee
\be\label{GMGExpandedQ}
\ba
q^A&=-\frac1m S^A_{(0)}-\beta\mathscr C^A_{(0)},\\
r^A&=-\frac1m S^A_{(1)}-\beta\mathscr C^A_{(1)}.
\ea
\ee
In particular, the expansion of the auxiliary fields in NMG
follows from these expressions by setting $m^{-1}=0$.
The field equations of all the Maxwellian theories constructed
above follow from the corresponding limits of
\eqref{GMMGOriginalEOM} and \eqref{GMMGNLOEOM}.

\paragraph{Third-way consistency.}

An interesting feature of the MMG limit is the third-way
consistency of the metric equations \cite{Bergshoeff:2014pca}.
In this case, eliminating the auxiliary fields from the field
equations yields
\be\label{MMGMetricEquation}
\mathcal E_{\mu\nu}\equiv
\bar\Lambda_0g_{\mu\nu}+\bar sG_{\mu\nu}
+\frac1m C_{\mu\nu}+\frac{\gamma_{\rm MMG}}{m^2}J_{\mu\nu}=0,
\ee
where $C_{\mu\nu}$ is the Cotton tensor,
\be\label{MMGJTensor}
J_{\mu\nu}=S_\mu{}^\rho S_{\rho\nu}-S S_{\mu\nu}
-\frac12g_{\mu\nu}(S_{\rho\sigma}S^{\rho\sigma}-S^2),\qquad
S=g^{\mu\nu}S_{\mu\nu},
\ee
and
\be
\ba
\bar s&=s+\alpha\left(1+\frac{\alpha\Lambda_0}{2m^2K^2}\right),
&\gamma_{\rm MMG}&=-\frac{\alpha}{K^2},\\
\bar\Lambda_0&=\Lambda_0\left(K-\frac{\alpha^3\Lambda_0}{4m^2K^2}\right).
\ea
\ee
In the corresponding orientation convention,
$\nabla_\mu J^{\mu\nu}=\epsilon^{\nu\rho\sigma}S_\rho{}^\tau
C_{\sigma\tau}$, so that
\be\label{MMGThirdWayIdentity}
\nabla_\mu\mathcal E^{\mu\nu}
=\frac{\gamma_{\rm MMG}}{m}\epsilon^{\nu\rho\sigma}
S_\rho{}^\tau\mathcal E_{\sigma\tau}.
\ee
The divergence therefore vanishes as a consequence of the
field equations rather than identically. The elimination of
the auxiliary fields in MMG must be done at the level of the
equations of motion and not by substitution into the action.

Writing $g_{\mu\nu}=g^{(0)}_{\mu\nu}
+\ell^{-2}g^{(1)}_{\mu\nu}+\mathcal O(\ell^{-4})$, with
$g^{(0)}_{\mu\nu}=\eta_{AB}e^A_\mu e^B_\nu$ and
$g^{(1)}_{\mu\nu}=2\eta_{AB}e^A_{(\mu}k^B_{\nu)}$,
and using \eqref{MMGLambdaExpansion}, we find
\be\label{MMGExpandedMetricEOM}
\ba
\mathcal E_{(0)\mu\nu}={}&(s+\alpha)G_{\mu\nu}(g^{(0)})
+\frac1m C_{\mu\nu}(g^{(0)})
+\frac{\gamma_{\rm MMG}}{m^2}J_{\mu\nu}(g^{(0)}),\\
\mathcal E_{(1)\mu\nu}={}&
\delta_{g^{(1)}}\mathcal E_{(0)\mu\nu}
-\frac{s\varepsilon\alpha^2}{2m^2K^2}G_{\mu\nu}(g^{(0)})
-s\varepsilon K g^{(0)}_{\mu\nu},
\ea
\ee
where $\delta_{g^{(1)}}$ denotes the linear variation in the
direction $g^{(1)}$. The expansion of
\eqref{MMGThirdWayIdentity}, restricted to a solution of the
leading-order equations, gives
\be
\nabla^{(0)}_\mu\mathcal E_{(1)}^{\mu\nu}
=\frac{\gamma_{\rm MMG}}{m}\epsilon_{(0)}^{\nu\rho\sigma}
S_{(0)\rho}{}^\tau\mathcal E_{(1)\sigma\tau}.
\ee
Thus, third-way consistency is inherited by the expansion of
MMG order by order. In contrast, the metric equations of
TMG, NMG and GMG satisfy an off-shell divergence identity,
which is also inherited by the expansion. We leave a detailed
analysis of the metric formulation and its consistency identity
for the full GMMG theory for future work.

\paragraph{Expansion of solutions.}

In order to illustrate the construction above, in
Appendix~\ref{app:CSLikeSolutions} we consider the
$\ell$-expansion of gravitational wave and warped geometries
in the different limits of GMMG.

\section{4D Einstein--Cartan gravity}
\label{sec:Expansion4D}

\subsection{$\ell$-expansion of the MacDowell--Mansouri action}
\label{sec:MMExpansion4D}

Let us finally consider the four-dimensional case. In analogy with
the construction of Maxwellian gravity in Section~\ref{sec:Maxwell4D},
we start from a MacDowell--Mansouri action \eqref{MMAction4D} based on the
(A)dS algebra \cite{MacDowell:1977jt}. Using the (A)dS curvature
introduced in \eqref{(A)dSRandT}, the action reads
\be\label{4D action}
S_{MM}=\frac{\kappa\varepsilon}{2}
\int_{\mathcal M_4}\epsilon_{ABCD}\,
\mathcal R^{AB}\wedge\mathcal R^{CD}.
\ee
Here we have used the Lorentz invariant pairing
\be\label{AdSPair4D}
\left\langle\mathbb J_{AB},\mathbb J_{CD}\right\rangle
=\mu\epsilon_{ABCD},
\ee
where the remaining components vanish and the overall
normalization has been absorbed into $\kappa$ in
\eqref{4D action}. Unlike the bilinear form used in the
Chern--Simons construction in three dimensions, this pairing is
not invariant under the full (A)dS algebra. Thus, the action
\eqref{4D action} is invariant under local Lorentz transformations
and diffeomorphisms, but not in general under (A)dS translations.

Inserting the expression for the Lorentz component of the (A)dS
curvature,
\be
\mathcal R^{AB}=R^{AB}(\Omega)
+\varepsilon E^A\wedge E^B,
\ee
the action \eqref{4D action} can be written as
\be\label{Smm action}
\begin{aligned}
S_{MM}=\frac{\kappa}{2}
\int_{\mathcal M_4}\epsilon_{ABCD}\big(
&\varepsilon R^{AB}(\Omega)\wedge R^{CD}(\Omega)
+2R^{AB}(\Omega)\wedge E^C\wedge E^D\\
&+\varepsilon E^A\wedge E^B\wedge E^C\wedge E^D\big).
\end{aligned}
\ee
The first term corresponds to the Lorentz Euler invariant,
whereas the remaining terms give rise to the Einstein--Cartan
action with cosmological constant.

\paragraph{Expansion of the coupling constant.}

Similarly to the three-dimensional case, before considering
the expansion of \eqref{Smm action}, it is convenient to restore
the dimensions of the (A)dS radius $\ell$.
Using the relation between the (A)dS vierbein and the pre-flat
vierbein introduced in \eqref{resc(A)dSfields}, i.e.,
$E^A=\ell^{-1}\bar E^A$, we find that, modulo the Euler invariant,
the action takes the form of the Einstein--Cartan action with
cosmological constant
\be\label{MMPreFlat4D}
\begin{aligned}
S_{MM}=\frac{\kappa}{\ell^2}
\int_{\mathcal M_4}\epsilon_{ABCD}\left(
R^{AB}(\Omega)\wedge\bar E^C\wedge\bar E^D
+\frac{\varepsilon}{2\ell^2}
\bar E^A\wedge\bar E^B\wedge\bar E^C\wedge\bar E^D
\right).
\end{aligned}
\ee
In order to obtain the
Einstein--Cartan action at leading order with a finite Newton
constant $G$, we consider the following scaling of $\kappa$,
\be\label{ExpPair4D}
\kappa=\ell^2\sum_{m=0}^{\infty}\ell^{-2m}\kappa_{(m)},
\qquad
\kappa_{(0)}=\frac{1}{32\pi G}.
\ee
Indeed, when $\ell$ is dimensionful, $G$ has dimensions of
length squared and the coefficient $\kappa$ entering
\eqref{4D action} is dimensionless. In particular, for fixed
$G$ the appropriate prescription is
$\kappa=\ell^2/(32\pi G)$, with all $\kappa_{(m)}=0$ for
$m\geq1$. We nevertheless retain the more general expansion
\eqref{ExpPair4D} in order to allow for the appearance of an
independent Einstein--Cartan contribution at subleading order,
as in the construction of Section~\ref{sec:Maxwell4D}.

With this normalization, the cosmological constant of the
four-dimensional Einstein--Cartan theory is
\be
\Lambda=-\frac{3\varepsilon}{\ell^2}.
\ee
The factor of three in this relation is due to the spacetime
dimension. Notice that the Euler term in \eqref{Smm action}
contains a contribution of order $\ell^2$ as a consequence of
\eqref{ExpPair4D}. Since it does not contribute to the local
field equations, we remove it before expanding the action.
This prescription concerns the bulk dynamics; the Euler term
could be kept when discussing boundary contributions.

\paragraph{Expansion of the action.}

Following \eqref{ExpFieldsEll}, we consider the expansion of
the gravitational gauge fields
\be\label{4d field expansion}
E^A=\sum_{m=0}^{\infty}\ell^{-2m-1}e^A_{(m)},\qquad
\Omega^{AB}=\sum_{m=0}^{\infty}\ell^{-2m}\omega^{AB}_{(m)}.
\ee
The expanded curvatures are given in \eqref{ExpCurvEll} and the expanded gauge fields transform as \eqref{ExpGaugeTransEll}. Substituting \eqref{ExpPair4D} and \eqref{4d field expansion}
into \eqref{MMPreFlat4D}, the action admits the expansion
\be\label{ExpMM4D}
S_{MM}=\sum_{m=0}^{\infty}\ell^{-2m}S^{MM}_{(m)},
\qquad
S^{MM}_{(m)}=\int_{\mathcal M_4}L^{MM}_{(m)},
\ee
where the Lagrangians at each order read
\be\label{ExpMMLagrangians4D}
L^{MM}_{(m)}=\sum_{n=0}^{m}\kappa_{(n)}
\mathcal L_{(m-n)},
\ee
with
\be\label{L terms}
\begin{aligned}
\mathcal L_{(m)}=\epsilon_{ABCD}\bigg(
&\sum_{p,q=0}^{\infty}R^{AB}(\omega)_{(p)}
\wedge e^C_{(q)}\wedge e^D_{(m-p-q)}+\frac{\varepsilon}{2}\sum_{p,q,j=0}^{\infty}
e^A_{(p)}\wedge e^B_{(q)}\wedge e^C_{(j)}
\wedge e^D_{(m-p-q-j-1)}
\bigg).
\end{aligned}
\ee
Equivalently, starting directly from \eqref{4D action}, the
coefficient $\mathcal L_{(m)}$ can be obtained from
\be
\frac{\varepsilon}{2}\epsilon_{ABCD}
\sum_{p=0}^{\infty}R^{AB}_{(p)}\wedge R^{CD}_{(m-p+1)}
\ee
after removing the boundary terms coming from the expansion of the Lorentz Euler invariant.

\paragraph{Leading and next-to-leading orders.}

Let us now restrict the expansion \eqref{4d field expansion}
to the orders associated with the extended Maxwell algebra,
as in \eqref{GFexpExtMax},
\be\label{4d expansion}
E^A=\ell^{-1}e^A+\ell^{-3}k^A,\qquad
\Omega^{AB}=\omega^{AB}+\ell^{-2}\sigma^{AB}.
\ee
The corresponding expansion of the curvature has been given
in \eqref{ExpCurvMaxwell}. In
particular, we have
\be\label{ExtMaxCurv4D}
\begin{aligned}
T^A&=De^A,&
H^A&=Dk^A+\sigma^A{}_B\wedge e^B,\\
R^{AB}&=d\omega^{AB}+\omega^A{}_C\wedge\omega^{CB},&
F^{AB}&=D\sigma^{AB}+\varepsilon e^A\wedge e^B .
\end{aligned}
\ee
Evaluating \eqref{ExpMMLagrangians4D} and \eqref{L terms}
for $m=0,1$, we find
\be\label{MMLOandNLO4D}
S_{MM}=\int_{\mathcal M_4}
\left(\kappa_{(0)}\mathcal L_0+
\ell^{-2}\left(\kappa_{(0)}\mathcal L_1+
\kappa_{(1)}\mathcal L_0\right)+\mathcal O(\ell^{-4})\right),
\ee
where
\begin{subequations}\label{4d Max Lag}
\begin{align}
\mathcal L_0={}&\epsilon_{ABCD}
R^{AB}\wedge e^C\wedge e^D,\\
\mathcal L_1={}&\epsilon_{ABCD}\left(
2R^{AB}\wedge e^C\wedge k^D
+D\sigma^{AB}\wedge e^C\wedge e^D
+\frac{\varepsilon}{2}e^A\wedge e^B\wedge e^C\wedge e^D
\right).
\end{align}
\end{subequations}
The leading-order Lagrangian corresponds to Einstein--Cartan
gravity without cosmological constant, whereas at subleading
order we recover, for $\varepsilon=1$, the Maxwellian extension
of Einstein--Cartan gravity discussed in
Section~\ref{sec:Maxwell4D}, see \eqref{ExtendedMaxwellAction4D},
up to a normalization of the coupling constants. The de Sitter
branch is obtained by changing the sign of the cosmological
term in $\mathcal L_1$.

Notice that in the four-dimensional case the two subleading
gauge fields $\sigma^{AB}$ and $k^A$ play a crucial role in the
expanded action. In particular, under the transformations
associated with the subleading Lorentz parameter
$\zeta^{AB}=\lambda^{AB}_{(1)}$, Eq.~\eqref{ExpGaugeTransEll} gives
\be
\delta_\zeta\sigma^{AB}=D\zeta^{AB},\qquad
\delta_\zeta k^A=-\zeta^A{}_B e^B,\qquad
\delta_\zeta e^A=0,\qquad \delta_\zeta\omega^{AB}=0.
\ee
Hence the contribution involving $k^A$ in $\mathcal L_1$
allows for the invariance under the homogeneous subalgebra of
the extended Maxwell algebra, as discussed in
Section~\ref{sec:Maxwell4D}. Unlike the prescription yielding the ordinary Maxwell
Chern--Simons action in three dimensions, setting $k^A=0$
in the present construction removes a term that is needed
for this invariance. Notice also that the term quadratic
in $D\sigma^{AB}$ that appears in the dAKL theory is absent
from $\mathcal L_1$. In the present construction it appears
in the expansion of the Lorentz Euler invariant and therefore
does not contribute to the bulk dynamics.

\paragraph{Equations of motion.}

The equations of motion following from the parent action
\eqref{MMPreFlat4D} can be written as
\begin{subequations}\label{MMOriginalEOM4D}
\begin{align}
\epsilon_{ABCD}\,\bar E^B\wedge
\left(R^{CD}(\Omega)+\frac{\varepsilon}{\ell^2}
\bar E^C\wedge\bar E^D\right)&=0,\\
\epsilon_{ABCD}\,D_\Omega\bar E^C\wedge\bar E^D&=0,
\end{align}
\end{subequations}
where $D_\Omega$ denotes the Lorentz covariant derivative
with respect to $\Omega^{AB}$. For an invertible vierbein,
the second equation implies vanishing torsion, whereas the
first one reproduces the Einstein equations with cosmological
constant $\Lambda=-3\varepsilon/\ell^2$.

On the other hand, varying the leading-order Lagrangian
$\mathcal L_0$ with respect to the fields $e^A$ and
$\omega^{AB}$, we find
\begin{subequations}\label{MMLOEOM4D}
\begin{align}
\epsilon_{ABCD}\,e^B\wedge R^{CD}&=0,\label{k ab}\\
\epsilon_{ABCD}\,T^C\wedge e^D&=0.\label{sigma ab}
\end{align}
\end{subequations}
The variations of $\mathcal L_1$ with respect to $k^A$ and
$\sigma^{AB}$ yield the same equations, while the variations
with respect to $e^A$ and $\omega^{AB}$ give rise to the
additional equations
\begin{subequations}\label{MMNLOEOM4D}
\begin{align}
\epsilon_{ABCD}\left(
e^B\wedge F^{CD}+k^B\wedge R^{CD}\right)&=0,\label{e ab}\\
\epsilon_{ABCD}\left(H^C\wedge e^D
+T^C\wedge k^D\right)&=0.\label{w ab}
\end{align}
\end{subequations}
The possible contribution proportional to $\kappa_{(1)}$ in
\eqref{MMLOandNLO4D} does not modify these equations, since
its variation is proportional to the leading-order equations
\eqref{MMLOEOM4D}. In particular, for an invertible
leading-order vierbein $e^A$, the equations for the spin
connection imply $T^A=0$ and $H^A=0$ and can be used to
express $\omega^{AB}$ and $\sigma^{AB}$ in terms of $e^A$
and $k^A$.

\subsection{The Schwarzschild--(A)dS black hole and its expansion}
\label{sec:SchwarzschildExpansion}

Let us consider the expansion of the Schwarzschild--(A)dS
black hole, whose metric is given by
\be\label{SchwarzschildAdSMetric}
ds^2=-f(r)dt^2+\frac{dr^2}{f(r)}+r^2
\left(d\theta^2+\sin^2\theta\,d\phi^2\right),
\qquad
f(r)=1-\frac{2m}{r}+\frac{\varepsilon r^2}{\ell^2},
\ee
where $m$ is the geometrical mass parameter. In this case we can choose the orthonormal coframe
\be\label{SchwarzschildFrame}
\bar E^0=Ndt,\qquad \bar E^1=\frac{dr}{N},\qquad
\bar E^2=r\,d\theta,\qquad
\bar E^3=r\sin\theta\,d\phi,\qquad N=\sqrt f.
\ee
Solving the torsionless condition, we find the following
nonvanishing components of the spin connection,
\be\label{SchwarzschildSpinConnection}
\begin{aligned}
\Omega^{01}&=NN'dt,& \Omega^{12}&=-N\,d\theta,\\
\Omega^{13}&=-N\sin\theta\,d\phi,&
\Omega^{23}&=-\cos\theta\,d\phi,
\end{aligned}
\ee
where the prime denotes a derivative with respect to $r$.

Keeping $m$ and the coordinates fixed, we consider the
expansion in powers of $\ell^{-2}$. Denoting
$f_0=1-2m/r$, the leading and subleading parts of the
pre-flat vierbein read
\be\label{4d table}
\begin{aligned}
e^0&=\sqrt{f_0}\,dt,&
k^0&=\frac{\varepsilon r^2}{2f_0}e^0,\\
e^1&=\frac{dr}{\sqrt{f_0}},&
k^1&=-\frac{\varepsilon r^2}{2f_0}e^1,\\
e^2&=r\,d\theta,& k^2&=0,\\
e^3&=r\sin\theta\,d\phi,& k^3&=0.
\end{aligned}
\ee
Similarly, expanding \eqref{SchwarzschildSpinConnection},
we find
\be\label{SchwarzschildExpandedConnection}
\begin{aligned}
\omega^{01}&=\frac{m}{r^2}dt,&
\sigma^{01}&=\varepsilon r\,dt,\\
\omega^{12}&=-\sqrt{f_0}\,d\theta,&
\sigma^{12}&=-\frac{\varepsilon r^2}{2\sqrt{f_0}}d\theta,\\
\omega^{13}&=-\sqrt{f_0}\sin\theta\,d\phi,&
\sigma^{13}&=-\frac{\varepsilon r^2\sin\theta}{2\sqrt{f_0}}d\phi,\\
\omega^{23}&=-\cos\theta\,d\phi,&
\sigma^{23}&=0,
\end{aligned}
\ee
where the remaining independent components vanish.
The expansions are regular in the region $f_0>0$ provided
$r^2/(\ell^2 f_0)\ll1$. In particular, the expansion in
these coordinates is not uniform near the Schwarzschild
horizon or at distances comparable to the (A)dS radius.

Let us now consider the curvature components associated with
these fields. Introducing the functions
\be
\mu=\frac{m}{r^3},\qquad
h=\frac{\varepsilon r^2}{2f_0},
\ee
the nonvanishing components of the leading-order curvature
are
\be\label{SchwarzschildR}
\begin{aligned}
R^{01}&=2\mu e^0\wedge e^1,&
R^{23}&=2\mu e^2\wedge e^3,\\
R^{0i}&=-\mu e^0\wedge e^i,&
R^{1i}&=-\mu e^1\wedge e^i,
\qquad i=2,3.
\end{aligned}
\ee
On the other hand, the Maxwellian curvature reads
\be\label{SchwarzschildF}
\begin{aligned}
F^{01}&=0,& F^{23}&=0,\\
F^{0i}&=-h\mu e^0\wedge e^i,&
F^{1i}&=h\mu e^1\wedge e^i,
\qquad i=2,3.
\end{aligned}
\ee
Since the original spin connection is torsionless, its
leading and subleading components satisfy $T^A=H^A=0$.
Moreover, it follows directly from \eqref{SchwarzschildR}
and \eqref{SchwarzschildF} that the leading and subleading
vierbein equations \eqref{k ab} and \eqref{e ab} hold.
In particular, in the subleading equation the two
contributions involving $F^{AB}$ and $k^A$ are in general
nonvanishing, but their sum vanishes. For example,
for $A=0$ they read
\be
\ba
\epsilon_{0BCD}e^B\wedge F^{CD}
&=4h\mu e^1\wedge e^2\wedge e^3,\\
\epsilon_{0BCD}k^B\wedge R^{CD}
&=-4h\mu e^1\wedge e^2\wedge e^3.
\ea
\ee
This cancellation illustrates the role played by the
subleading vierbein in the four-dimensional case.

Thus at leading order we recover the Schwarzschild solution
of Einstein--Cartan gravity, while the subleading components
\eqref{4d table} and \eqref{SchwarzschildExpandedConnection}
provide a solution of the corresponding Maxwellian theory.
Notice that both $R^{AB}$ and $F^{AB}$ are proportional to
the mass parameter $m$ and vanish in the maximally symmetric
case $m=0$, even though the subleading gauge fields do not
vanish in that case.

The extension of this construction to the rotating case,
starting from the Kerr--(A)dS solution, is presented in
Appendix~\ref{app:KerrExpansion}.

\section{$\ell$-expansion of higher-dimensional gravity}
\label{sec:HigherD}

The constructions considered in the
previous sections admit a generalization to arbitrary spacetime
dimensions. In this section we consider the expansion of
higher-dimensional Chern--Simons and Born--Infeld gravity, as
well as of the topological gravity actions in even
dimensions \cite{Chamseddine:1989nu,Chamseddine:1990gk,Troncoso:1999pk}.

\subsection{Lovelock gravity}
\label{sec:Lovelock}

Let us start by considering the Lanczos--Lovelock action
\cite{Lovelock:1971yv,Lovelock:1972vz}
\be\label{LovelockActionHD}
S_{\rm LL}=\int_{\mathcal M_D}\sum_{p=0}^{[D/2]}
\alpha_p\mathcal L_{(p)},
\ee
where $[D/2]$ denotes the integer part of $D/2$ and
\be\label{LovelockLagrangian}
\mathcal L_{(p)}=\epsilon_{A_1\cdots A_D}
R^{A_1A_2}(\Omega)\wedge\cdots\wedge
R^{A_{2p-1}A_{2p}}(\Omega)\wedge
E^{A_{2p+1}}\wedge\cdots\wedge E^{A_D}.
\ee
The coefficients $\alpha_p$ are arbitrary constants. In
particular, the terms with $p=0$ and $p=1$ correspond to
the cosmological and Einstein--Hilbert terms, respectively,
whereas for $D$ even the term with $p=D/2$ corresponds to
the Lorentz Euler invariant. In the absence of torsion,
\eqref{LovelockActionHD} describes the most general Lovelock
metric theory, whose metric field equations are of second
order. Here, however, we consider the first-order formulation,
in which the vielbein and spin connection are independent fields.
Unlike in Einstein--Cartan gravity in four dimensions, the
equation for the spin connection in higher-dimensional Lovelock
gravity does not in general imply the vanishing of torsion
\cite{Troncoso:1999pk}.

Inserting the expansion of the gravitational gauge fields
\eqref{ExpFieldsEll} into \eqref{LovelockLagrangian}, we find
\be\label{LpExp}
\mathcal L_{(p)}=\sum_{k=0}^{\infty}
\ell^{-D+2p-2k}L_{(p,k)},
\ee
where
\be\label{LovelockExpCoefficients}
\begin{aligned}
L_{(p,k)}={}&\epsilon_{A_1\cdots A_D}
\sum_{m_1,\ldots,m_{D-p}=0}^{\infty}
R^{A_1A_2}(\omega)_{(m_1)}\wedge\cdots\wedge
R^{A_{2p-1}A_{2p}}(\omega)_{(m_p)}\\
&\qquad\wedge e^{A_{2p+1}}_{(m_{p+1})}
\wedge\cdots\wedge e^{A_D}_{(m_{D-p})}
\,\delta_k^{m_1+\cdots+m_{D-p}}.
\end{aligned}
\ee
Here $R^{AB}(\omega)_{(m)}$ denote the coefficients in the
expansion of the Lorentz curvature $R^{AB}(\Omega)$, rather
than of $\mathcal R^{AB}$, i.e.,
\be
R^{AB}(\omega)_{(m)}=R^{AB}_{(m)}
-\varepsilon\sum_{r,s=0}^{\infty}
e^A_{(r)}\wedge e^B_{(s)}\,\delta_m^{r+s+1},
\ee
where $R^{AB}_{(m)}$ is given in \eqref{ExpCurvComponents}.
In the following, it will be understood that $L_{(p,k)}=0$
for $k<0$.

Using $E^A=\ell^{-1}\bar E^A$, we see that the coefficients
multiplying the Lovelock terms constructed out of the pre-flat
vielbein $\bar E^A$ are $\ell^{-D+2p}\alpha_p$. Thus, if the
couplings of the different Lovelock terms are independent,
we can consider the rescaling
\be\label{ExpLovelockCouplings}
\alpha_p=\ell^{D-2p}\sum_{r=0}^{\infty}
\ell^{-2r}\alpha_{p(r)}.
\ee
Restoring the dimensions of $\ell$, the constants $\alpha_{p(0)}$
have dimensions of length to the power $2p-D$. In this case,
the action \eqref{LovelockActionHD} admits the expansion
\be\label{ExpLovelockAction}
S_{\rm LL}=\int_{\mathcal M_D}\sum_{m=0}^{\infty}
\ell^{-2m}L^{\rm LL}_{(m)},\qquad
L^{\rm LL}_{(m)}=\sum_{p=0}^{[D/2]}\sum_{r=0}^m
\alpha_{p(r)}L_{(p,m-r)}.
\ee
In particular, the Einstein--Cartan action without cosmological
constant can be obtained at leading order by keeping only
$\alpha_{1(0)}$ non-vanishing among the bulk couplings.
Different choices for the couplings at subleading orders
give rise to different extensions of this theory.

As shown in \cite{Troncoso:1999pk}, there are two particular
choices of the Lovelock coefficients for which the action
acquires a geometrical interpretation in terms of the (A)dS
curvature. In odd dimensions the action becomes a
Chern--Simons action for the (A)dS algebra, whereas in even
dimensions it takes the form of a Born--Infeld action.
Since in these cases the coefficients $\alpha_p$ are not
independent, the rescaling \eqref{ExpLovelockCouplings}
has to be reconsidered.

\subsubsection{Higher-dimensional Chern--Simons gravity}
\label{sec:HDCS}

In $D=2n+1$ dimensions we consider the Chern--Simons action
for the (A)dS connection \eqref{A(A)dS}, constructed using
the invariant tensor whose non-vanishing components are
\be\label{HDCSInvTensor}
\left\langle
\mathbb J_{A_1A_2}\cdots
\mathbb J_{A_{2n-1}A_{2n}}\mathbb P_{A_{2n+1}}
\right\rangle\propto\epsilon_{A_1\cdots A_{2n+1}}.
\ee
Up to boundary terms and absorbing the normalization of the
invariant tensor into the constant $\kappa_{\rm CS}$, the
Chern--Simons action can be written as
\cite{Chamseddine:1989nu,Troncoso:1999pk}
\be\label{HDCSAction}
\begin{aligned}
S_{\rm CS}&=\kappa_{\rm CS}
\int_{\mathcal M_{2n+1}}\int_0^1dt\,
\epsilon_{A_1\cdots A_{2n+1}}\,
\left(R^{A_1A_2}(\Omega)+\varepsilon t^2 E^{A_1}\wedge E^{A_2}\right)
\wedge\cdots\\
&\qquad\qquad\wedge
\left(R^{A_{2n-1}A_{2n}}(\Omega)
+\varepsilon t^2 E^{A_{2n-1}}\wedge E^{A_{2n}}\right)
\wedge E^{A_{2n+1}}\\
&=\kappa_{\rm CS}\int_{\mathcal M_{2n+1}}
\sum_{p=0}^{n}\frac{1}{2n+1-2p}
\binom{n}{p}\varepsilon^{n-p}\mathcal L_{(p)}.
\end{aligned}
\ee
The exterior derivative of the Chern--Simons form is
proportional to the (A)dS characteristic form
$\langle\mathcal F^{n+1}\rangle$. Notice that we are considering
only the gravitational Chern--Simons form associated with
the Levi-Civita tensor, and not the additional Chern--Simons
forms that can be constructed from other invariant tensors
in particular dimensions.

In order to obtain an expansion of the action starting at
order $\ell^0$, we consider the following rescaling of the
overall constant,
\be\label{HDCSCouplingExpansion}
\kappa_{\rm CS}=\ell\sum_{r=0}^{\infty}
\ell^{-2r}\kappa^{\rm CS}_{(r)}.
\ee
Using the expansion of the individual Lovelock terms
\eqref{LpExp}, the action takes the form
\be\label{HDCSExpansion}
S_{\rm CS}=\int_{\mathcal M_{2n+1}}
\sum_{m=0}^{\infty}\ell^{-2m}L^{\rm CS}_{(m)},
\ee
where
\be\label{HDCSExpLagrangians}
L^{\rm CS}_{(m)}=
\sum_{r=0}^m\kappa^{\rm CS}_{(r)}
\sum_{p=0}^n\frac{1}{2n+1-2p}
\binom{n}{p}\varepsilon^{n-p}
L_{(p,m-r-n+p)}.
\ee
As an example, let us evaluate the first two terms in this
expansion using the gravitational fields \eqref{GFexpExtMax}.
In order to simplify the expressions, in the following we
omit Lorentz indices and wedge products inside the contraction
with the Levi-Civita tensor. Thus, $\epsilon R^p e^q$ denotes
the contraction of $p$ curvature two-forms and $q$ vielbein
one-forms with $\epsilon_{A_1\cdots A_D}$.
We find
\be\label{HDCSLOandNLO}
\begin{aligned}
L^{\rm CS}_{(0)}={}&
\kappa^{\rm CS}_{(0)}\epsilon R^n e,\\
L^{\rm CS}_{(1)}={}&
\kappa^{\rm CS}_{(1)}\epsilon R^n e
+\kappa^{\rm CS}_{(0)}\epsilon\left(
R^n k+nR^{n-1}D\sigma\, e
+\frac{n\varepsilon}{3}R^{n-1}e^3\right).
\end{aligned}
\ee
The leading-order term is a Chern--Simons Lagrangian for
the Poincar\'e algebra, whereas the next-to-leading order
term is a Chern--Simons Lagrangian for the extended Maxwell
algebra. In fact, the Lagrangians \eqref{HDCSExpLagrangians}
can be associated with finite truncations of the
Poincar\'e$_\infty$ algebra \eqref{PoincareInftyAlg} by
considering the invariant tensors
\be\label{HDCSExpandedInvariant}
\begin{aligned}
&\left\langle
\mathcal J^{(q_1)}_{A_1A_2}\cdots
\mathcal J^{(q_n)}_{A_{2n-1}A_{2n}}
\mathcal P^{(q_{n+1})}_{A_{2n+1}}
\right\rangle_{(m)}\\
&\hspace{24mm}\propto
\kappa^{\rm CS}_{(m-q_1-\cdots-q_{n+1})}
\epsilon_{A_1\cdots A_{2n+1}},
\end{aligned}
\ee
where the constants with negative indices are understood to
vanish. In particular, for $n=1$, \eqref{HDCSLOandNLO} gives
the Einstein--Hilbert sector of the three-dimensional
Chern--Simons Lagrangians \eqref{CSL0L1}. For $n>1$, however,
the leading-order Lagrangian is a Lovelock term of order $n$
in the curvature rather than the Einstein--Hilbert term.

\subsubsection{Born--Infeld gravity}
\label{sec:BI}

In $D=2n$ dimensions ($n\geq2$), instead of the
Chern--Simons action \eqref{HDCSAction}, we consider the
Born--Infeld action \cite{Troncoso:1999pk}
\be\label{HDBIAction}
S_{\rm BI}=\frac{\varepsilon\kappa_{\rm BI}}{n}
\int_{\mathcal M_{2n}}\epsilon_{A_1\cdots A_{2n}}
\mathcal R^{A_1A_2}\wedge\cdots\wedge
\mathcal R^{A_{2n-1}A_{2n}}.
\ee
Notice that \eqref{HDBIAction} is the generalization of the
MacDowell--Mansouri action \eqref{4D action} to even
dimensions. As in four dimensions, the action is invariant
under local Lorentz transformations and diffeomorphisms
but not, in general, under the full (A)dS algebra.
Expressing the (A)dS curvature in terms of the Lorentz
curvature and the vielbein, we find
\be\label{HDBILovelock}
S_{\rm BI}=\frac{\kappa_{\rm BI}}{n}
\int_{\mathcal M_{2n}}\sum_{p=0}^{n}
\binom{n}{p}\varepsilon^{n-p+1}\mathcal L_{(p)}.
\ee
The term with $p=n$ corresponds to the Euler invariant.
As in Section~\ref{sec:MMExpansion4D}, we remove this term
before expanding the action, since we are interested in the
bulk dynamics. Thus, a finite leading-order Lagrangian
can be obtained by considering the rescaling
\be\label{HDBICouplingExpansion}
\kappa_{\rm BI}=\ell^2\sum_{r=0}^{\infty}
\ell^{-2r}\kappa^{\rm BI}_{(r)}.
\ee
Using \eqref{LpExp}, we find
\be\label{HDBIExpansion}
S_{\rm BI}=\int_{\mathcal M_{2n}}
\sum_{m=0}^{\infty}\ell^{-2m}L^{\rm BI}_{(m)},
\ee
where
\be\label{HDBIExpLagrangians}
L^{\rm BI}_{(m)}=
\sum_{r=0}^m\kappa^{\rm BI}_{(r)}
\sum_{p=0}^{n-1}\frac{1}{n}
\binom{n}{p}\varepsilon^{n-p+1}
L_{(p,m-r-n+1+p)}.
\ee
Evaluating the leading and next-to-leading order Lagrangians,
we obtain
\be\label{HDBILOandNLO}
\begin{aligned}
L^{\rm BI}_{(0)}={}&
\kappa^{\rm BI}_{(0)}\epsilon R^{n-1}e^2,\\
L^{\rm BI}_{(1)}={}&
\kappa^{\rm BI}_{(1)}\epsilon R^{n-1}e^2
+\kappa^{\rm BI}_{(0)}\epsilon\left(
2R^{n-1}e\,k+(n-1)R^{n-2}D\sigma\,e^2
+\frac{(n-1)\varepsilon}{2}R^{n-2}e^4\right).
\end{aligned}
\ee
In particular, for $n=2$, we recover the Lagrangians
\eqref{MMLOandNLO4D} obtained from the MacDowell--Mansouri
action. For $n>2$, \eqref{HDBILOandNLO} defines the analogous
Maxwellian extension of the Lovelock term that is of order
$n-1$ in the curvature. As in four dimensions, the
Lagrangians are invariant, modulo boundary terms, under
the expanded Lorentz subalgebra.

\paragraph{On the rescaling of the coupling constants.}
There is a difference between the rescalings
\eqref{HDCSCouplingExpansion} and \eqref{HDBICouplingExpansion}
and the prescriptions considered in three and four dimensions,
where the Einstein--Hilbert term was kept finite by fixing
the Newton constant $G$. Indeed, restoring the dimensions
of $\ell$, the maximally symmetric vacuum with
$R^{AB}(\Omega)=-\varepsilon\ell^{-2}\bar E^A\wedge\bar E^B$
has cosmological curvature
$\Lambda=-\varepsilon(D-1)(D-2)/(2\ell^2)$.
If we require the coefficient of the Einstein--Hilbert term
constructed out of $\bar E^A$ to be
$g_D=1/(16\pi G(D-2)!)$, the appropriate rescalings of
the constants in \eqref{HDCSAction} and \eqref{HDBIAction}
are, respectively,
\be\label{HDGravityFixedG}
\kappa_{\rm CS}=\frac{2n-1}{n}\varepsilon^{n-1}
g_{2n+1}\ell^{2n-1},\qquad
\kappa_{\rm BI}=\varepsilon^n g_{2n}\ell^{2n-2}.
\ee
In this prescription the same Lagrangians
\eqref{HDCSExpLagrangians} and \eqref{HDBIExpLagrangians}
are obtained, but the corresponding expansions start at
order $\ell^{2(n-1)}$ and $\ell^{2(n-2)}$, respectively,
rather than at order $\ell^0$. This can be seen directly
by factoring out these powers of $\ell$ from the coupling
constants. Thus, for $D>4$, keeping a finite coefficient
of the Einstein--Hilbert term comes at the price of having
higher-curvature terms with divergent coefficients in the
flat limit. Unlike the Euler invariant, these terms cannot
in general be removed without modifying the dynamics.
Conversely, the finite prescriptions
\eqref{HDCSCouplingExpansion} and \eqref{HDBICouplingExpansion}
keep the highest non-topological Lovelock term finite.
The Einstein--Hilbert contribution then appears at a higher
order in the expansion.

\subsection{Topological gravity in even dimensions}
\label{sec:HDTopologicalGravity}

Let us finally consider the topological gravity action
introduced in \cite{Chamseddine:1990gk}. In $D=2n$
dimensions, this action can be constructed out of the
(A)dS curvature and a scalar field in the vector
representation of the (A)dS group,
$\widehat\Phi^{\widehat A}=(\Phi^A,\Phi)$.
Denoting the additional (A)dS index by $\star$, we use
the convention $\widehat\eta_{\star\star}=-\varepsilon$,
$\widehat\epsilon_{\star A_1\cdots A_{2n}}
=\epsilon_{A_1\cdots A_{2n}}$, so that the components of
the (A)dS curvature are
$\widehat{\mathcal F}^{AB}=\mathcal R^{AB}$ and
$\widehat{\mathcal F}^{A\star}=\mathcal T^A$.
The action is given by
\be\label{HDTopologicalAction}
\begin{aligned}
S_{\rm TG}&=\frac{\kappa_{\rm TG}}{2}\int_{\mathcal M_{2n}}
\widehat\epsilon_{\widehat A_0\cdots\widehat A_{2n}}
\widehat\Phi^{\widehat A_0}
\widehat{\mathcal F}^{\widehat A_1\widehat A_2}
\wedge\cdots\wedge
\widehat{\mathcal F}^{\widehat A_{2n-1}\widehat A_{2n}}\\
&=\frac{\kappa_{\rm TG}}{2}\int_{\mathcal M_{2n}}
\epsilon_{A_1\cdots A_{2n}}\left(
\Phi\,\mathcal R^{A_1A_2}\wedge\cdots\wedge
\mathcal R^{A_{2n-1}A_{2n}}\right.\\
&\hspace{37mm}\left.
+2n\,\Phi^{A_1}\mathcal T^{A_2}\wedge
\mathcal R^{A_3A_4}\wedge\cdots\wedge
\mathcal R^{A_{2n-1}A_{2n}}\right).
\end{aligned}
\ee
Unlike the Born--Infeld action, \eqref{HDTopologicalAction}
is invariant under the full (A)dS algebra, owing to the
transformation of the additional scalar fields.
In particular, for $n=1$, we recover the BF action
\eqref{BFAction2} by dualizing the Lorentz curvature as in
Section~\ref{sec:BF} and identifying
\be
\Phi=X,\qquad \epsilon_{AB}\Phi^A=\varepsilon X_B,
\qquad \kappa_{\rm TG}=\mu.
\ee
For $n>1$, the scalar fields are not in the adjoint
representation and the action is of higher order in the
curvature.

\paragraph{Expansion of the scalar fields and the action.}
In analogy with the expansion \eqref{x and xa sum} of the
scalar fields in two dimensions, we consider the following
expansion of the components of $\widehat\Phi^{\widehat A}$,
\be\label{HDTopologicalScalarExp}
\Phi=\sum_{m=0}^{\infty}\ell^{-2m}\phi_{(m)},\qquad
\Phi^A=\sum_{m=-1}^{\infty}\ell^{-2m-1}\phi^A_{(m)}.
\ee
Thus, a regular expansion of $\ell^{-1}\Phi^A$ includes as
a particular case a regular expansion of $\ell\Phi^A$,
which is recovered by setting $\phi^A_{(-1)}=0$.
This restriction is consistent with the expansion of the
(A)dS gauge transformations. Indeed, under these
transformations,
\be
\delta\Phi^A=-\lambda^A{}_B\Phi^B+\varepsilon\lambda^A\Phi,
\qquad
\delta\Phi=\lambda_A\Phi^A,
\ee
so that at order $\ell$ the vector field
$\phi^A_{(-1)}$ transforms only under the leading-order
Lorentz transformations. In $D=2$ the two prescriptions
correspond precisely to the adjoint and coadjoint
expansions discussed in Section~\ref{sec:BF}.

Considering also the expansion of the overall constant
\be
\kappa_{\rm TG}=\sum_{r=0}^{\infty}
\ell^{-2r}\kappa^{\rm TG}_{(r)},
\ee
and using the curvature expansions \eqref{ExpCurvEll},
the action \eqref{HDTopologicalAction} can be written as
\be\label{HDTopologicalExpansion}
S_{\rm TG}=\int_{\mathcal M_{2n}}
\sum_{m=0}^{\infty}\ell^{-2m}L^{\rm TG}_{(m)},\qquad
L^{\rm TG}_{(m)}=\frac12\sum_{r=0}^{m}
\kappa^{\rm TG}_{(r)}\mathcal U_{(m-r)},
\ee
where
\be\label{HDTopologicalLagrangians}
\begin{aligned}
\mathcal U_{(m)}={}&
\epsilon_{A_1\cdots A_{2n}}\left(
\sum_{q_0,\ldots,q_n=0}^{\infty}
\phi_{(q_0)}R^{A_1A_2}_{(q_1)}\wedge\cdots\wedge
R^{A_{2n-1}A_{2n}}_{(q_n)}
\,\delta_m^{q_0+\cdots+q_n}\right.\\
&\left.\quad
+2n\sum_{q_0=-1}^{\infty}\sum_{q_1,\ldots,q_n=0}^{\infty}
\phi^{A_1}_{(q_0)}T^{A_2}_{(q_1)}\wedge
R^{A_3A_4}_{(q_2)}\wedge\cdots\wedge
R^{A_{2n-1}A_{2n}}_{(q_n)}
\,\delta_m^{q_0+\cdots+q_n+1}\right).
\end{aligned}
\ee
Notice that, unlike in \eqref{LovelockExpCoefficients},
the curvatures $R^{AB}_{(m)}$ appearing here are the
coefficients in the expansion of the full (A)dS curvature.

To illustrate the structure of the expansion, let us
consider again the gravitational fields \eqref{GFexpExtMax}
and write the scalar fields as
\be
\Phi=\phi+\ell^{-2}\chi,\qquad
\Phi^A=\ell a^A+\ell^{-1}b^A.
\ee
Using the notation introduced in
\eqref{ExtMaxCurv4D}, the leading and next-to-leading order
terms in \eqref{HDTopologicalLagrangians} read
\be\label{HDTopologicalLOandNLO}
\begin{aligned}
\mathcal U_{(0)}={}&
\epsilon\left(\phi R^n+2n\,aTR^{n-1}\right),\\
\mathcal U_{(1)}={}&
\epsilon\left(\chi R^n+n\phi FR^{n-1}
+2n(bT+aH)R^{n-1}
+2n(n-1)aTFR^{n-2}\right),
\end{aligned}
\ee
where the last term is absent for $n=1$. As in the
previous subsections, all Lorentz indices and wedge
products are understood in the contraction with the
Levi-Civita tensor.
The leading-order action has the same form as the
Poincar\'e invariant version of Chamseddine gravity.
On the other hand, restricting to $a^A=0$, we find a
leading-order action containing only the Lorentz Euler
density coupled to the scalar $\phi$, and a
next-to-leading order action that depends on the Maxwell
gauge fields but not on the additional vector gauge field
$k^A$. For non-vanishing $a^A$ this additional gauge field
does enter the next-to-leading order Lagrangian through
$H^A$. In particular, for $n=1$ the two cases reproduce
the BF expansions discussed in Section~\ref{sec:BF},
including the fact that the Cangemi--Jackiw Lagrangian
is recovered at subleading order for $a^A=0$.

\section{Conclusions and outlook}

In this work we have studied the expansion of gravitational
theories in powers of the cosmological constant from the
point of view of their gauge theoretical formulation.
In analogy with the non-relativistic expansion of gravity,
we have shown that the rescaling of the generators that
defines the contraction from the (A)dS to the Poincar\'e
algebra allows us to define an expansion of the corresponding
gravitational gauge fields beyond the strict flat limit.
The algebraic structure underlying this expansion is given
by the Poincar\'e$_\infty$ algebra, whose finite truncations
define different extensions of the Poincar\'e algebra.
In particular, the gauge fields associated with the Maxwell
algebra and its extension by an additional Lorentz-vector
generator arise naturally as the first subleading
contributions to the spin connection and the vielbein,
respectively. This provides a geometric interpretation
of the additional gauge fields entering Maxwellian gravity
in terms of the corrections to the flat limit due to the
presence of a non-vanishing cosmological constant.

In two spacetime dimensions, we have shown that the
singular behavior of the (A)dS invariant bilinear form
in the flat limit allows us to consider two different
expansions of the scalar fields entering the BF formulation
of Jackiw--Teitelboim gravity. In the case of the adjoint
prescription, we recover the Cangemi--Jackiw formulation
of flat dilaton gravity at next-to-leading order.
On the other hand, the coadjoint prescription leads to
a Poincar\'e invariant BF theory at leading order and to
a BF theory invariant under the extended Maxwell algebra
at next-to-leading order. Both prescriptions are naturally
contained in a more general expansion of the scalar fields.
We have illustrated the difference between them by
considering two expansions of the JT black hole, which
differ in the choice of parameters held fixed in the
flat limit.

We have also extended this construction to more general
dilaton gravity models by considering their formulation
as PSMs. In this case, the expansion
leads to nonlinear generalizations of the Maxwellian
BF theories, whose gauge transformations involve
field-dependent structure functions rather than structure
constants. From the geometric point of view, this
construction provides a generalization of the Maxwell
symmetry to the case of Lie algebroids. The resulting
Maxwell algebroids reproduce the ordinary and extended
Maxwell gauge symmetries in the particular case of BF
theories. We have illustrated this construction by
considering the expansion of black hole solutions
with different dilaton potentials, for which the
Maxwellian curvature is in general non-vanishing.

In three spacetime dimensions, the expansion of the
Chern--Simons action for (A)dS gravity allows us to
recover both the ordinary and the extended Maxwell
Chern--Simons theories by considering different choices
of the coupling constants. In particular, keeping Newton's
constant finite in the flat limit naturally leads to the
extended Maxwell theory, whereas the ordinary Maxwell
theory is recovered at the expense of losing the
Einstein--Hilbert term at leading order. We have also
extended our construction to generalized minimal massive
gravity in its Chern--Simons-like formulation, obtaining
as particular cases Maxwellian versions of topologically
massive gravity, minimal massive gravity, new massive
gravity and general massive gravity. In the case of
minimal massive gravity, we have shown that the third-way
consistency of the original theory is inherited order by
order by the expanded equations of motion.

In four spacetime dimensions, we have considered the
expansion of the MacDowell--Mansouri action and its
relation to Maxwellian extensions of Einstein--Cartan
gravity previously considered in the literature.
Unlike in the latter theories, the presence of the
subleading vierbein in our construction allows us to
obtain a next-to-leading order action which is invariant
under the homogeneous Maxwell subalgebra. We have also
shown how the construction can be extended to arbitrary
spacetime dimensions by considering Lovelock gravity,
including the particular cases of Chern--Simons gravity
in odd dimensions and Born--Infeld gravity in even
dimensions, as well as the topological gravity theories
introduced. In particular, the expansion
of the latter can be regarded as a higher-dimensional
generalization of the construction considered in the
case of two-dimensional BF theories.

An advantage of the construction presented here is that
solutions of the expanded theories can be systematically
obtained from solutions of the original gravitational
models, without the need to solve the expanded equations
of motion independently. In two dimensions, we have
considered different expansions of the JT black hole,
as well as black hole solutions of deformed JT gravity
and dilaton gravity with a sinh potential. In three dimensions, we have considered the expansion of the BTZ, as well
as non-Einstein solutions of three-dimensional massive
gravity theories. In four dimensions we have developed the expansion of the Schwarzschild--(A)dS and Kerr--(A)dS black holes. These examples allow us to understand
how the information about the original geometry that
is lost when taking the flat limit is encoded in the
additional fields of the expanded theories.

There are several directions in which the results
presented here can be extended. Throughout this work
we have considered gravity in its first-order formulation.
It would be interesting to study the second-order
formulation of the expanded theories and the relation
between the expansion of the gravitational gauge fields
and that of the metric. In particular, this would allow
us to better understand the role of the additional
fields from the point of view of metric gravity, as
well as to study the propagating degrees of freedom
and the unitarity of the expanded theories.

It would also be interesting to explore the conformal
extension of the geometries considered here. In particular,
one could study whether Maxwellian extensions of conformal
symmetry and their associated gauge theories can be obtained
from an expansion procedure analogous to the one considered
in this work.

Another interesting direction is the application of the results
presented here to flat space holography. In particular, the
expansion of gravitational theories in powers of the cosmological
constant could provide a framework to study corrections to the
holographic description of gravity around the flat limit.
In this context, it would be interesting to understand the
relation between the additional gravitational fields entering
the expanded theories and the expansions of the holographic
boundary data considered in
\cite{Campoleoni:2023fug,Bekaert:2026cib}.

Finally, it would be interesting to understand the
construction of the Maxwell algebroids obtained here
from the point of view of a more general expansion
procedure for Lie algebroids. Such a construction
would provide a geometric generalization of the Lie
algebra expansion techniques underlying the gravitational
models considered in this work.

\acknowledgments
The authors thank Daniel Grumiller, Marc Henneaux and
Hamed Adami for valuable comments and enlightening discussions.
We especially thank Joaquim Gomis for his participation
in the initial discussions of this project. P.S.-R. and A.M. have been supported by an appointment to the JRG Program at the Asia Pacific Center for Theoretical Physics (APCTP) through the Science and Technology Promotion Fund and the Lottery Fund of the Korean Government, as well as by the National Research Foundation of Korea (NRF) grant funded by the Korean Government (MSIT) (No.~RS-2026-25499707). P.S.-R. and A.M. have also received support from the Korean local governments of Gyeongsangbuk-do Province and Pohang City. D.M.P. acknowledges financial support from ANID-Chile through
FONDECYT Grant No.~11240533. P.S. acknowledges partial
financial support from ANID-Chile through FONDECYT
Grant No.~1262414 and from the Vicerrector\'ia de Investigaci\'on
e Innovaci\'on through Grant UNAP-VRII No.~091/25. The authors acknowledge the use of OpenAI's GPT-6.2 and
GPT-6.3 models for assistance with language editing,
cross-checking analytical derivations and verifying
bibliographic references. The authors take full
responsibility for the content of this work.

\appendix

\section{Expansion of the JT black hole at fixed horizon radius}
\label{app:JTCoadjointExpansion}

Let us now consider a different expansion of the JT black
hole in which the auxiliary fields start at order $\ell$
rather than at order $\ell^{-1}$. To this end, instead of
keeping the surface gravity fixed as in
\eqref{JTRindlerFunction}, we keep $r_h$ fixed. Although
the static form of the metric does not admit a regular
flat limit for this choice, we can write the metric in
ingoing Eddington--Finkelstein coordinates,
\be\label{JTEFMetric}
ds^2=2\,dv\,dr-\frac{h(r)}{\ell^2}dv^2,\qquad
h(r)=r^2-r_h^2,
\ee
where $dv=dt+dr/f(r)$, with $f(r)=h(r)/\ell^2$,
at finite $\ell$ in the static coordinate patch.
In these coordinates, the metric admits a non-degenerate
flat limit. We choose an orthonormal coframe as follows:
\be
\bar E^0=\frac{1}{\sqrt{2}}
\left[\left(1+\frac{h(r)}{2\ell^2}\right)dv-dr\right],
\qquad
\bar E^1=\frac{1}{\sqrt{2}}
\left[\left(1-\frac{h(r)}{2\ell^2}\right)dv+dr\right].
\ee
Using the torsion-free condition, we obtain
\be
\Omega=\frac{h'(r)}{2\ell^2}dv=\frac{r}{\ell^2}dv.
\ee
In analogy with the expansion at fixed surface gravity,
we consider a solution of the dilaton equation that is
proportional to the radial coordinate, $X=Cr$ with $C\ne0$. This time,
however, we keep the constant $C$ fixed rather than scaling
it with $\ell$. Solving the remaining equations in
\eqref{2d eom} gives
\be\label{JTEFDilaton}
X=Cr,\qquad
X^0=\frac{C\ell}{\sqrt{2}}
\left(1+\frac{h(r)}{2\ell^2}\right),\qquad
X^1=\frac{C\ell}{\sqrt{2}}
\left(1-\frac{h(r)}{2\ell^2}\right).
\ee
Notice that the difference between the two prescriptions
is not merely due to a change of coordinates, but also
to the choice of parameters held fixed in the expansion.
In particular, the coadjoint components $\ell^{-1}X^A$
in this example have a non-vanishing limit, whereas the
adjoint components $\ell X^A$ diverge as $\ell\to\infty$.

The expansion of the fields according to \eqref{ea_omega_exp}
and \eqref{xa_a_mu_exp} is summarized in
Table~\ref{tab:JTCoadjointExpandedFields}.
\begin{table}[htbp]
\centering
\renewcommand{\arraystretch}{1.6}
\begin{tabular}{c|c|c}
 & leading order & next-to-leading order \\ \hline
zweibein &
$e^0=\dfrac{dv-dr}{\sqrt{2}},\quad
e^1=\dfrac{dv+dr}{\sqrt{2}}$ &
$k^0=\dfrac{h(r)}{2\sqrt{2}}dv,\quad
k^1=-\dfrac{h(r)}{2\sqrt{2}}dv$\\
spin connection &
$\omega=0$ &
$\sigma=r\,dv$\\
dilaton &
$\phi=Cr$ &
$\chi=0$\\
auxiliary fields &
$a^0=a^1=\dfrac{C}{\sqrt{2}}$ &
$b^0=\dfrac{Ch(r)}{2\sqrt{2}},\quad
b^1=-\dfrac{Ch(r)}{2\sqrt{2}}$
\end{tabular}
\caption{Leading and subleading fields in the expansion of
the JT black hole at fixed horizon radius.}
\label{tab:JTCoadjointExpandedFields}
\end{table}

By construction, the expanded fields satisfy the equations
of motion \eqref{ExtMaxwellBFEOM2D} obtained from the
next-to-leading order Lagrangian in \eqref{CoadjLagrangians2D}.
\begin{equation}\label{ExtMaxwellBFEOM2D}
\begin{split}
&R=0,\qquad F=0,\qquad T^A=0,\qquad H^A=0,\\
&d\phi-\epsilon_{AB}a^Ae^B=0,\qquad Da^A=0,\\
&d\chi-\epsilon_{AB}\left(b^Ae^B+a^Ak^B\right)=0,\\
&Db^A-\epsilon^A{}_B\sigma a^B
+\phi\epsilon^A{}_Be^B=0.
\end{split}
\end{equation}

At leading order we obtain the flat metric
$ds^2=2dv\,dr$ and a dilaton $\phi=Cr$ with a
non-vanishing null gradient for $C\neq0$. Thus, the
leading-order fields provide a solution of the
Poincar\'e invariant BF theory. In contrast with the
expansion at fixed surface gravity, the leading-order
dilaton is not constant and hence does not satisfy the
equations of motion of the Abelian BF theory described
by the first Lagrangian in \eqref{2d Lagrangian}.
Similarly, these expanded fields  do not satisfy the Maxwell BF equations \eqref{MaxwellBFEOM2D}.

These two examples show that, depending on the choice
of parameters held fixed in the cosmological expansion
of a solution of the JT model, the expansion of the
$\mathcal B$-field can take the form of either the
adjoint or the coadjoint prescription. Both are naturally
contained in the expansion \eqref{x and xa sum}.

\section{Black hole solutions of the PSM}
\label{app:PSMSolutions}

In this appendix we consider the $\ell$-expansion of two
black hole solutions of the PSM which are not solutions
of the original BF theory. For simplicity, we consider
the AdS branch $\varepsilon=1$ and models for which
$U(X)=0$. We write $V(X)=-p(X)$, so that $W(X)=X-p(X)$.
In terms of the pre-flat zweibein $\bar E^A=\ell E^A$,
the equations of motion of the PSM are
\begin{equation}\label{DeformedJTEOM}
\begin{split}
&d\Omega+\frac{1}{2\ell^2}p'(X)\epsilon_{AB}\bar E^A\wedge\bar E^B=0,\\
&d\bar E^A-\epsilon^A{}_B\Omega\wedge\bar E^B=0,\\
&dX-\ell^{-1}\epsilon_{AB}X^A\bar E^B=0,\\
&d(\ell^{-1}X^A)-\epsilon^A{}_B\Omega\ell^{-1}X^B+\ell^{-2}p(X)\epsilon^{AB}\bar E_B=0.
\end{split}
\end{equation}
For later convenience, let us also give the equations of
motion following from the next-to-leading order Lagrangian
$\mathcal L^{\rm PSM}_1$ in \eqref{PSMCoadjLagrangians}
for $U=0$,
\begin{equation}\label{ExpandedPSMEOM}
\begin{split}
&R=0,\qquad T^A=0,\qquad H^A=0,\qquad
F-\frac12W'(\phi)\epsilon_{AB}e^A\wedge e^B=0,\\
&d\phi-\epsilon_{AB}a^Ae^B=0,\qquad Da^A=0,\\
&d\chi-\epsilon_{AB}\left(b^Ae^B+a^Ak^B\right)=0,\\
&Db^A-\epsilon^A{}_B\sigma a^B+p(\phi)\epsilon^{AB}e_B=0.
\end{split}
\end{equation}
Notice that the equations of motion of
$\mathcal L^{\rm PSM}_0$ are contained in those of
$\mathcal L^{\rm PSM}_1$. Thus, for $\alpha\neq0$,
adding the term $\beta\mathcal L^{\rm PSM}_0$ to the
next-to-leading order action does not change the equations
of motion \eqref{ExpandedPSMEOM}.

\subsection{Black hole in deformed JT gravity}
\label{sec:DeformedJTBHExpansion}

As a first example we consider a deformation of the JT
model by an exponential dilaton potential, of the type
discussed in \cite{Witten:2020ert,Witten:2020wvy},
\be
p(X)=X+\zeta e^{-sX},\qquad W(X)=-\zeta e^{-sX},
\ee
where $s>0$ and $\zeta$ are constants. The static black
hole metric and dilaton can be written in the form
\begin{equation}
ds^2=-f(r)dt^2+\frac{dr^2}{f(r)},\qquad X=Cr,
\end{equation}
where $C\neq0$ is a constant. In fact, for any potential
$p(X)$ the equations \eqref{DeformedJTEOM} admit a solution
of this form with
\begin{equation}\label{GeneralPSMBHFunction}
f(r)=\frac{2}{C^2\ell^2}\int_{Cr_h}^{Cr}p(u)\,du,
\end{equation}
where $r_h$ denotes the position of the horizon.
For the potential considered here this gives
\be
f(r)=\frac{r^2-r_h^2}{\ell^2}
+\frac{2\zeta}{sC^2\ell^2}
\left(e^{-sCr_h}-e^{-sCr}\right).
\ee
The scalar curvature of the metric is
$-f''(r)=-2\ell^{-2}p'(Cr)$, which is not constant
for $\zeta\neq0$. Thus the solution does not satisfy
the JT equations of motion.

In analogy with the expansion of the JT black hole
at fixed surface gravity, we keep $\kappa=f'(r_h)/2$
fixed and introduce the coordinate $x=r-r_h$.
To this end we choose
\be
C=\frac{C_0}{\ell^2},\qquad
\phi_h=Cr_h,\qquad
\kappa=\frac{p(\phi_h)}{C_0},
\ee
where $C_0$, $\phi_h$, $s$ and $\zeta$ are independent
of $\ell$. We consider a non-extremal horizon with
$\kappa>0$ and the region $x>0$ close to the horizon.
In these variables, the dilaton and the metric function
admit the expansions
\be
X=\phi_h+\frac{C_0x}{\ell^2},\qquad
f(r)=2\kappa x+\frac{1}{\ell^2}p'(\phi_h)x^2
+\mathcal O(\ell^{-4}).
\ee
Following the same procedure as in the case of the JT
black hole, the zweibein, the spin connection and the
auxiliary fields solving \eqref{DeformedJTEOM} are
\be
\bar E^0=Ndt,\qquad
\bar E^1=\frac{dx}{N},\qquad
\Omega=\frac{p(X)}{C_0}dt,\qquad
X^0=\frac{C_0}{\ell}N,\qquad X^1=0,
\ee
where $N=\sqrt{f(r)}$. We can now expand these fields
according to \eqref{ea_omega_exp} and \eqref{xa_a_mu_exp}. 

In terms of $N_0=\sqrt{2\kappa x}$, the expanded fields
are summarized in Table~\ref{tab:DeformedJTExpandedFields}.
\begin{table}[htbp]
\centering
\renewcommand{\arraystretch}{1.6}
\begin{tabular}{c|c|c}
 & leading order & next-to-leading order \\ \hline
zweibein &
$e^0=N_0\,dt,\quad e^1=\dfrac{dx}{N_0}$ &
$k^0=\dfrac{p'(\phi_h)x}{4\kappa}e^0,\quad
k^1=-\dfrac{p'(\phi_h)x}{4\kappa}e^1$\\
spin connection &
$\omega=\kappa\,dt$ &
$\sigma=p'(\phi_h)x\,dt$\\
dilaton &
$\phi=\phi_h$ &
$\chi=C_0x$\\
auxiliary fields &
$a^0=a^1=0$ &
$b^0=C_0N_0,\quad b^1=0$
\end{tabular}
\caption{Leading and subleading fields in the expansion of
the deformed JT black hole.}
\label{tab:DeformedJTExpandedFields}
\end{table}
One can verify that the expanded fields satisfy
the equations of motion \eqref{ExpandedPSMEOM}, including
those obtained by varying the fields $a^A$ prior to setting
them to zero.

At leading order we recover the flat Rindler
metric
\be
ds^2=-2\kappa x\,dt^2+\frac{dx^2}{2\kappa x}.
\ee
The difference with the expansion of the JT black hole is
encoded in the subleading fields. In particular, the
Maxwell curvature reads
\be
F=W'(\phi_h)e^0\wedge e^1
=s\zeta e^{-s\phi_h}dt\wedge dx,
\ee
which is non-vanishing for $\zeta\neq0$. Thus, the expanded
fields provide a solution of the expanded PSM but not of
the Maxwell BF theory. Notice also that $a^A=0$, so that
this configuration is also a solution of the equations
following from the restricted Lagrangians
\eqref{PSMAdjLagrangians}.

\subsection{Black hole with a sinh dilaton potential}
\label{sec:SinhBHExpansion}

In the previous example, the choice of parameters that
allows us to keep the surface gravity fixed is such that
$a^A=0$. Let us now consider an example where these fields
are non-vanishing at leading order. To this end we consider
a sinh deformation of the JT model, related to the dilaton
gravity models discussed in \cite{Mertens:2020hbs},
\be
p(X)=\frac{\sinh(sX)}{s},\qquad
W(X)=X-\frac{\sinh(sX)}{s},
\ee
where $s>0$ is a constant. For $X=Cr$, the metric function
\eqref{GeneralPSMBHFunction} takes the form
\begin{equation}\label{SinhBHFunction}
f(r)=\frac{1}{\ell^2}h(r),\qquad
h(r)=\frac{2}{s^2C^2}
\left(\cosh(sCr)-\cosh(sCr_h)\right).
\end{equation}
We take $C>0$ and $r_h>0$. The scalar curvature
$-2\ell^{-2}\cosh(sCr)$ is not constant. In this example,
instead of keeping the surface gravity fixed, we consider
the expansion keeping $C$, $s$ and $r_h$ fixed. In the
static coordinates the limit $\ell\to\infty$ of the metric
function is zero. However, the metric can be written in
ingoing Eddington--Finkelstein coordinates $(v,r)$,
\be
ds^2=2\,dv\,dr-\frac{1}{\ell^2}h(r)dv^2,
\ee
and admits a non-degenerate flat limit in these coordinates.
A choice of orthonormal coframe reproducing this metric is
\be
\bar E^0=\frac{1}{\sqrt{2}}
\left[\left(1+\frac{h(r)}{2\ell^2}\right)dv-dr\right],
\qquad
\bar E^1=\frac{1}{\sqrt{2}}
\left[\left(1-\frac{h(r)}{2\ell^2}\right)dv+dr\right].
\ee
Using the torsion-free condition and the remaining equations
in \eqref{DeformedJTEOM}, we obtain
\begin{equation}
\begin{split}
\Omega&=\frac{1}{2\ell^2}h'(r)dv
=\frac{p(Cr)}{C\ell^2}dv,\qquad X=Cr,\\
X^0&=\frac{C\ell}{\sqrt{2}}
\left(1+\frac{h(r)}{2\ell^2}\right),\qquad
X^1=\frac{C\ell}{\sqrt{2}}
\left(1-\frac{h(r)}{2\ell^2}\right).
\end{split}
\end{equation}
Notice that in this case the auxiliary fields $X^A$ start
at order $\ell$ in the expansion, in contrast with the
previous example. The expansion of the fields according
to \eqref{ea_omega_exp} and \eqref{xa_a_mu_exp} is
summarized in Table~\ref{tab:DeformedJTCoadjointFields}.
\begin{table}[htbp]
\centering
\renewcommand{\arraystretch}{1.6}
\begin{tabular}{c|c|c}
 & leading order & next-to-leading order \\ \hline
zweibein &
$e^0=\dfrac{dv-dr}{\sqrt{2}},\quad
e^1=\dfrac{dv+dr}{\sqrt{2}}$ &
$k^0=\dfrac{h(r)}{2\sqrt{2}}dv,\quad
k^1=-\dfrac{h(r)}{2\sqrt{2}}dv$\\
spin connection &
$\omega=0$ &
$\sigma=\dfrac{p(Cr)}{C}dv$\\
dilaton &
$\phi=Cr$ &
$\chi=0$\\
auxiliary fields &
$a^0=a^1=\dfrac{C}{\sqrt{2}}$ &
$b^0=\dfrac{Ch(r)}{2\sqrt{2}},\quad
b^1=-\dfrac{Ch(r)}{2\sqrt{2}}$
\end{tabular}
\caption{Leading and subleading fields in the coadjoint
expansion of the deformed JT black hole.}
\label{tab:DeformedJTCoadjointFields}
\end{table}
The expanded fields satisfy the equations of motion
\eqref{ExpandedPSMEOM}. At leading
order we obtain the flat metric $ds^2=2dv\,dr$ and a
dilaton $\phi=Cr$ with a non-vanishing null gradient.
This is a solution of the flat dilaton gravity obtained
from the leading-order Poincar\'e BF theory. In contrast
with the previous example, in this case $a^A\neq0$, and
therefore the solution is not contained in the restriction
\eqref{PSMAdjLagrangians}. At next-to-leading order, the
Maxwell curvature reads
\be
F=W'(\phi)e^0\wedge e^1
=\left(1-\cosh(sCr)\right)dv\wedge dr.
\ee
Thus, as in the previous example, the expanded fields
do not satisfy the equations of motion of the Maxwell
BF theory.

\section{Expanding solutions of massive gravity}
\label{app:CSLikeSolutions}

In this appendix we consider the expansion of two classes of
non-Einstein solutions of the massive gravity models discussed in
Section~\ref{sec:CSLikeExpansion}. We keep the parameters $s$, $m$,
$\alpha$ and $\beta$ fixed and expand the fields according to
\eqref{MMGNLOFields}. The cosmological parameter is related to the
(A)dS radius by \eqref{GMMGLambdaExpansion}.

\subsection{Gravitational waves}

In contrast to Einstein gravity in three dimensions, massive gravity
admits gravitational wave solutions in the absence of matter.
Here we consider a class of type N Kundt solutions, which describe
waves propagating along a null direction on an AdS background.
These solutions have been studied in TMG, NMG and MMG in 
\cite{Chow:2009vt,Ahmedov:2010uk,Deger:2015wpa}.
In the following we extend this construction to GMMG and consider
its expansion around $\Lambda=0$.

Let us consider the metric
\be\label{GMMGWaveMetric}
ds^2=d\rho^2+2du\,dv+fdu^2+2Wdu\,d\rho,
\ee
where the vector $\partial_v$ is null and orthogonal to the
wavefronts $u=\mathrm{const}$. For the AdS branch
($\varepsilon=1$) we choose
\be\label{GMMGWaveFunctions}
\ba
B&=\frac1\ell\tanh(\rho/\ell),\qquad W=-2vB,\\
f&=\left(B^2-\ell^{-2}\right)v^2+\sum_i h_i,\\
h_i&=A_i(u)e^{p_i\rho}\cosh(\rho/\ell).
\ea
\ee
The functions $A_i(u)$ describe the wave profiles, and the
constants $p_i$ are determined by the couplings of GMMG.
For $A_i=0$ the metric is locally AdS$_3$.

The dreibein and the corresponding torsionless spin connection are
\be\label{GMMGWaveFrame}
\ba
\bar E^0&=\frac1{\sqrt2}\left(dv+
\left(\frac f2-1\right)du+W d\rho\right),\\
\bar E^1&=\frac1{\sqrt2}\left(dv+
\left(\frac f2+1\right)du+W d\rho\right),\qquad
\bar E^2=d\rho,
\ea
\ee
\be\label{GMMGWaveConnection}
\ba
\Omega^0&=-B\bar E^1+\frac{C}{\sqrt2}du,\\
\Omega^1&=-B\bar E^0+\frac{C}{\sqrt2}du,\\
\Omega^2&=\left(B^2-\ell^{-2}\right)vdu-Bd\rho,
\ea
\ee
with
\be
C=\sum_i C_i,\qquad C_i=-\frac12 h_i'+Bh_i,
\ee
where primes denote derivatives with respect to $\rho$.
In the orientation $dv\wedge du\wedge d\rho$, the Schouten
one-form reads
\be\label{GMMGWaveSchouten}
S^A=-\frac{1}{2\ell^2}\bar E^A+\sum_i C_i'\mathscr N^A,
\qquad
\mathscr N^0=\mathscr N^1=\frac{du}{\sqrt2},\qquad
\mathscr N^2=0.
\ee
The second term describes the traceless Ricci tensor of the wave.
For each profile one has
\be
D_\Omega(C_i'\mathscr N^A)
=p_i\epsilon^A{}_{BC}\bar E^B\wedge(C_i'\mathscr N^C).
\ee
Since $\mathscr N^A$ is proportional to $du$, all terms
quadratic in the wave contributions to the curvatures and
auxiliary fields vanish under the wedge products.

Let $c_\Lambda$ and $v_\Lambda$ be the vacuum coefficients
defined in \eqref{GMMGVacuum} and determined by
\eqref{GMMGVacuumRelations}. Using
\eqref{GMMGGeneralSchouten} and \eqref{GMMGAuxQ}, we find
the auxiliary fields
\be\label{GMMGWaveAux}
\ba
U^A&=v_\Lambda\bar E^A
-\frac{1}{K-\alpha\beta v_\Lambda}
\sum_i C_i'\mathscr N^A,\\
Q^A&=c_\Lambda\bar E^A
-\sum_i\frac{m^{-1}+\beta(p_i-\alpha c_\Lambda)}
{K^2-\alpha^2\beta^2v_\Lambda^2}C_i'\mathscr N^A.
\ea
\ee
Substituting these expressions into the last equation
in \eqref{GMMGOriginalEOM}, we obtain
\be\label{GMMGWaveCharacteristic}
\beta(p_i-\alpha c_\Lambda)^2
+\frac{p_i-\alpha c_\Lambda}{m}
+(s-\beta v_\Lambda)(K+\alpha\beta v_\Lambda)=0.
\ee
For generic couplings GMMG admits two independent massive
wave profiles. In the limit $\beta\to0$ only one finite
root is retained, $p=\alpha c_\Lambda-smK$, which
describes the massive wave of MMG. Setting $\alpha=0$
in \eqref{GMMGWaveCharacteristic} yields the GMG
relation, with TMG and NMG obtained in the corresponding
limits. At $\beta=0$, the field $U^A$ is absent from the theory.

\paragraph{Expansion of the solution.}
On the vacuum branch considered in the text we have
$c_\Lambda=\ell^{-2}/(2mK)+\mathcal O(\ell^{-4})$ and
$v_\Lambda=\ell^{-2}/2+\mathcal O(\ell^{-4})$.
Expanding $p_i=p_{i0}+\ell^{-2}p_{i1}+\mathcal O(\ell^{-4})$
in \eqref{GMMGWaveCharacteristic}, we find
\be\label{GMMGWaveExponents}
\ba
\beta p_{i0}^2+\frac{p_{i0}}{m}+sK&=0,\\
p_{i1}&=\frac{\alpha}{2mK}
+\frac{\beta}{2(2\beta p_{i0}+m^{-1})}.
\ea
\ee
We restrict to real simple nonzero roots and the regular
branch with $K\neq0$. The corresponding expansion of
the wave profiles is given by
\be
h_{i0}=A_i(u)e^{p_{i0}\rho},\qquad
h_{i1}=\left(\frac{\rho^2}{2}+p_{i1}\rho\right)h_{i0}.
\ee
Thus, the expansion of the metric functions takes the form
\be
\ba
f_0&=\sum_i h_{i0},\qquad f_1=-v^2+\sum_i h_{i1},\\
W_0&=0,\qquad W_1=-2v\rho.
\ea
\ee
In particular, the leading-order metric describes a pp-wave,
\be\label{GMMGWaveLOMetric}
ds^2_{(0)}=d\rho^2+2du\,dv
+\sum_i A_i(u)e^{p_{i0}\rho}du^2.
\ee
Its curvature is nonzero for generic wave profiles,
even though the cosmological parameter vanishes.

Let $e^A$ denote the dreibein \eqref{GMMGWaveFrame}
evaluated at $f=f_0$ and $W=0$. The expansion of the
gravitational fields can be summarized as
\be\label{GMMGWaveExpandedFrame}
k^0=k^1=\frac1{\sqrt2}
\left(\frac{f_1}{2}du-2v\rho\,d\rho\right),
\qquad k^2=0,
\ee
\be\label{GMMGWaveExpandedConnection}
\ba
\omega^0&=\omega^1=\frac{C_{(0)}}{\sqrt2}du,
\qquad \omega^2=0,\\
\sigma^0&=-\rho e^1+\frac{C_{(1)}}{\sqrt2}du,\\
\sigma^1&=-\rho e^0+\frac{C_{(1)}}{\sqrt2}du,\\
\sigma^2&=-vdu-\rho\,d\rho,
\ea
\ee
where $C_{(j)}=\sum_i C_{ij}$ with
\be
C_{i0}=-\frac12h_{i0}',\qquad
C_{i1}=-\frac12h_{i1}'+\rho h_{i0}.
\ee
Finally, expanding the auxiliary fields
\eqref{GMMGWaveAux}, we obtain
\be\label{GMMGWaveExpandedAux}
\ba
u^A&=-\frac1K\sum_i C_{i0}'\mathscr N^A,\\
v^A&=\frac12 e^A
-\frac1K\sum_i\left(C_{i1}'
+\frac{\alpha\beta}{2K}C_{i0}'\right)\mathscr N^A,\\
q^A&=-\frac1{K^2}\sum_i(m^{-1}+\beta p_{i0})C_{i0}'\mathscr N^A,\\
r^A&=\frac{1}{2mK}e^A
-\frac1{K^2}\sum_i\left[
(m^{-1}+\beta p_{i0})C_{i1}'
+\beta\left(p_{i1}-\frac{\alpha}{2mK}\right)
C_{i0}'\right]\mathscr N^A.
\ea
\ee
The above expansion describes solutions of the Maxwellian
massive gravity models constructed in the text by taking the
corresponding limits of the coupling constants.

\subsection{Warped black hole}

As a second example we consider a warped AdS black hole in TMG
($\alpha=\beta=0$). Black holes of this type were first
constructed in TMG without a cosmological constant in
\cite{Moussa:2003fc}. Their relation to warped AdS$_3$
holography was later investigated in \cite{Anninos:2008fx}.
The construction was also extended to NMG and GMG in
\cite{Clement:2009gq,Tonni:2010gb}, respectively.
While the BTZ black hole is locally AdS$_3$, the warped
black hole is locally a spacelike fibration over AdS$_2$.
The periodic identification of the angular coordinate gives
the geometry its black hole structure.

In the AdS branch ($\varepsilon=1$), the metric can be written as
\be\label{WarpedBHMetric}
ds^2={}-\frac{b\Delta}{1-b}d\varphi^2
+\frac{d\rho^2}{bw^2\Delta}+(1-b)\left(dt-\frac{\rho+(1-b)\varpi}{1-b}
d\varphi\right)^2,
\qquad \Delta=\rho^2-\rho_0^2.
\ee
The constants $b$ and $w$ determine the local geometry,
whereas $\rho_0$ and $\varpi$ are integration constants.
For $0<b<1$ the geometry is spacelike stretched; the
unwarped local geometry corresponds to $b=1$.
We take $\rho_0>0$, $\varpi\geq0$ and $\varphi$ to have
period $2\pi$. The outer horizon is located at $\rho=\rho_0$,
where $g^{\rho\rho}=bw^2\Delta$ vanishes.

The corresponding dreibein and spin connection are
\be\label{WarpedBHFrame}
\ba
\bar E^0&=\sqrt{\frac{b\Delta}{1-b}}\,d\varphi,\qquad
\bar E^1=-\frac{d\rho}{w\sqrt{b\Delta}},\\
\bar E^2&=\sqrt{1-b}\,dt
-\frac{\rho+(1-b)\varpi}{\sqrt{1-b}}d\varphi,
\ea
\ee
\be\label{WarpedBHConnection}
\ba
\Omega^0&=\frac w2\bar E^0,\qquad
\Omega^1=\frac w2\bar E^1,\\
\Omega^2&=-\frac{bw\rho}{\sqrt{1-b}}d\varphi
-\frac w2\bar E^2.
\ea
\ee
Using the Schouten one-form, the auxiliary field of TMG
is determined as
\be\label{WarpedBHAux}
\ba
Q^0&=P\bar E^0,\qquad Q^1=P\bar E^1,\qquad
Q^2=Z\bar E^2,\\
P&=\frac{w^2}{m}\left(\frac b2-\frac38\right),
\qquad
Z=\frac{w^2}{m}\left(-\frac b2+\frac58\right).
\ea
\ee
Substituting these fields into \eqref{GMMGOriginalEOM}
with $\alpha=\beta=0$ and $\Lambda_0=-s/\ell^2$, we find
\be\label{WarpedBHParameters}
w=-\frac{2sm}{3},\qquad
b=\frac14+\frac{3}{w^2\ell^2}.
\ee
The black hole branch $b<1$ corresponds to $m^2\ell^2>9$.

\paragraph{Expansion of the solution.}
Keeping $m$, $\rho_0$ and $\varpi$ fixed,
$w$ does not change, while the warping parameter is
$b=b_0+\ell^{-2}b_1$, with
\be
b_0=\frac14,\qquad b_1=\frac{3}{w^2}.
\ee
Thus, the leading-order geometry remains warped and retains
the horizon at $\rho_0$, despite the vanishing cosmological
constant.

Let $e^A$ denote the coframe \eqref{WarpedBHFrame} evaluated
at $b=b_0$. Expanding the dreibein and spin connection
we obtain
\be\label{WarpedBHExpandedFrame}
\ba
k^0&=\frac{b_1}{2b_0(1-b_0)}e^0,\qquad
k^1=-\frac{b_1}{2b_0}e^1,\\
k^2&=-\frac{b_1}{2(1-b_0)}e^2
-\frac{b_1\rho}{(1-b_0)^{3/2}}d\varphi,
\ea
\ee
\be\label{WarpedBHExpandedConnection}
\ba
\omega^I&=\frac w2 e^I,\qquad
\sigma^I=\frac w2 k^I,\qquad I=0,1,\\
\omega^2&=-\frac{b_0w\rho}{\sqrt{1-b_0}}d\varphi
-\frac w2 e^2,\\
\sigma^2&=-\frac{b_1w\rho(1-b_0/2)}
{(1-b_0)^{3/2}}d\varphi-\frac w2 k^2.
\ea
\ee
Similarly, the expansion of \eqref{WarpedBHAux} leads to
\be\label{WarpedBHExpandedAux}
\ba
q^I&=-\frac m9 e^I,&
r^I&=-\frac m9 k^I+\frac{3}{2m}e^I,\\
q^2&=\frac{2m}{9}e^2,&
r^2&=\frac{2m}{9}k^2-\frac{3}{2m}e^2.
\ea
\ee
No summation over $I$ is understood. 

Thus, at leading order we recover the warped black hole
solution of TMG without a cosmological constant constructed
in \cite{Moussa:2003fc}. The local curvature of this geometry
is determined by the topological mass parameter $m$, while
the dependence on the AdS radius is encoded in the
subleading fields.

\section{$\ell$-expansion of the Kerr--(A)dS black hole}
\label{app:KerrExpansion}

In order to consider the rotating case, let us now start
from the Kerr--(A)dS metric in Boyer--Lindquist coordinates
\cite{Gibbons:2004ai}. The metric can be written as
\be\label{eq:mxk-metric}
\begin{aligned}
ds^2={}&-\frac{\Delta_r}{\rho^2}
\left(dt-\frac{a\sin^2\theta}{\Xi}d\phi\right)^2
+\frac{\rho^2}{\Delta_r}dr^2
+\frac{\rho^2}{\Delta_\theta}d\theta^2\\
&+\frac{\Delta_\theta\sin^2\theta}{\rho^2}
\left(\frac{r^2+a^2}{\Xi}d\phi-a\,dt\right)^2,
\end{aligned}
\ee
where
\be\label{eq:mxk-geometry}
\begin{aligned}
\Delta_r&=(r^2+a^2)(1+\varepsilon r^2/\ell^2)-2mr,&
\rho^2&=r^2+a^2\cos^2\theta,\\
\Delta_\theta&=1-\varepsilon a^2\cos^2\theta/\ell^2,&
\Xi&=1-\varepsilon a^2/\ell^2.
\end{aligned}
\ee
Here $m$ and $a$ are the mass and rotation parameters,
respectively. For the AdS case one assumes $|a|<\ell$.
Introducing $s=\sin\theta$, $c=\cos\theta$ and $C=r^2+a^2$,
we choose the orthonormal coframe
\be\label{eq:mxk-frame}
\begin{aligned}
\bar E^0&=N\left(dt-\frac{as^2}{\Xi}d\phi\right),&
\bar E^1&=\frac{dr}{N},\qquad
N=\frac{\sqrt{\Delta_r}}{\rho},\\
\bar E^2&=\frac{d\theta}{B},&
\bar E^3&=Bs\left(\frac{C}{\Xi}d\phi-a\,dt\right),
\qquad B=\frac{\sqrt{\Delta_\theta}}{\rho}.
\end{aligned}
\ee
In order to obtain the spin connection associated with this
coframe, it is convenient to introduce the functions
\be\label{eq:mxk-functions}
\begin{aligned}
P&=\partial_r N,&
Y&=\frac{a^2sc}{\rho^2}B,&
U&=\frac{ac}{\rho^2}N,\\
Q&=\partial_\theta B+B\cot\theta,&
V&=\frac{ars}{\rho^2}B,&
S&=\frac{r}{\rho^2}N.
\end{aligned}
\ee
The torsionless spin connection then reads
\be\label{eq:mxk-connection}
\begin{aligned}
\Omega^{01}&=P\bar E^0-V\bar E^3,&
\Omega^{12}&=-Y\bar E^1-S\bar E^2,\\
\Omega^{02}&=-Y\bar E^0-U\bar E^3,&
\Omega^{13}&=-V\bar E^0-S\bar E^3,\\
\Omega^{03}&=-V\bar E^1+U\bar E^2,&
\Omega^{23}&=-U\bar E^0-Q\bar E^3.
\end{aligned}
\ee

As in the Schwarzschild case, we consider the expansion of
the solution keeping the parameters $m$, $a$ and the
coordinates fixed. Denoting
\be
\Delta_0=C-2mr,\qquad
N_0=\frac{\sqrt{\Delta_0}}{\rho},\qquad B_0=\frac1\rho,
\ee
we find
\be\label{eq:mxk-factors}
\begin{aligned}
N&=N_0(1+\ell^{-2}h)+\mathcal O(\ell^{-4}),&
h&=\frac{\varepsilon r^2 C}{2\Delta_0},\\
B&=B_0(1+\ell^{-2}j)+\mathcal O(\ell^{-4}),&
j&=-\frac{\varepsilon a^2c^2}{2}.
\end{aligned}
\ee
Furthermore, $\Xi^{-1}=1+\varepsilon\ell^{-2}a^2+
\mathcal O(\ell^{-4})$. As in the Schwarzschild case, the
expansion is local to the region in which the leading-order
coframe is real and invertible. In particular, we restrict
ourselves to the exterior region, where $\Delta_0>0$, and
assume $r^2C/(\ell^2\Delta_0)\ll1$ and $a^2/\ell^2\ll1$.

The leading and subleading contributions to the vierbein
then read
\be\label{KerrExpandedFrame}
\begin{aligned}
e^0&=N_0(dt-as^2d\phi),&
k^0&=h e^0-\varepsilon a^3s^2N_0\,d\phi,\\
e^1&=\frac{dr}{N_0},&
k^1&=-h e^1,\\
e^2&=\rho\,d\theta,&
k^2&=-j e^2,\\
e^3&=B_0s(Cd\phi-a\,dt),&
k^3&=j e^3+\varepsilon a^2CsB_0\,d\phi.
\end{aligned}
\ee
In order to expand the spin connection, let
$X=X_0+\ell^{-2}X_1+\mathcal O(\ell^{-4})$ denote the expansion
of each function $X$ in \eqref{eq:mxk-functions}. The
leading-order functions $X_0$ are obtained by replacing
$N$ and $B$ by $N_0$ and $B_0$, respectively, while their
subleading parts are given by
\be\label{eq:mxk-x1}
\begin{aligned}
P_1&=h P_0+N_0\partial_r h,&
Q_1&=j Q_0+\varepsilon a^2sc B_0,\\
Y_1&=j Y_0,& V_1&=j V_0,\\
U_1&=h U_0,& S_1&=h S_0.
\end{aligned}
\ee
Thus, the leading-order spin connection reads
\be\label{KerrLeadingConnection}
\begin{aligned}
\omega^{01}&=P_0e^0-V_0e^3,&
\omega^{12}&=-Y_0e^1-S_0e^2,\\
\omega^{02}&=-Y_0e^0-U_0e^3,&
\omega^{13}&=-V_0e^0-S_0e^3,\\
\omega^{03}&=-V_0e^1+U_0e^2,&
\omega^{23}&=-U_0e^0-Q_0e^3.
\end{aligned}
\ee
Similarly, for the corresponding Maxwellian gauge field
we find
\be\label{KerrSubleadingConnection}
\begin{aligned}
\sigma^{01}&=P_1e^0-V_1e^3+P_0k^0-V_0k^3,\\
\sigma^{02}&=-Y_1e^0-U_1e^3-Y_0k^0-U_0k^3,\\
\sigma^{03}&=-V_1e^1+U_1e^2-V_0k^1+U_0k^2,\\
\sigma^{12}&=-Y_1e^1-S_1e^2-Y_0k^1-S_0k^2,\\
\sigma^{13}&=-V_1e^0-S_1e^3-V_0k^0-S_0k^3,\\
\sigma^{23}&=-U_1e^0-Q_1e^3-U_0k^0-Q_0k^3.
\end{aligned}
\ee

Let us now consider the curvature components associated
with the expanded fields. Introducing the functions
\be\label{eq:mxk-munu}
\mu=\frac{mr(r^2-3a^2c^2)}{\rho^6},\qquad
\nu=\frac{mac(3r^2-a^2c^2)}{\rho^6},
\ee
the (A)dS curvature associated with \eqref{eq:mxk-connection}
can be written as
\be\label{KerrAdSCurvature}
\begin{aligned}
\mathcal R^{01}&=2\mu\bar E^0\wedge\bar E^1
-2\nu\bar E^2\wedge\bar E^3,\\
\mathcal R^{23}&=2\mu\bar E^2\wedge\bar E^3
+2\nu\bar E^0\wedge\bar E^1,\\
\mathcal R^{02}&=-\mu\bar E^0\wedge\bar E^2
-\nu\bar E^1\wedge\bar E^3,\\
\mathcal R^{13}&=-\mu\bar E^1\wedge\bar E^3
+\nu\bar E^0\wedge\bar E^2,\\
\mathcal R^{03}&=-\mu\bar E^0\wedge\bar E^3
+\nu\bar E^1\wedge\bar E^2,\\
\mathcal R^{12}&=-\mu\bar E^1\wedge\bar E^2
-\nu\bar E^0\wedge\bar E^3.
\end{aligned}
\ee
The cosmological contribution to the Lorentz curvature
$R^{AB}(\Omega)$ is cancelled by the term
$\varepsilon\ell^{-2}\bar E^A\wedge\bar E^B$ entering
$\mathcal R^{AB}$. Thus, the (A)dS curvature is entirely
determined by the Weyl curvature. Notice that the functions
$\mu$ and $\nu$ are independent of $\ell$ when $m$, $a$
and the coordinates are kept fixed.

The expansion of the curvature follows from
\be
\bar E^A\wedge\bar E^B
=e^A\wedge e^B
+\ell^{-2}\left(k^A\wedge e^B+e^A\wedge k^B\right)
+\mathcal O(\ell^{-4}).
\ee
At leading order we find
\be\label{eq:mxk-R}
\begin{aligned}
R^{01}&=2\mu e^0\wedge e^1-2\nu e^2\wedge e^3,\\
R^{23}&=2\mu e^2\wedge e^3+2\nu e^0\wedge e^1,\\
R^{02}&=-\mu e^0\wedge e^2-\nu e^1\wedge e^3,\\
R^{13}&=-\mu e^1\wedge e^3+\nu e^0\wedge e^2,\\
R^{03}&=-\mu e^0\wedge e^3+\nu e^1\wedge e^2,\\
R^{12}&=-\mu e^1\wedge e^2-\nu e^0\wedge e^3,
\end{aligned}
\ee
while at subleading order the Maxwellian curvature reads
\be\label{eq:mxk-F}
\begin{aligned}
F^{01}&=2\mu(k^0\wedge e^1+e^0\wedge k^1)
-2\nu(k^2\wedge e^3+e^2\wedge k^3),\\
F^{23}&=2\mu(k^2\wedge e^3+e^2\wedge k^3)
+2\nu(k^0\wedge e^1+e^0\wedge k^1),\\
F^{02}&=-\mu(k^0\wedge e^2+e^0\wedge k^2)
-\nu(k^1\wedge e^3+e^1\wedge k^3),\\
F^{13}&=-\mu(k^1\wedge e^3+e^1\wedge k^3)
+\nu(k^0\wedge e^2+e^0\wedge k^2),\\
F^{03}&=-\mu(k^0\wedge e^3+e^0\wedge k^3)
+\nu(k^1\wedge e^2+e^1\wedge k^2),\\
F^{12}&=-\mu(k^1\wedge e^2+e^1\wedge k^2)
-\nu(k^0\wedge e^3+e^0\wedge k^3).
\end{aligned}
\ee
By construction, the expanded fields satisfy the torsion
constraints $T^A=0$ and $H^A=0$. Moreover, expanding the
Einstein equations of the original Kerr--(A)dS solution,
\be
\epsilon_{ABCD}\bar E^B\wedge\mathcal R^{CD}=0,
\ee
we obtain
\be
\epsilon_{ABCD}e^B\wedge R^{CD}=0,\qquad
\epsilon_{ABCD}\left(e^B\wedge F^{CD}
+k^B\wedge R^{CD}\right)=0,
\ee
which are precisely the remaining equations of motion
\eqref{MMLOEOM4D} and \eqref{MMNLOEOM4D}.

In the limit $a\to0$, we have $j=\nu=0$ and
$h=\varepsilon r^2/(2f_0)$, and the gauge fields and
curvature components given above reduce to those found
for the Schwarzschild--(A)dS solution. Notice that both
$R^{AB}$ and $F^{AB}$ contain an overall factor of the mass
parameter $m$ and vanish for $m=0$, as expected for
a maximally symmetric geometry.

Thus, at leading order we recover the Kerr solution of
Einstein--Cartan gravity, while the subleading components
\eqref{KerrExpandedFrame} and \eqref{KerrSubleadingConnection}
provide a rotating solution of the corresponding
Maxwellian theory.

\providecommand{\href}[2]{#2}\begingroup\raggedright\endgroup

\end{document}